\documentclass{article}
\usepackage[utf8]{inputenc}
\usepackage[usenames,dvipsnames]{color}
\usepackage{latexsym}
\usepackage{amsmath}
\usepackage{amssymb}
\numberwithin{equation}{section}
\usepackage{bbm}
\usepackage{graphicx}
\usepackage{pictexwd,dcpic}
\usepackage{subfigure}
\usepackage{dcolumn} 
\usepackage{bm}
\usepackage{cite}
\usepackage{yhmath}
\usepackage[dvipsnames]{xcolor}
\usepackage{pdfpages}
\usepackage{multirow}
\usepackage{authblk} 
\usepackage{mathtools}

\usepackage[]{hyperref}
\usepackage{lmodern}
\usepackage{cleveref}
\usepackage{youngtab}
\usepackage{tikz}
\usepackage{tikz-cd}
\usetikzlibrary{decorations.markings,arrows.meta,calc,positioning,shapes.geometric}
\usepackage{geometry}

\usepackage{longtable}
\usetikzlibrary{arrows}
\usepackage{fancyhdr}
\usepackage{xcolor}
\newsavebox\MBox

\usepackage{setspace}
\usepackage{a4wide}
\usepackage{amsthm,array,booktabs}
\usepackage{hyperref}
\usepackage{cancel}
\usepackage{tikz}
\usepackage{amscd}
\usepackage{latexsym,cite}
\usepackage{ytableau}
\Yboxdim{5pt}
\usepackage{scalerel}
\usepackage{calc}
\input xy
\xyoption{all}

\newcommand{\be}{\begin{equation}}
\newcommand{\ee}{\end{equation}}
\newcommand{\bea}{\begin{eqnarray}}
\newcommand{\eea}{\end{eqnarray}}
\def \ba {\begin{aligned}}
\def \ea {\end{aligned}}

\newcommand{\ZZ}{{\mathbb Z}}

\newcommand{\CC}{{\mathbb C}}
\newcommand{\PP}{{\mathbb P}}

\def\tr{{\rm tr}}
\def\l:{\mathopen{:}\,}
\def\r:{\,\mathclose{:}}
\def\sech{\mathop{\rm sech}\nolimits}

\title{\textbf{$K$-matrices for Open Integrable Spin-$1/2$ Chains}}
\author[1]{Xin Gao\footnote{xingao@scu.edu.cn}}
\author[2]{Hongfei Shu\footnote{shu@zzu.edu.cn}}
\author[3,4]{Hao Zou\footnote{haozou@fudan.edu.cn}}
\affil[1]{College of Physics, Sichuan University, Chengdu 610065, China} 
\affil[2]{Institute for Astrophysics, Zhengzhou University, Zhengzhou, Henan 450001, China}
\affil[3]{Center for Mathematics and Interdisciplinary Sciences, Fudan University, \protect\\Shanghai 200433, China}
\affil[4]{Shanghai Institute for Mathematics and Interdisciplinary Sciences, Shanghai 200433, China}

\date{\today}

\begin{document}
\maketitle
\begin{abstract}

In this paper, we systematically study the boundary $K$-matrices solving the reflection equation for all fourteen families of integrable spin-$1/2$ chains \cite{DeLeeuw:2019gxe}, including eight XYZ-type and six non-XYZ-type models. For a given bulk $R$-matrix, we derive a homogeneous linear system from the reflection equation at $v=0$, without assuming regularity or invertibility of the $K$-matrix.
We then determine the full kernel of this linear system and impose the compatibility conditions on the initial data, followed by the verification of the full reflection equation. This procedure allows us to exhaustively search for solutions of the reflection equation for a given bulk $R$-matrix, including exceptional loci of the bulk parameters.
\end{abstract}
\newpage

\setcounter{tocdepth}{2}
\tableofcontents

\section{Introduction}\label{sec:intro}

Quantum integrable spin chains provide a framework for studying quantum many-body systems through algebraic methods. In the bulk of the spin chain, the integrability is encoded in the Yang-Baxter equation \cite{Yang:1967bm, Baxter:1972hz}. While for an open chain, the boundary interactions must be compatible with the bulk integrable structure, and is encoded in the reflection equation \cite{Cherednik:1984vvp, Sklyanin:1988yz}. For a chain with two boundaries, solutions $K^{\pm}(u)$ of the reflection equation and its dual enter the construction of commuting double-row transfer matrices. Explicit boundary matrices also serve as essential input to the spectral problem, the standard algebraic Bethe ansatz applies to diagonal boundaries \cite{Faddeev:1996iy,Kitanine:2007bi,Shu:2024crv}, whereas methods such as the off-diagonal Bethe ansatz and separation of variables have enabled the exact analysis of spin chains with non-diagonal boundaries \cite{WangYangCaoShi2015, Niccoli:2012pi}. Therefore, determining the admissible boundary matrices is a fundamental problem in the study of open integrable spin chains.

Explicit solutions of the reflection equation are known for many open integrable spin-$1/2$ chains. De Vega and Gonz\'{a}lez-Ruiz derived the general six-vertex boundary matrix and studied boundary solution for the XXX, XXZ, and XYZ chains \cite{deVega:1992zd,deVega:1993xi}. General elliptic solutions and the associated XYZ boundary interactions were investigated by \cite{Hou:1993169,Inami:1994wn,Ju:1997zza}. The reflection matrices for the free-fermion eight-vertex model were obtained in \cite{Cuerno:1993jd,Ahn:1996np}. A more general classification of the solutions for the six-, seven- and eight-vertex models was given in \cite{Liu:1998jd}.

The classification of bulk $R$-matrices provides a natural starting point for a systematic boundary analysis. A differential approach was applied to classify regular Yang-Baxter solutions for two-state vertex models with up to eight vertices in \cite{Vieira:2017vnw}. The classification of integrable spin-$1/2$ chains with regular $R$-matrices of difference form was given in \cite{DeLeeuw:2019gxe}, obtaining fourteen families: eight of XYZ type and six of non-XYZ type. More recently, the classification was extended to the non-difference form and the non-regular case in \cite{Corcoran:2023zax,DeLeeuw:2024zqj}.

A systematic boundary classification must account for both non-regular boundary data and exceptional bulk parameters. Although the regularity condition $K(0)\propto \mathbf{1}_2$ is natural in the conventional construction of local boundary interactions, the reflection equation also admits solutions outside this regular sector, including matrices that are noninvertible at the origin or have deficient rank for generic spectral parameter. Non-regular branches already appear in the early analyses of the XYZ and XXZ reflection equations by \cite{deVega:1993xi}. In fact, some models, such as XYZ-4 at generic parameters, admit no regular boundary matrices at all. Furthermore, at special bulk parameter values, constraints used in the generic analysis can vanish, and the specialized reflection equation may admit additional families of solutions. These cases require separate analysis, since their solutions need not arise from direct specialization of the generic formulas. 

In this paper, we develop a uniformed approach to solve the reflection equations for the eight XYZ-type and six non-XYZ-type models in \cite{DeLeeuw:2019gxe}. We consider nonzero $2\times 2$ boundary matrices with entries meromorphic near the origin, allowing both non-regular and noninvertible solutions. For each bulk family with fixed parameter values, we classify solutions locally near the origin up to an overall nonzero meromorphic scalar factor. This formulation applies to both the regular and non-regular boundary matrices.

Following the differential approach for the Yang-Baxter equation \cite{Vieira:2017vnw}, we further combine functional reduction with linear reconstruction to solve the reflection equation. Within each scalar equivalence class, we choose a representative that is holomorphic near the origin and satisfies $K(0)\neq 0$. Every nonzero meromorphic solution can be rescaled to this form, so no generality is lost. Keeping $u$ free, we evaluate the component reflection equations and their first derivatives with respect $v$ at $v=0$. For the prescribed initial data $K(0)$ and $K^\prime(0)$, these relations yield a homogeneous linear system for the entries of $K(u)$ over the field of meromorphic functions at the origin. Compatibility with the bulk Hamiltonian constrains the admissible initial data. We compute the full kernel and impose consistency conditions to restrict the admissible candidates, and then substitute into the full reflection equation to fix the remaining parameters and functional freedom. Whenever the initial linear system leaves unresolved freedom, we include higher derivatives or evaluations at other points other than the origin. Within the parameter domains of all fourteen models, including their exceptional loci and limiting cases, we classify all regular and non-regular boundary solutions up to scalar multiplication. 

The $K$-matrices for all 14 models are summarized in Section~\ref{sec:classes}. We recover the known $K$-matrices for the XXX, XXZ and XYZ chains~\cite{deVega:1992zd,deVega:1993xi,Hou:1993qw,Inami:1994wn,Ju:1997zza} and the free fermion models~\cite{Cuerno:1993jd,Ahn:1996np}. We also obtain regular solutions in several cases previously excluded in~\cite{Liu:1998jd}, as well as additional families with arbitrary functional dependence at special bulk parameters. To the best of our knowledge, we give the first complete classification of $K$-matrices for non-XYZ-1 to non-XYZ-4~\cite{DeLeeuw:2019gxe} with generic bulk parameters. For non-XYZ-5, we extend the classification to cases where the reduction to the Jordanian model~\cite{Kulish:2009ci,deLeeuw:2025sfs} becomes singular. For non-XYZ-6~\cite{Corcoran:2023zax}, we obtain a more general family of solutions and show that those in~\cite{Matushko:2026zkh} are precisely the commuting ones.

The paper is organized as follows. Section~\ref{sec:review} reviews the Yang-Baxter and reflection equations, fixes our conventions, and discusses double-row transfer matrices and the extraction of open-chain Hamiltonians. Section~\ref{sec:problem} formulates the classification problems, presents the method, and a representative example of non-XYZ-5 type to illustrate the method in more details.  Section~\ref{sec:classes} summarizes our main results and gives a comparison with previous results in the literature. Section~\ref{sec:discussion} concludes with discussions and further questions. 

\section{Open spin chain and the reflection equation}\label{sec:review}

The reflection equation arises naturally in the construction of integrable quantum spin chains on a finite interval. For a chain of $N$ sites with only nearest-neighbor interactions, its Hamiltonian has the form
\begin{equation}\label{eq:hamiltongeneral}
    H = \sum_{j=1}^{N-1} H_{j,j+1} + H_L + H_R\,,
\end{equation}
where $H_{j,j+1}$ acts on neighboring sites, while $H_L$ and $H_R$
are one-site boundary terms in the conventional regular-boundary
construction. Non-regular boundaries may additionally modify a bond
adjacent to an endpoint, as discussed below. The bulk interaction is encoded by an $R$-matrix satisfying the Yang-Baxter equation, while the compatible boundary interactions are described by $K$-matrices satisfying the reflection equation. In this section, we will give a brief review to set up the conventions.

In this paper, we only consider two-state integrable models. Let $V=\CC^2$ with the basis $(\mathfrak{e}_1,\mathfrak{e}_2)$. Then on the $V\otimes V$ with the choice of the basis $(\mathfrak{e}_1\otimes \mathfrak{e}_1, \mathfrak{e}_1\otimes \mathfrak{e}_2, \mathfrak{e}_2\otimes \mathfrak{e}_1, \mathfrak{e}_2\otimes \mathfrak{e}_2)$, the permutation operator $P$ has the matrix form
\begin{equation}
    P \:=\: \begin{pmatrix}
        1 &0 &0 &0 \\
        0 &0 &1 &0 \\
        0 &1 &0 &0 \\
        0 &0 &0 &1 
    \end{pmatrix}\,,
\end{equation}
and $P(x\otimes y) = y\otimes x$ for any $x,y\in V$ and $P^2 = \mathbf{1}_{V\otimes V}=\mathbf{1}_4$ \footnote{Throughout this paper, we use the subscript on an identity matrix $\mathbf{1}_k$ to denote its dimension.}. 

\subsection{$R$-matrix and the Yang-Baxter equation}\label{sec:rmatrix}
The $R$-matrix is a family of linear operators $R(u)\in{\rm End}(V\otimes V)$ depending on a complex spectral parameter $u$. The matrix entries can be written more explicitly 
\[
    R(u)(\mathfrak{e}_\alpha\otimes \mathfrak{e}_\beta) \:=\: \sum_{\gamma,\delta = 1}^2 R_{\alpha\beta}^{\gamma \delta}\, \mathfrak{e}_{\gamma} \otimes \mathfrak{e}_\delta \,,
\]
for $\alpha,\beta \in\{1,2\}$. For tensor products of several copies $V_i\cong V$, we will denote $R_{ij}(u)$ acts as $R(u)$ on the $i$th and $j$th tensor factors, in the indicated order, and as the identity on all remaining factors. We denote by $P_{ij}$ the permutation operator that exchanges the $i$th and $j$th tensor factors. For example, on $V_1\otimes V_2\otimes V_3$,
\[
    R_{12}(u)\:=\: R(u) \otimes \mathbf{1}_{V_3} \,,\qquad R_{23}(u) \:=\: \mathbf{1}_{V_1} \otimes R(u)\,, \quad R_{13}(u)\:=\ P_{23} \left(R(u) \otimes \mathbf{1}_{V_3} \right) P_{23}\,.
\]
Throughout this paper, we assume that the $R$-matrix has the difference form. That is, when the tensor factors $V_i$ and $V_j$ carry spectral parameters $u_i$ and $u_j$, respectively, the corresponding $R$-matrix depends on these parameters only through their difference $u_i-u_j$. Thus, we write
\[
    R_{ij}(u_i,u_j)\:=\:R_{ij}(u_i-u_j)\,.
\]

The $R$-matrix is required to satisfy the \emph{Yang--Baxter equation} (YBE)~\cite{Yang:1967bm,Baxter:1972hz},
\begin{equation}
    R_{12}(u_1-u_2)\,R_{13}(u_1-u_3)\,R_{23}(u_2-u_3)
    \:=\:
    R_{23}(u_2-u_3)\,R_{13}(u_1-u_3)\,R_{12}(u_1-u_2)\,.
    \label{eq:YBE1}
\end{equation}
Since only differences of spectral parameters appear, a simultaneous shift $u_i\mapsto u_i+c$ leaves the equation unchanged. Introducing $u=u_1-u_3$ and $v=u_2-u_3$, we obtain the equivalent two-parameter form
\begin{equation}
    R_{12}(u-v)\,R_{13}(u)\,R_{23}(v)
    \:=\:
    R_{23}(v)\,R_{13}(u)\,R_{12}(u-v)\,.
    \label{eq:YBE2}
\end{equation}

For computational convenience, it is useful to introduce the \emph{checked $R$-matrix}
\begin{equation}\label{eq:checkedR}
    \check{R}(u)\::=\:P\,R(u)\,.
\end{equation}
Using the permutation operators to rearrange the tensor indices, Equation~\eqref{eq:YBE2} can be equivalently written as
\begin{equation}
    \check{R}_{12}(u-v)\,
    \check{R}_{23}(u)\,
    \check{R}_{12}(v)
    \:=\:
    \check{R}_{23}(v)\,
    \check{R}_{12}(u)\,
    \check{R}_{23}(u-v)\,.
    \label{eq:YBE3}
\end{equation}
Unlike \eqref{eq:YBE2}, this form involves only operators acting on adjacent tensor factors. 

An $R$-matrix is called \emph{regular} if $R(0)=\rho P$ for some nonzero scalar $\rho\in\mathbb{C}$. We adopt the normalization by rescaling $R(u)$ by $\rho^{-1}$, so that
\begin{equation}
    R(0)\:=\:P\,, \qquad \check{R}(0)=\mathbf{1}_4\,.
    \label{eq:Rregularity2}
\end{equation}
Since $P$ is invertible and $\det R(u)$ is continuous near the origin, regularity guarantees invertibility for sufficiently small $|u|$. One should note that the converse does not hold, as invertibility alone does not require $R(0)$ to be proportional to $P$. In particular, a \emph{non-regular} $R$-matrix need not be rank-deficient~\cite{DeLeeuw:2019gxe,DeLeeuw:2024zqj}.

\subsection{$K$-matrix and the reflection equation}\label{sec:kmatrix}
An open chain has two endpoints, represented by boundary matrices $K^{\pm}(u)\in {\rm End}(V)$. In this subsection, we first consider the reflection at the boundary associated with $K^-$ and write $K=K^-$. For a two-state space $V\cong \CC^2$, this matrix takes the form
\begin{equation}
    K(u) \: = \: 
    \begin{pmatrix}
        a(u) & b(u) \\
        c(u) & d(u) 
    \end{pmatrix}\,,
\end{equation}
and we will write 
\begin{equation}
    K_1(u) \:=\: K(u) \otimes \mathbf{1}_2\,,\qquad K_2(u) \:=\:\mathbf{1}_2 \otimes  K(u)\,.
\end{equation}
The compatibility condition between bulk scattering and boundary reflection is expressed by the \emph{reflection equation}~\cite{Cherednik:1984vvp,Sklyanin:1988yz},
\begin{equation}\label{eq:re}
    R_{12}(u-v)\,K_1(u)\,R_{21}(u+v)\,K_2(v) \:=\: K_2(v)\,R_{12}(u+v)\,K_1(u)\,R_{21}(u-v)\,.
\end{equation}
For later analysis, we rewrite this equation using the checked $R$-matrix \eqref{eq:checkedR}. By the definition $\check{R}_{12}(u)\:=\:P_{12} R_{12}(u)$, conjugating \eqref{eq:re} by $P$ and using $P K_2(u)P=K_1(u)$ gives the equivalent \emph{checked reflection equation}~\cite{deVega:1992zd,deVega:1993xi,Liu:1998jd},
\begin{equation}\label{eq:rechecked}
        \check{R}_{12}(u-v)\,K_1(u)\,
        \check{R}_{12}(u+v)\,K_1(v) \:=\:
        K_1(v)\,\check{R}_{12}(u+v)\,
        K_1(u)\,\check{R}_{12}(u-v)\,.
\end{equation}

In the full open-chain construction, the two boundaries are encoded by matrices $K^-(u)$ and $K^+(u)$. The matrix $K^-(u)$ satisfies \eqref{eq:re}, whereas $K^+(u)$ satisfies the corresponding \emph{dual reflection equation}~\cite[Section~1.2]{WangYangCaoShi2015}. In the following, unless otherwise specified, our notation $K(u)$ refers to $K^-(u)$, with the superscript suppressed while studying the single-boundary equation. The second boundary and the double-row transfer matrix will be discussed in the next subsection.
For the local discussion at $u=0$, we choose a holomorphic representative and remove any common scalar zero of its entries. We call such a $K$-matrix \emph{regular} if $K(0) = s \mathbf{1}_2$ for some constant $s\neq 0$ and \emph{non-regular} otherwise.

\subsection{Hamiltonian from the double-row transfer matrix}\label{sec:hamiltonian}
Consider a spin chain of $N\geq 2$ sites with the total Hilbert space $\mathcal{H} = V_1\otimes V_2 \otimes \dots \otimes V_N$ and denote the auxiliary space by $V_0\cong V$. Let us define the two-row monodromies as
\begin{equation}
    \begin{aligned}
        T_0(u) &\:=\: R_{0N}(u) \cdots R_{01}(u)\,,\\
        \hat{T}_0(u) &\:=\: R_{10}(u) \cdots R_{N0}(u)\,,
    \end{aligned}
\end{equation}
which are $2\times 2$ matrices in the auxiliary space valued on $\mathcal{H}$. Define the \emph{double-row monodromy} 
\begin{equation}
    \mathcal{M}_0(u) \:=\: T_0(u)\, K_0^-(u)\, \hat{T}_0(u)\,.
\end{equation}
The Yang-Baxter equation allows to reorder $R$-matrices and the reflection equation reorders the factors at the boundary. Thus, $\mathcal{M}_0$ satisfies the same reflection equation~\cite{Sklyanin:1988yz,WangYangCaoShi2015}.

Now introduce another $K$-matrix at the opposite endpoint, denoted by $K^+(u)$, and define the \emph{double-row transfer matrix} for the open spin chain by taking the trace over the auxiliary space
\begin{equation}
    t(u)\::=\: \tr_0 \left[ K_0^+(u)\, \mathcal{M}_0(u) \right]\,.
\end{equation}
Integrability requires these transfer matrices to form a commuting family, namely
\begin{equation}
\label{eq:commu}
    [t(u),t(v)]\:=\:0\,,
\end{equation}
which imposes additional compatibility condition for $K^+$. For a discussion of the \emph{dual reflection equation} and the sufficient conditions for the commutativity of the double-row transfer matrices, see~\cite{WangYangCaoShi2015,Vlaar:2014rea}. In this paper, we restrict our attention to classify solutions of the reflection equation \eqref{eq:rechecked}, namely, the $K$-matrix $K^-(u)$.

With the double-row transfer matrix introduced above, we can construct the Hamiltonian of the open spin chain. For a regular $R$-matrix with the normalization $R(0)=P$ \footnote{For a non-regular $R$-matrix, the logarithmic derivative a commuting transfer matrix still defines a conserved operator at any point where the transfer matrix is holomorphic and invertible, but need not yield a local Hamiltonian. See~\cite{DeLeeuw:2024zqj,Maassarani:1992} for the role of regularity in locality and non-regular $R$-matrices.}, define the local bulk Hamiltonian by
\begin{equation}
\label{eq:localH}
    H_{i,j}\::=\:\left.\frac{\rm d}{{\rm d} u} \check{R}_{ij}(u)\right|_{u=0}\:=\: P_{ij}\, R_{ij}^{\prime}(0)\,.
\end{equation}
In particular, $H_{j,j+1}$ acts on the two neighboring sites $V_j\otimes V_{j+1}$. While the bulk Hamiltonian is determined by the $R$-matrix, the boundary terms depend on the choices of $K^{\pm}$.

Let us expand $K^-(u)$ near $u=0$ as
\begin{equation}
    K^-(u)\:=\: K^-(0) + u\, {K^-}^\prime(0) + \mathcal{O}(u^2)\,.
\end{equation}
We may assume $K^-(0) \neq 0$. This is true because this assumption $K^-(0) \neq 0$ corresponds to a choice of a scalar normalization. That is, any nonzero holomorphic $K^-(u)$ with $K^-(0)=0$ can be written as $K^-(u) = u^m \widetilde{K}^-(u)$ for some positive integer $m$ such that $\widetilde{K}^-(0)\neq 0$. This extra scalar factor $u^m$ can be removed without changing the equivalence class of the $K$-matrix solution to the reflection equation. See more discussions in later sections and also in~\cite{deVega:1993xi,Liu:1998jd}. It is  important to distinguish scalar equivalence of reflection matrices from the extraction of a Hamiltonian at a fixed spectral point. For fixed $K^{+}(u)$, a rescaling $K^{-}(u)\mapsto f(u)K^{-}(u)$ gives $t(u)\mapsto f(u)t(u)$. If $f$ is holomorphic near the origin with $f(0)\neq 0$, and the logarithmic-derivative construction is defined, then
\[
    H\mapsto H+
    \frac{f'(0)}{2f(0)}\,\mathbf{1}_{\mathcal H}.
\]
Thus this rescaling changes only the energy zero. A scalar factor with a zero or pole at the origin instead requires reconsidering the leading coefficient and invertibility of the normalized transfer matrix. 

For convenience, let us denote
\begin{equation}
    \kappa_+ \::=\: \tr_0 \, K^+_0(0)\,, \quad \chi_+ \:= \tr_0\, {K^+}^\prime(0)\,.
\end{equation}
By the property of the permutation operator, one can obtain that
\begin{equation}
    \mathcal{M}_0(0)\:=\: K_1^-(0) \,,\quad t(0)\:=\: \kappa_+ K_1^-(0) \,,
\end{equation}
and
\begin{equation}
\begin{aligned}
    t^\prime(0)\:=\: &\kappa_+\, {K_1^-}^\prime(0) + \kappa_+ \sum_{j=1}^{N-1} \big( H_{j,j+1}\, K_1^-(0) + K_1^-(0)\, H_{j,j+1}   \big) \\
    &\quad + 2 K_1^-(0)\, \tr_0 \left[ K_0^+(0) H_{N,0} \right] + \chi_+\, K_1^-(0)\,.
\end{aligned}
\end{equation}
Let us assume $t(0)$ is invertible, namely $\kappa_+\neq 0$ and $K^-(0)$ is non-singular. Take the matrix $K^+(u)$ satisfying the constraint as discussed in the previous section. The total Hamiltonian is defined as
\begin{equation}
    H\::=\: \left.\frac{1}{2}\frac{\rm d}{{\rm d} u}\ln t(u) \right|_{u=0} - \frac{1}{2}\frac{\chi_+}{\kappa_+} \,.
\end{equation}
More explicitly, one can obtain that
\begin{equation}
\label{eq:Hamiltonian2}
    H \:=\: \sum_{j=1}^{N-1} H_{j,j+1} + H_L + H_R + \frac{1}{2} {K_1^-(0)}^{-1}\left[H_{1,2},\, K_1^-(0)\right]\,.
\end{equation}
where $H_{i,j}$ is defined in \eqref{eq:localH}, and $H_L$ and $H_R$ are the boundary Hamiltonians,
\begin{equation}
\label{eq:reg-boundaries}
    H_L\:=\: \frac{1}{2} {K_1^-(0)}^{-1}\, {K_1^-}^\prime(0)\,,\quad H_R\:=\: \frac{1}{\kappa_+} \tr_0 \left[K_0^+(0)\, H_{N,0}\right] \,.
\end{equation}
One shall note that there is an extra term $\frac{1}{2} {K_1^-(0)}^{-1}\left[H_{1,2}, K_1^-(0)\right]$ in \eqref{eq:Hamiltonian2} that will modify the bulk interaction at the first and second sites, as we will see in the concrete examples. If we further restrict $K^-(u)$ to be regular, namely, $K^-(0)$ is proportional to the identity matrix, this extra term vanishes which will reproduce the regular boundary discussed, for example, in \cite{Sklyanin:1988yz,WangYangCaoShi2015}.

There are some exotic cases where either $t(0)$ is singular or $t(0)=0$, so the logarithmic derivative of $t(u)$ at the origin is unavailable. This can happen when, for example, $K^-(0)$ is singular or $K_+$ is traceless. Special constructions are then required, such as boundary dressing followed by projection onto an invariant subspace \cite{Frahm:1999}, or constructions involving higher-order derivatives of the transfer matrix \cite{Cuerno:1993jd,Liu:1998jd,Nepomechie:2001gh}. We shall not pursue the explicit derivation of Hamiltonians in these exceptional cases in this paper. Nevertheless, the existence of such alternative constructions indicates that even unconventional $K$-matrix solutions may give rise to physically meaningful integrable models. This observation provides further motivation for a systematic and comprehensive classification of solutions to the reflection equation, without restricting attention to those satisfying the conventional regularity conditions.

\subsection{Example: boundaries of XXZ}\label{sec:bdXXZ}
In this subsection, we implement the above discussions in the XXZ spin chain model. The checked $R$-matrix of this model is given by
\begin{equation}
    \check{R}(u)\:=\:
    \frac{1}{\sinh \eta} 
    \begin{pmatrix}
        \sinh(u+\eta) &0 &0 &0 \\
        0 &\sinh \eta &\sinh u &0 \\
        0 &\sinh u &\sinh \eta &0 \\
        0 &0 &0 &\sinh(u+\eta) \\
    \end{pmatrix}\,,
\end{equation}
with $\sinh \eta \neq 0$. This is a regular $R$-matrix as $\check{R}(0) = \mathbf{1}_4$. By definition \eqref{eq:localH}, one can obtain
\begin{equation}
\label{eq:XXZ-local}
    H_{i,j}\:=\: \frac{1}{2\sinh \eta} \left(\sigma^x_i \sigma^x_j + \sigma^y_i \sigma^y_j + \cosh \eta\,  \sigma^z_i \sigma^z_j + \cosh \eta\, \mathbf{1}_4\right)\,.
\end{equation}
For simplicity, we illustrate the case when $\kappa_+\neq 0$ and $K^-(0)$ is non-singular, and we take 
\begin{equation}
    K^+(u) \:=\: \mathbf{1}_2\,.
\end{equation}
One can check that it automatically satisfies the dual reflection equation. Thus, 
\begin{equation}
 K^+(0)\:=\:\mathbf{1}_2\,,\quad  \kappa_+ \:=\:2\,, \quad \chi_+ \:=\: 0 \,.
\end{equation} 
For the choices of $K^-(u)$, we will look at two cases, depending on whether it is {\it regular} or not, equivalently, whether $K^-(0)$ is proportional to the identity.

\begin{enumerate}
    \item {\it Regular $K^-(u)$.} An example of a regular $K$-matrix is given by the diagonal matrix as \cite{deVega:1992zd,deVega:1993xi}
    \begin{equation}
    \label{eq:XXZbdreg}
        K_{\rm r}^-(u)\:=\: 
        \begin{pmatrix}
            \sinh(\xi+u) & 0\\
            0 & \sinh(\xi-u)
        \end{pmatrix}\,,
    \end{equation}
    with $\sinh \xi \neq 0$. The Equations~\eqref{eq:Hamiltonian2} and \eqref{eq:reg-boundaries} directly give 
    \begin{equation}
        H^{\rm r}\:=\: \sum_{j=1}^{N-1} H_{j,j+1} + \frac{1}{2} \coth \xi \, \sigma_1^z + \frac{1}{2} \coth\eta\,.
    \end{equation}
    where $H_{j,j+1}$ is given by \eqref{eq:XXZ-local}, $H_L =\frac{1}{2} \coth \xi \, \sigma_1^z$ and $H_R =  \frac{1}{2} \coth\eta$. After a proper shift of zero energy and removing the overall scalar factor, 
    \begin{equation}
    \begin{aligned}
        H_{XXZ}^{\rm r}\::=\:& 2 \sinh \eta\, H^{\rm r} - N \cosh \eta\\
        \:=\:& \sum_{j=1}^{N-1} \left( \sigma_j^x \sigma_{j+1}^x + \sigma_j^y\sigma_{j+1}^y + \cosh \eta\, \sigma_j^z \sigma_{j+1}^z\right) + \sinh \eta \coth \xi\, \sigma_1^z\,.
    \end{aligned}
    \end{equation}
    This is the standard open XXZ spin chain Hamiltonian with a longitudinal field at the first site, while the other end of the spin chain has the trivial boundary term.
    \item {\it Non-regular $K^-(u)$.} A simple example for this case \cite{deVega:1993xi}
    \begin{equation}
        K_{\rm nr}^-(u)\:=\: \sigma^z \:=\: 
        \begin{pmatrix}
            1 &0\\
            0 &-1
        \end{pmatrix}\,.
    \end{equation}
    Note that $K_{\rm nr}^-(u)$ can be obtained by taking $\xi =0$ and then canceling the overall scalar factor $\sinh u$ in \eqref{eq:XXZbdreg}. Therefore,
    \begin{equation}
        H^{\rm nr}\:=\: \sum_{j=1}^{N-1} H_{j,j+1} + \frac{1}{2}\coth \eta - \frac{\sigma_1^x \sigma_2^x+ \sigma_1^y \sigma_2^y}{2\sinh \eta}
    \end{equation}
    where the bulk interaction $H_{j,j+1}$ is \eqref{eq:XXZ-local}, $H_L=0$, $H_R=\frac{1}{2}\coth \eta$ and there is an extra term 
    \begin{equation}
        - \frac{\sigma_1^x \sigma_2^x+ \sigma_1^y \sigma_2^y}{2\sinh \eta}
    \end{equation}
    that modifies the interaction between the first and second site, as claimed before. Using the same shift of zero energy and normalization,
    \begin{equation}
    \begin{aligned}
        H_{XXZ}^{\rm nr}\::=\:& 2\sinh \eta \, H^{\rm nr} - N \cosh \eta \\
        \:=\:& \sum_{j=2}^{N-1} \left(\sigma_j^x \sigma_{j+1}^x + \sigma_j^y\sigma_{j+1}^y + \cosh \eta\, \sigma_j^z \sigma_{j+1}^z \right) + \cosh \eta\, \sigma_1^z\sigma_2^z \,.
    \end{aligned}
    \end{equation}
One should note that even though the above $K^-_{\rm nr}(u)$ can be obtained from $K^{-}_{\rm r}(u)$ by taking $\xi =0$, while the relation between their resulting Hamiltonians is not obvious.  

Nevertheless, the non-regular Hamiltonian has a simple sector interpretation. Set $\Delta=\cosh\eta$ and write $H^{\mathrm{nr}}_{\mathrm{XXZ},N}$ for the shifted and rescaled Hamiltonian above. It satisfies
\[
    \left[H^{\mathrm{nr}}_{\mathrm{XXZ},N},\sigma_1^z\right]\:=\:0\,.
\]
The first spin therefore labels two invariant sectors. In the sector $\sigma_1^z=s$, with $s=\pm1$, the Hamiltonian on sites $2,\ldots,N$ is
\[
    H_s\:=\: \sum_{j=2}^{N-1}\left( \sigma_j^x\sigma_{j+1}^x +\sigma_j^y\sigma_{j+1}^y +\Delta\,\sigma_j^z\sigma_{j+1}^z
    \right) +s\Delta\,\sigma_2^z\,.
\]
Using $\sinh\eta\,\coth(s\eta)=s\Delta$, and relabelling the remaining sites as $1,\ldots,N-1$, we obtain the exact relation
\[
    H_s\:=\: H^{\mathrm{r}}_{\mathrm{XXZ},N-1}(\xi=s\eta),
    \qquad s \:=\:\pm 1\,,
\]
where both sides use the shifted and rescaled normalization of the XXZ Hamiltonians. Thus each sector is a standard shorter XXZ chain with a longitudinal boundary field.
\end{enumerate}

\section{The classification problem and main results}\label{sec:problem}

For a given bulk $R$-matrix, the reflection equation determines the compatible integrable boundary matrices. The discussions in Section~\ref{sec:review} motivate us to study the general $K$-matrix solutions to the reflection equations, without imposing regularity or invertibility. We include these solutions in the classification, although construction of the corresponding Hamiltonians should be considered separately.

We would like to study the fourteen families of the spin-$1/2$ models with regular $R$-matrices of difference form, which were classified in \cite{DeLeeuw:2019gxe}. We label the eight XYZ-type familes by XYZ-1--8 and six non-XYZ-type families by Non-XYZ-1--6. The regular normalization $R(0) = P$ and $\check{R}(0)=\mathbf{1}_4$ hold for all fourteen models.

In this section, we will first formulate the classification problem for these fourteen models. We then describe the method and clarify the meaning of completeness. At the end of this section, we present the full analysis of a representative example -- Non-XYZ-5. 

\subsection{The classification problem} \label{sec:classification}

Fix one of the bulk $R$-matrices under consideration and its bulk parameters. As in Section~\ref{sec:review}, we write $\check{R}_{12}(u) = P_{12}\,R_{12}(u)$ and write $K(u)=K^-(u)$. We are looking for all matrices
\begin{equation}\label{eq:genK}
    K(u)\:=\: 
    \begin{pmatrix}
        a(u) &b(u) \\
        c(u) &d(u)
    \end{pmatrix}\,,
\end{equation}
with $a(u), b(u), c(u), d(u)$ being meromorphic functions near the origin, satisfying 
\begin{equation}\label{eq:rechecked2}
    \check{R}_{12}(u-v)\, K_1(u)\,\check{R}_{12}(u+v) \, K_1(v)\:=\: K_1(v)\, \check{R}_{12}(u+v)\, K_1(u)\,\check{R}_{12}(u-v)\,.
\end{equation}
Unless stated otherwise, all functions are meromorphic near $u=0$, and two functions are identified if they agree on some neighborhood of the origin. We denote this field by $\mathcal{M}$, and the set of nonzero elements by $\mathcal{M}^\times$. Thus, the classification is local in the spectral parameter. Global conditions, such as periodicity in elliptic models, must be specified separately.

\paragraph{Scalar equivalence.} Note that the reflection equation is homogeneous in $K(u)$ and $K(v)$. Multiplication of $K(u)$ by $\rho(u)\in \mathcal{M}^\times$ gives rise to an extra factor of $\rho(u)\rho(v)$ on both sides of the reflection equation, and therefore the reflection equation still holds. This is the scalar symmetry mentioned in \cite{Liu:1998jd}, and we will identify $K(u)$ and $\rho(u) K(u)$ as scalar equivalent.

We will choose the representative by removing a scalar such that $K(u)$ is holomorphic near the origin with $K(0)\neq 0$. Thus, we can then expand 
\begin{equation}\label{eq:Kexpan}
    K(u)\:=\: K(0) + u\, K^\prime (0) + \mathcal{O}(u^2)\,.
\end{equation}

\paragraph{Completeness.} In this work, we want to find all the $K$-matrix solutions to the reflection equations with a fixed bulk $R$-matrix and its parameters within the fourteen models. The solutions of each model are summarized in Section~\ref{sec:classes}. We claim that our classification is complete in the sense that every nonvanishing solution $K(u)$ can be written as 
\begin{equation}
    K(u)\:=\: \rho(u)\, K_\beta(u)\,,
\end{equation}
where $\rho(u)$ is meromorphic and $K_\beta(u)$ belongs to one of the families classified for that same bulk matrix and parameter value. Its boundary parameters and any arbitrary functions are chosen subject to the conditions stated in the corresponding model analysis. The completeness result is local in the spectral parameter. Extension to a larger domain, with any required single-valuedness or periodicity, requires additional analysis.

One should note that scalar multiplication is the only equivalence imposed in this classification. The equivalence by conjugation will be discussed in Section~\ref{sec:conj}. We only discuss on this point in the example of the Non-XYZ-5 model in the detailed case study in Section~\ref{sec:nxyz5}, and leave other models for future work.

\subsection{Methodology: functional reduction and linear reconstruction}

In this section, we present the algorithm used to find $K$-matrix solutions. For a fixed $R$-matrix, we first derive necessary relations from the reflection equation and solve the resulting linear system to reconstruct candidate boundary matrices. Each candidate must reproduce all retained boundary data and satisfy the full reflection equation. If these conditions do not yet determine the matrices, we derive additional relations and repeat the reconstruction and verification procedure. We establish completeness by resolving every case, including those arising at exceptional bulk parameter values, and by identifying solutions up to scalar multiples.

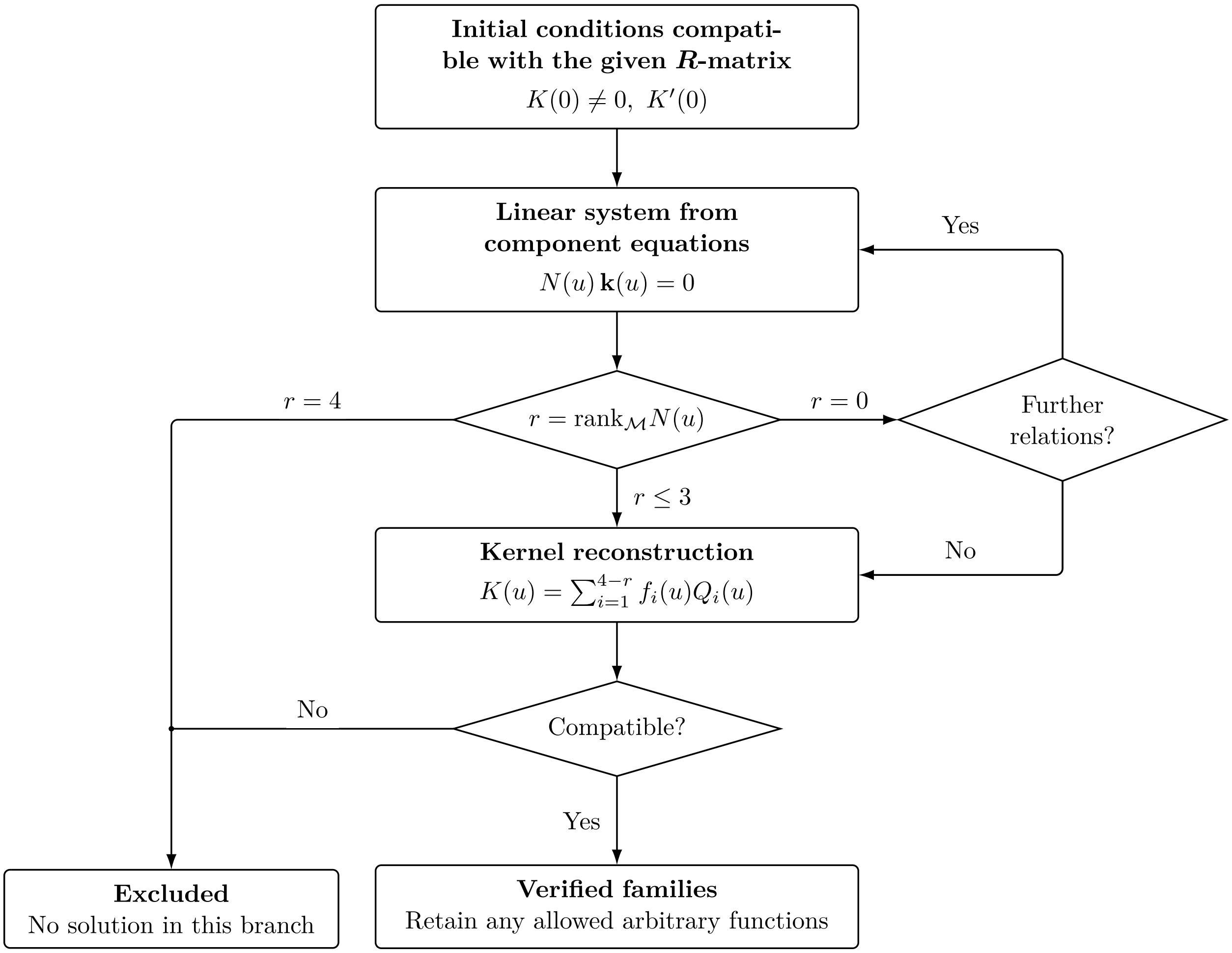
\begin{figure}[!h]
    \centering
    \begin{tikzpicture}[font=\fontsize{9.6}{12}\selectfont]
    \node[draw=black, rectangle, rounded corners=2.2pt, line width=0.65pt, fill=white, text width=6cm, minimum height=1.25cm, align=center, inner xsep=2.5mm, inner ysep=2mm, outer sep=0pt] (data) at (0,0) { \textbf{Initial conditions compatible with the given $\bm{R}$-matrix}\\[3pt] \mbox{$K(0)\ne0,\  K'(0)$}};
    
    \node[draw=black, rectangle, rounded corners=2.2pt, line width=0.65pt, fill=white, text width=6cm, minimum height=1.25cm, align=center, inner xsep=2.5mm, inner ysep=2mm, outer sep=0pt, below=8mm of data] (linear) {\textbf{Linear system from component equations}\\[3pt] \mbox{$N(u)\,\mathbf{k}(u)=0$}};

    \node[diamond, aspect=3.05, draw=black, line width=0.65pt, fill=white, text width=2.7cm, minimum width=4.4cm, minimum height=1.15cm, align=center, inner xsep=1pt, inner ysep=1pt, outer sep=0pt, below=8mm of linear] (rank) { \mbox{$r={\rm rank}_\mathcal{M} N(u)$} };

    \node[draw=black, rectangle, rounded corners=2.2pt, line width=0.65pt, fill=white, text width=6cm, minimum height=1.2cm, align=center, inner xsep=2.5mm, inner ysep=2mm, outer sep=0pt, below=8mm of rank] (kernel) { \textbf{Kernel reconstruction} \\[3pt] \mbox{$K(u)=\sum_{i=1}^{4-r}f_i(u)Q_i(u)$} };

    \node[diamond, aspect=3.05, draw=black, line width=0.65pt, fill=white, text width=2.7cm, minimum width=4.4cm, minimum height=1.15cm, align=center, inner xsep=1pt, inner ysep=1pt, outer sep=0pt, below=8mm of kernel] (full) { Compatible?};
    

    \node[diamond, aspect=2.75, draw=black, line width=0.65pt, fill=white, text width=2.35cm, minimum width=4.4cm, minimum height=1.65cm, align=center, inner xsep=1pt, inner ysep=1pt, outer sep=0pt] (refine) at ($(rank.center)+(6,0)$) {Further relations?};

    \node[draw=black, rectangle, rounded corners=2.2pt, line width=0.65pt, fill=white, text width=6cm, minimum height=0.85cm, align=center, inner xsep=2.5mm, inner ysep=2mm, outer sep=0pt, below=12mm of full] (verified) { \textbf{Verified families} \\ Retain any allowed arbitrary functions};

    \coordinate (exclusionlane) at (-6,2);
    \coordinate (rejectmerge) at (exclusionlane |- full.west);
    \node[draw=black, rectangle, rounded corners=2.2pt, line width=0.65pt, fill=white, text width=4cm, minimum height=0.85cm, align=center, inner xsep=2.5mm, inner ysep=2mm, outer sep=0pt, below=19mm of rejectmerge] (excluded)  { \textbf{Excluded} \\ No solution in this branch};


    \draw[black, line width=0.65pt, -{Latex[length=2.1mm,width=1.4mm]}] (data.south) -- (linear.north); 
    \draw[black, line width=0.65pt, -{Latex[length=2.1mm,width=1.4mm]}] (linear.south) -- (rank.north);
    \draw[black, line width=0.65pt, -{Latex[length=2.1mm,width=1.4mm]}] (rank.south) -- node[right=2pt, fill=white, inner sep=4pt] {$r\leq3$} (kernel.north);  
    \draw[black, line width=0.65pt, -{Latex[length=2.1mm,width=1.4mm]}] (kernel.south) -- (full.north);
    \draw[black, line width=0.65pt, -{Latex[length=2.1mm,width=1.4mm]}](full.south) -- node[left=2pt, fill=white, align=center, inner sep=4pt] {Yes}(verified.north);

    
    \draw[black, line width=0.65pt, rounded corners=2.5pt] (rank.west) -- node[above, fill=white, inner sep=4pt] {$r=4$} (exclusionlane |- rank.west) -- (rejectmerge);
    \draw[black, line width=0.65pt] (full.west) -- node[above, fill=white, inner sep=4pt] {No} (rejectmerge);
    \fill[black] (rejectmerge) circle (1.05pt);
    \draw[black, line width=0.65pt, -{Latex[length=2.1mm,width=1.4mm]}](rejectmerge) -- (excluded.north);

    \coordinate (returnlane) at (6,0);
    \coordinate (returnbottom) at (returnlane |- kernel.east);
    \coordinate (returntop) at (returnlane |- linear.east);
    
    \draw[black, line width=0.7pt, -{Latex[length=2.1mm,width=1.4mm]}] (rank.east)  -- node[above, fill=white, inner sep=4pt] {$r=0$}  (refine.west);
    \coordinate (otherturn) at (refine.north |- full.east);
    
    \draw[black, line width=0.7pt, rounded corners=2.5pt, -{Latex[length=2.1mm,width=1.4mm]}] (refine.north)  -- (returntop) -- node[above=2pt, fill=white, align=center, inner sep=4pt] {Yes} (linear.east);

    \draw[black, line width=0.7pt, rounded corners=2.5pt, -{Latex[length=2.1mm,width=1.4mm]}] (refine.south)  -- (returnbottom) -- node[above=2pt, fill=white, align=center, inner sep=4pt] {No} (kernel.east);

    \coordinate (outcomemerge) at ($(verified.south)+(0,-0.45)$);

\end{tikzpicture}
    \caption{Algorithm for solving the reflection equation for a given $R$-matrix within one branch of boundary data. Reconstructed candidates must reproduce all retained data and satisfy the full reflection equation. In the diagram, the compatibility conditions consists of the compatibility with both the initial conditions and the full reflection equation. }
    \label{fig:workflow}
\end{figure}

The algorithm is summarized in Figure~\ref{fig:workflow}. We will explain the key steps in the following subsections. A representative example will be illustrated in the next subsection. In practice, we implement AI agents to assist with case analysis, derive necessary relations and reconstruct boundary matrices, repeat these steps when needed and verify each resulting family in the full reflection equation.

\subsubsection{Linear system from the component equations}\label{sec:component}
For generality, we write the $R$-matrix as
\begin{equation}
    \check{R}_{12}(u)\:=\:
    \begin{pmatrix}
        r_{11}(u) &r_{12}(u) &r_{13}(u) &r_{14}(u) \\
        r_{21}(u) &r_{22}(u) &r_{23}(u) &r_{24}(u) \\
        r_{31}(u) &r_{32}(u) &r_{33}(u) &r_{34}(u) \\
        r_{41}(u) &r_{42}(u) &r_{43}(u) &r_{44}(u)
    \end{pmatrix}\,,
\end{equation}
and $r_{ij}(0)=\delta_{ij}$ for a regular $R$-matrix. For the general ansatz $K(u)$ given by \eqref{eq:genK},
\begin{equation}
    K_1(u)\:=\:
    \begin{pmatrix}
        a(u) &0 &b(u) &0 \\
        0 &a(u) &0 &b(u) \\
        c(u) &0 &d(u) &0 \\
        0 &c(u) &0 &d(u)
    \end{pmatrix}\,.
\end{equation}
Note that we will not assume $K(u)$ to be regular or invertible. The reflection equation \eqref{eq:rechecked2} will give 16 component equations. For convenience, we introduce
\begin{equation}
    F(u,v)\::=\: \check{R}_{12}(u-v)\, K_1(u)\, \check{R}(u+v)\,,
\end{equation}
and then
\begin{equation}
    F(u,-v)\:=\: \check{R}_{12}(u+v)\, K_1(u)\, \check{R}(u-v)\,.
\end{equation}
Thus, the reflection equation can be rewritten as 
\begin{equation}
     \mathcal{E}[K](u,v) :=\: F(u,v)\,K_1(v) - K_1(v)\,F(u,-v) \:=\:0\,.
\end{equation} 

Each entry of $F(u,v)$ can be explicitly written as
\begin{equation}
\begin{aligned}
    F_{ij}(u,v)\:=\:& a(u) \left[ r_{i1}(u-v)\, r_{1j}(u+v) + r_{i2}(u-v)\, r_{2j}(u+v) \right] \\
    &\ + b(u) \left[ r_{i1}(u-v)\, r_{3j}(u+v) + r_{i2}(u-v)\, r_{4j}(u+v) \right] \\
    &\ + c(u) \left[ r_{i3}(u-v)\, r_{1j}(u+v) + r_{i4}(u-v)\, r_{2j}(u+v) \right] \\
    &\ + d(u) \left[ r_{i3}(u-v)\, r_{3j}(u+v) + r_{i4}(u-v)\, r_{4j}(u+v) \right]\,,
\end{aligned}
\end{equation}
for $i,j = 1,\dots,4$. Therefore, the sixteen components of the reflection equation can be written as
\begin{equation}\label{eq:components}
\begin{aligned}
    a(v)\, F_{ij}(u,v) + c(v)\, F_{i,j+2}(u,v) &\:=\: a(v)\, F_{ij}(u,-v) + b(v)\, F_{i+2,j}(u,-v)\,, \\
    b(v)\, F_{ij}(u,v) + d(v)\, F_{i,j+2}(u,v) &\:=\: a(v)\, F_{i,j+2}(u,-v) + b(v)\, F_{i+2,j+2}(u,-v)\,,\\
    a(v)\, F_{i+2,j}(u,v) + c(v)\, F_{i+2,j+2}(u,v) &\:=\: c(v)\, F_{ij}(u,-v) + d(v)\, F_{i+2,j}(u,-v)\,, \\
    b(v)\, F_{i+2,j}(u,v) + d(v)\, F_{i+2,j+2}(u,v) &\:=\: c(v)\, F_{i,j+2}(u,-v) + d(v)\, F_{i+2,j+2}(u,-v)\,,
\end{aligned}
\end{equation}
for $i,j=1,2$. Note that in specific models, not all of the above equations are independent of each other. As we will see in the example of Non-XYZ-5 in the next section, the independent equations will be significantly smaller than sixteen, and the number depends on the parameters in the given $R$-matrix. Different cases should be discussed separately.

Taking the component equations from the reflection equation at special values of the spectral parameter and taking their differentiation give us a set of linear equations. This linear system is our starting point to find the $K$-matrix solutions. 

We will consider the behaviors of the component equations around $v=0$. To expand the reflection equation about $v=0$, keeping $u$ fixed, we write 
\begin{equation}
    F(u,\pm v)\:=\: F(u,0) \pm v\, \partial_v F(u,0) + \mathcal{O}(v^2)\,.
\end{equation}
where $\partial_v F(u,0)$ means the derivative of $F(u,v)$ with respect to $v$, evaluated at $v=0$. Explicitly, $F(u,0)$ and $\partial_v F(u,0)$ are
\begin{equation}
 \begin{gathered}
    F(u,0)\:=\: \check{R}_{12}(u)\, K_1(u)\, \check{R}_{12}(u)\,,\\
    \partial_v F(u,0) \:=\: \check{R}_{12}(u)\, K_1(u)\, {\check{R}_{12}}^\prime(u) - {\check{R}_{12}}^\prime(u)\, K_1(u)\, \check{R}_{12}(u)\,.
\end{gathered}
\end{equation}
Using \eqref{eq:Kexpan}, we will obtain the following two sets of linear equations
\begin{equation}\label{eq:RElinear}
\begin{gathered}
    \left[ F(u,0), K_1(0) \right]\:=\:0\,,\\
    \partial_v F(u,0)\, K_1(0) + K_1(0)\, \partial_v F(u,0) + \left[ F(u,0), {K_1}^\prime(0)\right]\:=\: 0\,.
\end{gathered}
\end{equation}
Note that $K_1(0):=K(0)\otimes \mathbf{1}_2$ and ${K_1}^\prime(0) := {K}^\prime(0)\otimes \mathbf{1}_2$. In particular, for a regular boundary with normalization such that $K(0) = \mathbf{1}_2$, one can see that the equation $\left[ F(u,0), K_1(0) \right]=0$ holds automatically.

Write the four entries of $K(u)$ as a vector 
\begin{equation}
    \kappa(u)\::=\:\left( a(u), b(u), c(u), d(u) \right)^{\mathsf T}\,,
\end{equation}
and then the equations \eqref{eq:RElinear} can be reorganized and written as a linear system
\begin{equation}\label{eq:linearsys}
    N(u) \, \kappa(u)\:=\: 0 \,,
\end{equation}
where $N(u)$ can be read directly from the coefficients of \eqref{eq:RElinear} in the order $\{a(u), b(u), c(u), d(u)\}$. We are working on the field $\mathcal{M}$ of meromorphic functions near the origin. Denote the rank of $N(u)$ at generic $u$ by $r := {\rm rank}_{\mathcal{M}}N(u)$, thus 
\begin{equation}
    \dim_{\mathcal{M}} \ker N(u)\:=\: 4 - {\rm rank}_{\mathcal{M}}N(u) \:=\:4-r\,.
\end{equation}
In the case of $r=4$, $\ker N(u) = \{0\}$ and therefore the only solution of the linear system is the trivial one, namely $K(u)=0$. Thus, the nontrivial solution exists only when $0\leq r\leq 3$. 

Evaluation at other points provides further linear conditions. Take $v=t$ a finite value and regard $K(t)$ as a constant matrix, then the reflection equation gives
\begin{equation}
    F(u,t) \, K_1(t) \:=\: K_1(t) \, F(u,-t)\,,
\end{equation}
which is also a homogeneous linear equation for $\kappa(u)$. More generally, one may use
\begin{equation}
    \left.{\partial_v}^n \mathcal{E}[K](u,v)\right|_{v=t}\:=\:0\,,\quad n = 0,1,2,\dots\,.
\end{equation}
The additional data we need to solve these linear equations are $K(t), K^\prime(t),\dots,K^{(n)}(t)$. The same construction at $t=0$ introduces higher Taylor coefficients. We only consider these extra linear equations when \eqref{eq:linearsys} are not sufficient.

\subsubsection{Constraints on the initial data}\label{sec:constraints}
To find all possible $K$ matrix solutions to the reflection equation, we shall explore all initial data that are compatible with the reflection equation and the given $R$-matrix.  For simplicity, let us write the initial conditions 
\begin{equation}
    K(0)\:=\:A\,,\quad \text{and}\quad  K^\prime(0)\:=\:B\,,
\end{equation}
and write $A_1\:=\:A\otimes \mathbf{1}_2$ and $B_1\:=\:B\otimes \mathbf{1}_2$.

Expanding $F(u,0)$ around $u=0$ with the bulk Hamiltonian $H=\check{R}^{\prime}(0)$ gives, up to the first order in $u$,
\begin{equation}
    F(u,0)\:=\: A_1 + u \left( B_1 + H A_1 + A_1 H \right) + \mathcal{O}(u^2)\,.
\end{equation}
Thus, the reflection equation at the first order in $u$ is 
\begin{equation}
    \left[B_1, A_1 \right] + \left[ H A_1 + A_1 H, A_1 \right]\:=\:0\,.
\end{equation}
This equation is equivalent to, by the Cayley-Hamilton identity $A^2= \tr(A)\, A -\det(A)\,\mathbf{1}_2$,
\begin{equation}\label{eq:constraint1}
    \left[B,A\right] \otimes \mathbf{1}_2 + \tr (A) \, \left[ H, A_1\right]\:=\:0\,.
\end{equation}
This gives a necessary relation for $A$ and $B$, the compatible condition with the Hamiltonian.

Suppose $\{\mathbf{1}_2, T_1, T_2, T_3\}$ forms a basis of the $2\times 2$ matrices and $T_j$'s are traceless. Then, we can decompose $H$ into
\begin{equation}\label{eq:Hdecompose}
    H\:=\: H_0 \otimes \mathbf{1}_2 + \sum_{j=1}^3 H_j \otimes T_j\,,
\end{equation}
with $H_0 = \frac{1}{2}\tr_2 H$, taking the partial trace over the second factor. Then, the equation \eqref{eq:constraint1} is equivalent to
\begin{equation}\label{eq:comp1}
    \left[ B + \tr(A)\, H_0, A\right]\:=\:0\,, \quad \tr(A)\, [H_j, A]\:=\:0\,, \quad j=1,2,3.
\end{equation}
Further, if there exists some $H_j$ such that $[H_j,A]\neq 0$, then the above equations implies
\begin{equation}
    \tr(A)\:=\:0\,, \quad \text{and} \quad [A,B]\:=\:0\,.
\end{equation}
Such matrix $A$ is necessarily a nonscalar, and every $2\times 2$ matrix that commutes with a nonscalar $A$ is a linear combination of $\mathbf{1}_2$ and $A$, so
\begin{equation}
    B\:=\: \lambda\,A + \mu\,\mathbf{1}_2\,,
\end{equation}
for some $\lambda,\mu\in\mathbb{C}$. The same result for $B$ can be concluded when $A$ is a nonzero nilpotent matrix.

The above assumption that $[H_j,A]\neq 0$ for some $H_j$ also gives a lower bound on the rank of the linear system \eqref{eq:linearsys}, ${\rm rank}_{\mathcal{M}}N(u) \geq 3$. The detailed discussion on this point is in Appendix~\ref{app:bound}.

Now if $[H_j, A]=0$ for all $H_j$, then we are left with $\left[ B + \tr(A)\, H_0, A\right]=0$ as the compatibility condition. However, if $A$ is the identity $\mathbf{1}_2$ (after a normalization), then we need to consider the second equation of \eqref{eq:RElinear}, the second derivative of $K(u)$, $C:=K^{''}(0)/2$, and the second derivative of $R(u)$, $G:=\check{R}^{''}(0)/2$. Then, one can similarly conclude the following compatibility condition
\begin{equation}
    \left[C_1, 2H+B_1 \right] + 2\left[B_1+H,G\right] + \left[ H^2 + \tr (B)\, H, B_1 \right] \:=\:0\,,
\end{equation}
with $C_1 = C\otimes \mathbf{1}_2$. In practice, we may repeat this procedure to get higher order compatibility conditions when needed.

\subsubsection{Kernel reconstruction}
After choosing a proper initial data, we are ready to solve the linear system \eqref{eq:linearsys} over $\mathcal{M}$. If $r={\rm rank} N(u) = 4$, the kernel is zero and the chosen data admit no nonzero solution. If $0\leq r\leq 3$, the kernel is $4-r$, and we will find a complete basis $\{Q_i(u)\,, \, i=1,\dots,4-r\}$ for the kernel so that the general solution to the linear system can be written as
\begin{equation}\label{eq:kernelexp}
    K(u)\:=\: \sum_{i=1}^{4-r} f_i (u) \, Q_i(u)\,.
\end{equation}
The method we apply to find the basis is the Cramer's rule. Please see a short review of this method in Appendix~\ref{app:cramer-rule}.

Suppose $1\leq r \leq 4$, and choose row and column sets $I$ and $J$, each of size $r$, such that
\begin{equation}
    \Delta(u)\:=\: \det N_{I,J}(u) \:\neq\: 0\,,
\end{equation}
where $N_{I,J}(u)$ is the pivot matrix, namely the submatrix of $N(u)$ consisting of the rows indexed by $I$ and the columns indexed by $J$. Let $L=\{1,2,3,4\}-J$ be the free column set. For each $\ell \in L$, set the free entries of a vector $q^{(\ell)}$ by $q^{(\ell)}_{\ell^\prime} = \delta_{\ell\,\ell^\prime}$ for $\ell^\prime \in L$. Then the selected equations determine its pivot entries through
\begin{equation}
    N_{I,J}(u)\, q_J^{(\ell)}\:=\: - N_{I,\{\ell\}}(u)\,.
\end{equation}
Writing $J=\{j_1,\dots,j_r\}$, the Cramer's rule gives
\begin{equation}
    q_{j_s}^{(\ell)}\:=\: \frac{\det \left( \left.N_{I,J}(u)\right|_{s\leftarrow - N_{I,\{\ell\}}(u)} \right) }{\Delta(u)}\,,
\end{equation}
for $s=1,\dots,r$. Here, $\left.N_{I,J}(u)\right|_{s\leftarrow - N_{I,\{\ell\}}(u)}$ means replacing the $s$-th column of the pivot matrix $N_{I,J}(u)$ by the column $-N_{I,\{\ell\}}(u)$. The Cramer's rule guarantee that the vectors $q^{(\ell)}$ will solve the complete linear system. Thus, we can rearrange the vectors $q^{(\ell)}$ into the $2\times 2 $ matrices $Q_1(u),\dots,Q_{4-r}(u)$, which are exactly the $Q_i$'s in \eqref{eq:kernelexp}. Note that the kernel generators may be rescaled by any nonzero meromorphic function. In particular, common zeros or poles can be removed to obtain a holomorphic representative with nonzero value at the origin. 

In particular, when $r=3$, there is a convenient cofactor expression. We can choose three independent rows of $N(u)$ to form $C(u) \in M_{3\times 4}(\mathcal{M})$, and let $C_{\widehat{j}}$ denote the matrix obtained by deleting the $j$-th column of $C(u)$. Then,
\begin{equation}
    q_j(u) \:=\: (-1)^{j-1}\det C_{\widehat{j}}(u)\,,
\end{equation}
and the kernel is generated by 
\begin{equation}
    Q(u) \:=\: \begin{pmatrix}
        q_1(u) & q_2(u) \\
        q_3(u) & q_4(u)
    \end{pmatrix}\,.
\end{equation}

Another special case is when $r=0$, and the standard basis of $\mathcal{M}^4$ gives the four matrix units. Further restrictions will be applied when we look at the compatibility condition.

The kernel $K(u)$ constructed above gives the general solution to the linear system. However, the linear system is obtained by evaluating the reflection equation at $v=0$ and its derivative at $v=0$, where we have used the initial conditions $K(0) = A$ and $K^\prime(0)=B$. This gives the {\it compatibility condition} for $K(u)$ that it should reproduce $K(0)$ and $K^\prime(0)$. Only after the compatibility condition is satisfied, the kernel becomes a real solution to the linear system. For example, in a rank-$3$ case, the kernel in general can be constructed as $K(u) = f(u)\, Q(u)$, and thus we shall have
\begin{equation}
    K(0)\:=\: f(0)\, Q(0)\:=\: A\,, \qquad K^\prime(0)\:=\: f^\prime(0)\, Q(0) + f(0)\, Q^\prime (0)\:=\: B\,.
\end{equation}
The kernel that fails to reproduce the initial data should be excluded. Note that we may also need to consider higher derivatives if necessary.

\subsubsection{Full reflection and completeness}

The linear system \eqref{eq:linearsys} is only a necessary condition for the full reflection equation. Thus, a solution to the linear system provides a candidate solution to the reflection equation. It remains to show whether this candidate solution satisfies the full reflection equation: only when it satisfies the reflection equation, the candidate can be finally promoted to the $K$-matrix solution. After the substitution of \eqref{eq:kernelexp} into $\mathcal{E}[K](u,v)=0$, it gives
\begin{multline}
    \sum_{i,j=1}^{4-r} f_i(u)\, f_j(v) \left[\check{R}_{12}(u-v)\, Q_{i,1}(u)\,  \check{R}_{12}(u+v)\, Q_{j,1}(v) \right. \\
    \left.- Q_{j,1}(v)\, \check{R}_{12}(u+v)\, Q_{i,1}(u)\, \check{R}_{12}(u-v) \right]\:=\:0\,,
\end{multline}
where $Q_{i,1}=Q_i\otimes \mathbf{1}_2$. These bilinear functional equations may relate the coefficient functions, or restrict the remaining constant parameters.

Completeness requires to exhaust the cases to cover the full parameter domain of the $R$-matrix and all admissible boundary data, including cases with exceptional parameters. In each case, we retain the complete kernel, solve the compatibility conditions, and verify the full reflection equation. In this sense, we claim that the families of $K$-matrix solutions exhaust all nonzero meromorphic solutions, up to nonzero meromorphic scalar factors.

\subsection{Conjugation and degeneration of $K$-matrix solutions}\label{sec:relation}
\subsubsection{Conjugation symmetries}\label{sec:conj}

The symmetries of the reflection equation and the transformations relating different $K$-matrix solutions have been studied, for example, in \cite{Ju:1997zza,Liu:1998jd,Regelskis:2018ftt}. In the following, we consider conjugation transformations which leave the bulk $R$-matrix unchanged.

For a given $R$-matrix, suppose $K(u)$ and $\widetilde{K}(u)$ are both solutions satisfying the same reflection equation, and they are related as
\begin{equation}\label{eq:Kconjugation}
    \widetilde{K}(u) \:=\: \rho(u) G(u) K(u) {G(u)}^{-1}\,,
\end{equation}
for $\rho(u) \in \mathcal{M}^\times$ and some invertible matrix $G(u)\in GL_2(\mathcal{M})$.

Suppose there exists $W(u)\in GL_2(\mathcal{M})$, which is independent of $G(u)$, and $G(u)$ acts on the first tensor factor and $W(u)$ acts on the second tensor factor, such that the following conditions hold
\begin{equation}\label{eq:Kconjcond}
\begin{aligned}
    \check{R}_{12}(u\pm v)\, \left( G(u)\otimes W(v) \right) &\:=\: \left( G(v)\otimes W(u)\right) \, \check{R}_{12}(u\pm v) \,,\\
    \check{R}_{12}(u\pm v)\, \left( G(v)\otimes W(u) \right) &\:=\: \left( G(u)\otimes W(v)\right) \, \check{R}_{12}(u\pm v)  \,.
\end{aligned}
\end{equation}
Then the reflection equation will change covariantly under the conjugation \eqref{eq:Kconjugation},
\begin{equation}
\begin{aligned}
    \mathcal{E}[\widetilde{K}](u,v)&\:=\: \mathcal{E}[\rho(u) G(u) K(u) {G(u)}^{-1}](u,v) \\
    &\:=\: \rho(u) \rho(v)\,  \left( G(v)\otimes W(u)\right)\,  \mathcal{E}[K](u,v)\, \left( G(v)\otimes W(u)\right)^{-1} \:=\: 0\,.
\end{aligned}
\end{equation}
Therefore, $\widetilde{K}$ solves the reflection equation if and only if $K$ does. We will say that $\widetilde{K}$ and $K$ are a conjugate pair of reflection equation solutions if such $G$ and $W$ exist.

In this paper, we focus on the regular $R$-matrices, and suppose $\check{R}(u)$ is holomorphic at $u=0$, then the conditions \eqref{eq:Kconjcond} can be further reduced. Differentiating \eqref{eq:Kconjcond} respect $u$ and taking $u=v$ lead to
\begin{equation}
\begin{aligned}
    G^\prime(v)\otimes W(v) - G(v) \otimes W^\prime(v)&\:=\: [G(v)\otimes W(v), H ]\,,\\
    G^\prime(v)\otimes W(v) - G(v) \otimes W^\prime(v)&\:=\: [H, G(v)\otimes W(v)]\,,
\end{aligned}
\end{equation}
which implies
\begin{equation}
    G^\prime(v)\otimes W(v) \:=\: G(v) \otimes W^\prime(v)\,,\quad [G(v)\otimes W(v), H]\:=\:0\,.
\end{equation}
Apply $G^{-1}(v)\otimes W^{-1}(v)$ to the first equation,
\begin{equation}
    G^{-1}(v)G^\prime(v) \otimes \mathbf{1}_2\:=\: \mathbf{1}_2 \otimes W^{-1}(v) W^\prime(v)\,,
\end{equation}
and, taking partial trace on two tensor factors respectively, one can obtain
\begin{equation}
    G^{\prime}(v) \:=\: h(v) G(v)\,,\quad W^{\prime}(v) \:=\: h(v) W(v)\,,
\end{equation}
for $h(v)=\frac{1}{2}\tr \left( G^{-1}(v)G^\prime(v)\right) = \frac{1}{2}\tr \left( W^{-1}(v)W^\prime(v)\right)$. Consequently, 
\begin{equation}
    G(v)\:=\: g(v)\, G_0\,,\quad W(v)\:=\: g(v)\, W_0\,,
\end{equation}
for some nonzero meromorphic function $g(v)$ and constant matrices $G_0, W_0 \in GL_2(\mathbb{C})$, and then the condition \eqref{eq:Kconjcond} reduces to the existence of two constant matrices $G_0$ and $W_0$ such that 
\begin{equation}\label{eq:regularconj}
    \left[\check{R}(u), G_0\otimes W_0\right]\:=\:0\,.
\end{equation}
Expanding this equation in powers of $u$ yields additional constraint equations from the coefficients of $u^k$. For example, the leading terms give a trivial relation, but the $u$-coefficients give
\begin{equation}
    \left[ H, G_0\otimes W_0 \right]\:=\:0\,,
\end{equation}
with $H=\check{R}^\prime(0)$. These relations can be used to find possible candidates $G_0$ and $W_0$, which can be further used to directly check whether they can change the reflection equation covariantly, and thus to find the possible conjugations among the $K$-matrix solutions. We will illustrate in the specific example of Non-XYZ-5 in Section~\ref{sec:nxyz5}.

\subsubsection{Non-regular limit of a regular solution}\label{sec:regnonreg}

Regular $K$-matrices may admit non-regular limits after a scalar normalization. To see this, consider a family of regular solutions $K_{\rm r}(u,s)$ with $u$ the spectral parameter and $s$ the family parameter, satisfying the reflection equation for the given $R$-matrix, with
\begin{equation}
    K_{\rm r}(0,s) = s\mathbf{1}_2\,,\quad s\neq 0\,.
\end{equation}
Assume that $K_{\rm r}(u,s)$ is holomorphic in $(u,s)$ near $(0,0)$ and that 
\begin{equation}
    K_0(u):=\lim_{s\rightarrow 0} K_{\rm s}(u,s)
\end{equation}
is not identically zero. Since the reflection equation involves only finite sums and products of matrix entries, taking the limit at generic $u,v$ gives
\begin{equation}
    \mathcal{E}[K_0](u,v) = \lim_{s\rightarrow 0} \mathcal{E}[K](u,v,s) = 0\,,
\end{equation}
and thus $K_0(u)$ is also a solution to the reflection equation. 

The condition $K_{\rm r}(0,s)=s\mathbf{1}_2$ implies that $K_0(0)=0$. Hence we may write 
\begin{equation}
    K_0(u) = u^\ell A_\ell + \mathcal{O}(u^{\ell+1})\,, \quad \text{for} \ell \geq 1\ \text{ and }\ A_\ell \neq 0\,.
\end{equation}
As discussed before, we can remove the common scalar factor and define
\begin{equation}
    \widetilde{K}(u):= u^{-\ell} K_0(u)\,,
\end{equation}
which is again a solution to the reflection equation with $\widetilde{K}(0) = A_\ell$. If $A_\ell$ is not a scalar matrix, then $\widetilde{K}(u)$ is a non-regular solution, denoted as $\widetilde{K}_{\rm nr}(u)$. 

This phenomenon has appeared in the discussion of boundaries of XXZ in Section~\ref{sec:bdXXZ} and it holds more generally. One can also see this in the results for all fourteen models summarized in Section~\ref{sec:classes}. Therefore, for notational convenience and simplicity, we will encode the regular solution $K_{\rm r}(u,s)$ with $s\neq 0$ and the non-regular solution $\widetilde{K}_{\rm nr}(u)$ in the same expression $K_s(u)$ for any $s\in \mathbb{C}$. The branches of $s\neq 0$ and $s=0$ in $K_s(u)$ correspond to the regular and non-regular solutions, respectively. 

\subsection{Case study: Non-XYZ-5} \label{sec:nxyz5}
The checked $R$-matrix for this model is given
\begin{equation}\label{eq:Rnonxyz5}
    \check{R}_{5}(u)\:=\: 
    \begin{pmatrix}
        1+2\alpha u & \beta u & - \beta u & \beta \gamma u^2 \\
        0   & 1     & 2 \alpha u & \gamma u\\
        0   & 2 \alpha u & 1    & -\gamma u\\
        0   & 0     & 0      & 1+2\alpha u \\
    \end{pmatrix}\,, \quad (\alpha,\beta,\gamma)\in \mathbb{C}^3\,.
\end{equation}
This $R$-matrix is regular and unitary as
\begin{equation}
    \check{R}_5(0)\:=\: \mathbf{1}_4\,,\quad \check{R}_5(u)\,\check{R}_5(-u)\:=\:(1-4\alpha^2 u^2)\mathbf{1}_4\,.
\end{equation}

Let us start with the $K$-matrix of the form \eqref{eq:genK}. As discussed previously, we will look for a representative of $K(u)$ such that $K(0)\neq 0 $, thus we set the initial condition for $K(u)$ as 
\begin{equation} \label{eq:nonxyz5initial}
    K(0)\:=\:
    \begin{pmatrix}
        a_{11} & a_{12} \\
        a_{21} & a_{22} 
    \end{pmatrix}\:=:A\:\neq \:0\,,\quad
    K^\prime(0)\:=\:
    \begin{pmatrix}
        b_{11} & b_{12} \\
        b_{21} & b_{22}
    \end{pmatrix}\:=:B\,.
\end{equation}
One can obtain all the sixteen components of the reflection equations $\mathcal{E}_{ij}[K](u,v)=0$, where $\mathcal{E}_{ij}[K](u,v)$ are defined as \eqref{eq:nonxyzeq1}-\eqref{eq:nonxyzeq4}. Depending on whether $\alpha$ and $\beta+\gamma$ vanish simultaneously, the sixteen component equations will reduce to different sets of equations. 
\begin{itemize}
    \item When $(\alpha,\beta+\gamma)\neq (0,0)$, then from \eqref{eq:nonxyzeq1}-\eqref{eq:nonxyzeq4}, one can derive
    \begin{equation}\label{eq:nonxyzreeq1}
        \left\{\mathcal{E}_{ij}[K](u,v)=0\,,\ i,j=1,\dots,4 \right\} \quad  \Longleftrightarrow \quad \left\{\mathcal{C}_i =0\,,i=1,\dots,6\right\} \,.
    \end{equation}
    \item When $(\alpha,\beta+\gamma)= (0,0)$, one can obtain
    \begin{equation}\label{eq:nonxyzreeq2}
        \left\{\mathcal{E}_{ij}[K](u,v)=0\,,\ i,j=1,\dots,4 \right\}  \quad \Longleftrightarrow \quad \left\{\mathcal{C}_1 =0\,, \ \mathcal{C}_2+\beta\, \mathcal{C}_4 =0\,,\ \mathcal{C}_3+\beta\, \mathcal{C}_5=0\right\}\,.
    \end{equation}
    In particular, if further $\beta=0$, the above equations reduce to $\left\{\mathcal{C}_1=\mathcal{C}_2=\mathcal{C}_3=0\right\}$.
\end{itemize}
In the following, we will discuss these two cases separately. 

\subsubsection{Case $(\alpha,\beta+\gamma)\neq (0,0)$}
With the given initial condition \eqref{eq:nonxyz5initial}, evaluation of $\mathcal{C}_i(u,v)=0$ at $v=0$ gives six homogeneous linear equations for $a(u), b(u), c(u), d(u)$, which are
\begin{equation}\label{eq:nonxyz5_linear1}
\begin{aligned}
    - a_{21}\, a(u) + \left( a_{11} - a_{22} \right) c(u) + a_{21}\, d(u) &\:=\: 0\,,\\
    - a_{21}\, b(u) + \left( a_{12} - \beta\,\gamma\, u^2 a_{21}\right) c(u)&\:=\: 0\,,\\
    a_{12} \, a(u) - \left( a_{11} - a_{22} \right) b(u) - \beta\, \gamma\, u^2 \left( a_{11} - a_{22} \right) c(u) - a_{12}\, d(u)&\:=\: 0\,, \\
    u\, a_{21}\, a(u) - \left(\beta - \gamma \right) u^2 a_{21}\, c(u) + u a_{21}\, d(u)&\:=\:0\,,\\
    u\left(a_{11} - a_{22} \right)\, a(u) - \left(\beta - \gamma \right)u^2 \left(a_{11}-a_{22} \right)\, c(u) + u \left( a_{11} - a_{22} \right) d(u)&\:=\:0\,,\\
    u\, a_{12}\, a(u) - \left( \beta - \gamma\right) u^2 a_{12}\,c(u) + u\, a_{12}\, d(u)&\:=\:0\,.
\end{aligned}
\end{equation}
Further, the first derivative $\left.\partial_{v}\,\mathcal{C}_{i}(u,v)\right|_{v=0} = 0 $ gives another six linear equations
\begin{equation}\label{eq:nonxyz5_linear2}
\begin{aligned}
    - b_{21}\, a(u) + \left( b_{11} - b_{22} \right) c(u) + b_{21}\, d(u)&\:=\:0\,,\\
    - b_{21}\, b(u) + \left(b_{12} - \beta \gamma u^2 b_{21} \right) c(u) &\:=\:0\,,\\
    b_{12}\,a(u) - \left( b_{11} - b_{22} \right) b(u) - \beta \gamma u^2 \left( b_{11} - b_{22} \right) c(u) - b_{12}\,d(u)&\:=\:0\,,\\
    u\, b_{21}\, a(u) - \left[ \left(\beta - \gamma \right)u^2 b_{21} + a_{11} + a_{22} \right] c(u) + u b_{21}\,d(u)&\:=\: 0\,,\\
    \left[ u \left( b_{11} - b_{22} \right) - a_{11} - a_{22} \right] a(u) - \left(\beta - \gamma \right) u^2 \left( b_{11} - b_{22} \right) c(u) &\\ 
    + \left[ u \left( b_{11} - b_{22} \right) + a_{11} + a_{22} \right]d(u) &\:=\: 0\,,\\
    u\,b_{12}\, a(u) - \left( a_{11} + a_{22} \right) b(u) - \left[ \left( \beta - \gamma\right) u^2 b_{12} + \beta \gamma u^2 \left( a_{11}+ a_{22} \right) \right] c(u) + u\,b_{12}\, d(u) &\:=\:0\,.
\end{aligned}
\end{equation}
Therefore, equations~\eqref{eq:nonxyz5_linear1} and~\eqref{eq:nonxyz5_linear2} can be rewritten as the linear system \eqref{eq:linearsys}, where now $N(u)$ is a $12\times 4$ matrix. 

Solving this linear system depends on the possible valid initial conditions for $K(0)=A$ and $K^\prime(0)=B$. It turns out that the initial conditions depend on whether $A$ is a scalar matrix or not. 

\paragraph{I.~$A$ is a scalar matrix.} Suppose $A= s \mathbf{1}_2$ for some $s\neq 0$, {\it i.e.} $a_{11} = a_{22} = s$ and $a_{12}=a_{21}=0$, and then equations~\eqref{eq:nonxyz5_linear1} are automatically satisfied, while equations~\eqref{eq:nonxyz5_linear2} reduces to 
    \begin{equation}
    \begin{aligned}
    b_{21}\left[a(u)-d(u)\right] &\:=\:(b_{11}-b_{22})c(u)\,, \\
    b_{21}\left[b(u)+\beta\gamma u^2c(u)\right] &\:=\:b_{12}\,c(u)\,,\\
    \left(b_{11}-b_{22}\right)\left[b(u)+\beta\gamma u^2c(u)\right] &\:=\: b_{12}\left[a(u)-d(u)\right]\,, \\
    2s\,c(u) &\:=\:u\,b_{21}\left[a(u)+d(u)-(\beta-\gamma)uc(u)\right]\,, \\
    2s\left[a(u)-d(u)\right] &\:=\:u\left(b_{11}-b_{22}\right)\left[a(u)+d(u)-(\beta-\gamma)uc(u)\right]\,,\\
    2s[b(u)+\beta\gamma u^2c(u)] &\:=\:u\, b_{12}\left[a(u)+d(u)-(\beta-\gamma)uc(u)\right]\,.
    \end{aligned}
    \end{equation}
They will not impose any further conditions for $B$, in other words, $B$ can be chosen arbitrary. A direct computation shows that the rank of the above remaining linear system at generic $u\neq 0$ is $r=3$, so $\ker N(u)$ is one-dimensional. In this case, one can directly solve, or by the formula \eqref{eq:cofactor} up to a normalization, one can now directly find that
\begin{equation}\label{eq:nonxyz_K1}
    \begin{aligned}
    K_{\rm r}(u)&\:=\: 
    \begin{pmatrix}
        a(u) & b(u)\\
        c(u) & d(u)
    \end{pmatrix}\\
    &\:=\: \rho_{\rm r}(u) 
    \begin{pmatrix}
        s + \dfrac{b_{11}-b_{22}}{2}u + \dfrac{\beta - \gamma}{2} b_{21}u^2 & b_{12} u - \beta \gamma\, b_{21}\, u^3 \\[4pt]
        b_{21} u & s-\dfrac{b_{11}-b_{22}}{2}u + \dfrac{\beta - \gamma}{2} b_{21}u^2
    \end{pmatrix}\,,
    \end{aligned}
\end{equation}
where $\rho_{\rm r}(u)$ is any scalar function satisfying
\begin{equation}
    \rho_{\rm r}(0) \:=\: 1\,, \qquad \rho_{\rm r}^\prime(0)\:=\: \frac{b_{11}+b_{22}}{2s}\,.
\end{equation}
One can easily check that the $K$-matrix \eqref{eq:nonxyz_K1} satisfies the full reflection equation beyond $u=0$. This $K$-matrix is a regular solution with $K_{\rm r}(0) = s \mathbf{1}_2$ for some $s\neq 0$ and that is why we used the subscript $r$, short for regular. Further,  $K_{\rm r}(u) K_{\rm r}(-u) = \rho_{\rm r}(u) \rho_{\rm r}(-u) D(u)$, where
\[
  D(u) \:=\: s^2 + \left[ s(\beta -\gamma) b_{21} - \frac{\left(b_{11} - b_{22} \right)^2}{4} - b_{12} b_{21} \right]u^2 + \frac{(\beta+\gamma)^2 {b_{21}}^2}{4}u^4 \,.
\]
If we choose
\[
    \rho_{\rm r}(u) \:=\: \frac{s}{\sqrt{D(u)}} \exp \left( \frac{b_{11}+b_{22}}{2s}u\right)\,,
\]
then the $K$-matrix satisfies the boundary unitarity condition $K_{\rm r}(u) K_{\rm r}(-u) = s^2 \mathbf{1}_2$.

\paragraph{II.~$A$ is not a scalar matrix.} As we require $A\neq 0$, that means at least one of $a_{21}$, $a_{11}-a_{22}$ and $a_{12}$ is nonzero, {\it i.e.} $(a_{21}, a_{11}-a_{22}, a_{12})\neq 0$. Otherwise, $A$ will be a scalar and returns to the previous case. First, note that the last three in \eqref{eq:nonxyz5_linear1} can be reorganized as
\begin{equation}
    \begin{aligned}
    u\, a_{21}\left[ a(u) + d(u) - \left( \beta - \gamma \right) u \, c(u) \right]&\:=\: 0\,, \\
    u \left(a_{11} - a_{22}\right)\left[ a(u) + d(u) - \left( \beta - \gamma \right) u \, c(u) \right]&\:=\:0\,, \\
    u\, a_{12}\left[ a(u) + d(u) - \left( \beta - \gamma \right) u \, c(u) \right]&\:=\: 0\,.
    \end{aligned}
\end{equation}
Therefore, the assumption that $A$ is not a scalar leads to the constraint
\begin{equation}
    a(u) + d(u) - \left( \beta - \gamma \right) u \, c(u)\:=\: 0\,.
\end{equation}
This equation at $u=0$ implies that $a_{11} + a_{22} = 0$, namely, $\tr\, A = 0$, which further implies the last three equations in \eqref{eq:nonxyz5_linear2} hold. 

For the remaining six equations, the first three from \eqref{eq:nonxyz5_linear1} and the first three from \eqref{eq:nonxyz5_linear2}, one can compute that
\begin{equation} \label{eq:nonxyz5rank1}
    r\:=\:{\rm rank}\, N(u)\:=\: 2 + {\rm rank} \, 
    \begin{pmatrix}
        a_{21} &a_{11} - a_{22} &a_{12} & 0 \\
        b_{21} &b_{11} - b_{22} &b_{12} & 0
    \end{pmatrix} \,.
\end{equation}
In the above, we have used the condition $a_{11}+a_{22}=0$ to simplify the expression. In order to have nontrivial solutions, or in other words, requiring $r\leq 3$, every $2\times 2$ minor of the $2\times 4$ matrix in \eqref{eq:nonxyz5rank1} should vanish. This means
\begin{equation}
    \begin{aligned}
        a_{21} (b_{11}-b_{22})&\:=\: b_{21} \left( a_{11} - a_{22} \right)\,,\\
        a_{21}\, b_{12}&\:=\: a_{12}\, b_{21}\,,\\
        (a_{11}-a_{22}) b_{12} &\:=\: (b_{11}-b_{22}) a_{12}\,.
    \end{aligned}
\end{equation}
Because of $(a_{21}, a_{11}-a_{22}, a_{12})\neq 0$, one can conclude that
\begin{equation}\label{eq:nonxyz5cp}
    (b_{21}, b_{11}-b_{22}, b_{12}) \:=\: \lambda\, (a_{21}, a_{11}-a_{22}, a_{12})\,,
\end{equation}
for some $\lambda$. This is the compatible condition we should applied on the initial conditions for $B$. 

With the condition~\eqref{eq:nonxyz5cp} satisfied and $(a_{21}, a_{11}-a_{22}, a_{12})\neq 0$, the rank of $N(u)$ at generic $u$ should be exactly $3$. The formula \eqref{eq:cofactor} directly gives the general $K$-matrix in this case, up to a normalization,
\begin{equation}\label{eq:nonxyz_K2}
\begin{aligned}
    K_{\rm nr}(u)&\:=\: \rho_{\rm nr}(u)
    \begin{pmatrix}
        a_{11} + \dfrac{\beta -\gamma}{2} a_{21} u & a_{12} - \beta \gamma a_{21} u^2 \\[2pt]
        a_{21} & a_{22} + \dfrac{\beta - \gamma}{2} a_{21} u
    \end{pmatrix} \\[2pt]
    &\:=\:
    \rho_{\rm nr}(u)\begin{pmatrix}
        a_{11} + \dfrac{\beta -\gamma}{2} a_{21} u & a_{12} - \beta \gamma a_{21} u^2 \\[2pt]
        a_{21} & -a_{11} + \dfrac{\beta - \gamma}{2} a_{21} u
    \end{pmatrix}\,,
\end{aligned}
\end{equation}
with $\rho_{\rm nr}(u)$ a scalar function with $\rho_{\rm nr}(0) = 1$ and $\rho_{\rm nr}^\prime(0) = \lambda$, and the traceless condition is used in the second equation. It is straightforward to verify that \eqref{eq:nonxyz_K2} also satisfies the full reflection equation. Note that this solution \eqref{eq:nonxyz_K2} is not regular because of $\tr A = 0$, but as
\begin{equation}
    K_{\rm nr}(u)\, K_{\rm nr}(-u)\:=\: \rho_{\rm nr}(u) \rho_{\rm nr}(-u) \left[ {a_{11}}^2 + a_{12} a_{21} - \frac{(\beta +\gamma)^2}{4} {a_{21}}^2 u^2 \right]\,,
\end{equation}
it can be normalized to satisfy the boundary unitarity condition if the factor in the bracket  is not identically zero.

\noindent \textbf{Remark:} as discussed in Section~\ref{sec:regnonreg}, note that the non-regular solution $K_{\rm nr}(u)$ can be obtained from $K_{\rm r}(u)$ by taking $s = 0$ and removing a scalar factor. Using the relation \eqref{eq:nonxyz5cp} with $\lambda = 1$,
\begin{equation}
    K_{\rm nr}(u)\:=\: \frac{\rho_{\rm nr}(u)}{u}\lim_{s\rightarrow 0}\frac{K_{\rm r}(u)}{\rho_{\rm r}(u)}\,.
\end{equation}
Thus, we can combine $K_{\rm r}(u)$ and $K_{\rm nr}(u)$ together and write in an uniformed expression
\begin{equation}
    K_s(u)\:=\: \begin{pmatrix}
        s + a u + \dfrac{\beta - \gamma}{2} c u^2 & b u - \beta \gamma c u^3 \\[2pt]
        c u  & s - au + \dfrac{\beta -\gamma}{2} cu^2
    \end{pmatrix}\,,
\end{equation}
with $[s:a:b:c]\in \mathbb{P}^3$ and we have omit the overall scalar factor. Then $K_s(u)$ in the patch $s\neq 0$ gives the regular solution with $a=\frac{b_{11}-b_{22}}{2}, b=b_{12}$ and $c=b_{21}$, while in the patch $s=0$ gives the non-regular solution after removing a overall scalar, with $a=a_{11}, b= a_{12}$ and $c=a_{21}$.

\subsubsection{Case $(\alpha,\beta+\gamma)= (0,0)$}
In this case, the checked $R$-matrix reduces to
\begin{equation}
    \check{R}_5(u)\:=\: 
    \begin{pmatrix}
        1 &\beta u & -\beta u  & -\beta^2 u^2 \\
        0 &1 &0 &-\beta u\\
        0 &0 &1 &\beta u\\
        0 &0 &0 &1
    \end{pmatrix}\,,
\end{equation}
and the equations we need to solve are presented in \eqref{eq:nonxyzreeq2}, which are
\begin{equation}\label{eq:nonxyz5exceptrefeq}
    \begin{aligned}
        c(u)\left(a(v) - d(v) \right) - c(v) \left(a(u)-d(u) \right)&\:=\:0 \,,\\
        c(u) \left[ b(v) - \beta v \left( a(v) + d(v) \right) + \beta^2 v^2 c(v) \right]\qquad & \\
        - c(v) \left[ b(u) - \beta u \left( a(u) + d(u) \right) + \beta^2 u^2 c(u) \right]& \:=\:0\,,\\
        \left(a(u) - d(u) \right)\left[ b(v) - \beta v \left( a(v) + d(v) \right) + \beta^2 v^2 c(v) \right]\qquad  & \\
        - \left(a(v) - d(v) \right) \left[b(u) - \beta u \left(a(u) + d(u) \right) + \beta^2 u^2 c(u) \right]&\:=\:0\,.
    \end{aligned}
\end{equation}
As before, let us consider the evaluation of the above equations and their first derivative at $v=0$, which are
\begin{equation}
    \begin{aligned}
    (a_{11} - a_{22}) c(u) + a_{21}\left(d(u)-a(u)\right)&\:=\:0\,,\\
    a_{12} c(u) - a_{21} \left[ b(u) - \beta u \left( a(u)+d(u) \right) + \beta^2 u^2 c(u) \right]&\:=\:0 \,,\\
    a_{12}\left(a(u) - d(u)\right) - (a_{11} - a_{22}) \left[ b(u) - \beta u \left(a(u) + d(u) \right) + \beta^2 u^2 c(u) \right]&\:=\:0\,,
    \end{aligned}
\end{equation}
and
\begin{equation}
    \begin{aligned}
        (b_{11} - b_{22}) c(u) - b_{21}\left( a(u) - d(u) \right)&\:=\:0 \,,\\
        \left[ b_{12} - \beta \left(a_{11}+a_{22}\right) \right] c(u) - b_{21} \left[ b(u) - \beta u \left( a(u) + d(u) \right) + \beta^2 u^2 c(u) \right]&\:=\:0\,,\\
        \left[b_{12} - \beta \left(a_{11}+a_{22}\right)\right]\left( a(u) - d(u)\right) - \left(b_{11} - b_{22} \right)\left[ b(u) - \beta u \left(a(u) + d(u) \right) + \beta^2 u^2 c(u) \right]&\:=\:0\,.
    \end{aligned}
\end{equation}
The above linear system for $a(u), b(u), c(u), d(u)$ can be reorganized by row and column operations\footnote{Here we have introduced $\left(\mathcal{D}_1(u),\dots, \mathcal{D}_4(u)\right)^{\mathsf T}$ for the simplicity of illustration. In fact, we can directly work on $\left(a(u), b(u), c(u), d(u)\right)^{\mathsf T}$ in a computer.}
\begin{equation}\label{eq:nonxyzeqivlinear}
   \begin{pmatrix}
        -a_{21} & a_{11} - a_{22} & 0 & 0 \\
        0 & a_{12} & - a_{21} & 0\\
        a_{12} &0 & -\left(a_{11} - a_{22} \right) & 0 \\
        - b_{21} & b_{11} - b_{22} &0  & 0 \\
        0 & b_{12}-\beta \left( a_{11}+a_{22}\right) & -b_{21} & 0\\
        b_{12} - \beta \left( a_{11}+a_{22}\right) & 0 & -b_{11}+ b_{22} & 0 
    \end{pmatrix} \begin{pmatrix}
        \mathcal{D}_1(u)\\
        \mathcal{D}_2(u)\\
        \mathcal{D}_3(u)\\
        \mathcal{D}_4(u)
    \end{pmatrix}\:=\: 0\,. 
\end{equation}
where 
\begin{equation}\label{eq:nonxyz5Di}
    \begin{aligned}
    \mathcal{D}_1(u)&:=\:a(u) - d(u)\,,\\
    \mathcal{D}_2(u)&:=\:c(u)\,,\\
    \mathcal{D}_3(u)&:=\:b(u) - \beta u \left( a(u) + d(u) \right)+\beta^2 u^2 c(u)\,,\\
    \mathcal{D}_4(u)&:=\:a(u) + d(u)\,.
    \end{aligned}
\end{equation}
The last column only has zeros and therefore $a(u)+d(u)$ is actually unconstrained. Thus,
\begin{equation}
    r\:=\:{\rm rank}\, N(u) \:=\: {\rm rank}
    \begin{pmatrix}
        -a_{21} & a_{11} - a_{22} & 0 \\
        0 & a_{12} & - a_{21} \\
        a_{12} &0 & -\left(a_{11} - a_{22} \right) \\
        - b_{21} & b_{11} - b_{22} &0 \\
        0 & b_{12}-\beta \left( a_{11}+a_{22}\right) & -b_{21} \\
        b_{12} - \beta \left( a_{11}+a_{22}\right) & 0 & -b_{11}+ b_{22} 
    \end{pmatrix}\,.
\end{equation}
It turns out that there are three situations: $r=0$, $r=2$ and $r=3$, depending on the two triplets and their relations:
\begin{equation}
    \mathbf{a}:=\:\left( a_{11}-a_{22}, a_{21}, a_{12} \right)\,,\quad  \mathbf{b}:=\:\left( b_{11} - b_{22}, b_{21}, b_{12}-\beta \left(a_{11}+a_{22} \right) \right)\,.
\end{equation}
After the careful case study, one can conclude
\begin{equation}
    r\:=\: 
    \begin{cases}
        3\,,  & \mathbf{a} \text{ and } \mathbf{b} \text{ are linearly independent}\,;\\
        2\,, & \mathbf{a} \text{ and } \mathbf{b} \text{ are linearly dependent}, \text{ and } \mathbf{a}\neq 0 \text{ or } \mathbf{b}\neq 0\,; \\
        0\,, & \mathbf{a} = \mathbf{b} = 0\,.\\
    \end{cases}
\end{equation}
One immediate observation is that when the initial condition $A$ is proportional to the identity matrix, then $\mathbf{a} = 0$ and so this initial condition only applies to the case of $r=2$ and $r=0$. 

Let us discuss these three situations below separately.

\vspace{1.5em}
\noindent \textbf{A.~r=3}

This means that $\mathcal{D}_1(u)$, $\mathcal{D}_2(u)$ and $\mathcal{D}_3(u)$ are linearly independent, and so
\begin{equation}
    d(u) \:=\: a(u)\,, \quad c(u) \:=\:0\,,\quad b(u)\:=\: 2 \beta u\, a(u)\,.
\end{equation}
Naively, this gives a $K$-matrix solution having the form
\begin{equation}\label{eq:nonxyz5exK1}
    K(u)\:=\:
    \rho(u)\begin{pmatrix}
        1 & 2 \beta u \\
        0 & 1
    \end{pmatrix}\,,
\end{equation}
but this implies that $\mathbf{a}=0$, which contradicts the required rank-$3$ conditions. This solution should be disregarded in $r=3$. In fact, one can see that
\begin{equation}
    K^\prime(0)\:=\: 
    \begin{pmatrix}
        \rho^\prime(0) & 2\beta \rho(0)\\
        0 &\rho^\prime(0)
    \end{pmatrix}\,,
\end{equation}
which results in $\mathbf{b}=0$. Therefore, the $K$-matrix \eqref{eq:nonxyz5exK1} actually belongs to rank-$0$ case.

\vspace{1.5em}
\noindent \textbf{B.~r=2}

In this case, we can write
\begin{equation}
    \mathbf{a}\:=\:\lambda_1 \left(\xi_1,\xi_2,\xi_3 \right)\,,\quad \mathbf{b}\:=\:\lambda_2 \left(\xi_1,\xi_2,\xi_3 \right)\,,
\end{equation}
for some nonzero vector $\left(\xi_1,\xi_2,\xi_3 \right)\neq 0$ and $\left(\lambda_1, \lambda_2\right)\neq 0$. This is always feasible as, by assumption of rank-2, there is at least one of $\mathbf{a}$ and $\mathbf{b}$ is nonzero. If $\mathbf{a}\neq 0$, then we can just take $\lambda_1=1$. Otherwise, we will take $\lambda_2=1$. Then the linear system \eqref{eq:nonxyzeqivlinear} will further reduces to
\begin{equation}\label{eq:nonxyz5exreduced}
    \begin{aligned}
        - \xi_2 \, \mathcal{D}_1 + \xi_1 \, \mathcal{D}_2&\:=\:0\,,\\
        \xi_3 \, \mathcal{D}_2 - \xi_2 \, \mathcal{D}_3 &\:=\:0\,,\\
        \xi_3 \, \mathcal{D}_1 - \xi_1\, \mathcal{D}_3&\:=\:0\,.
    \end{aligned}
\end{equation}
The left hand sides of these three equations are nothing but the minors of the $2\times 3$ matrix below,
\begin{equation}
    \begin{pmatrix}
        \xi_1 & \xi_2 & \xi_3\\
        \mathcal{D}_1 &\mathcal{D}_2 &\mathcal{D}_3
    \end{pmatrix}\,,
\end{equation}
and thus \eqref{eq:nonxyz5exreduced} implies that $\left( \mathcal{D}_1, \mathcal{D}_2, \mathcal{D}_3 \right)$ is proportional to $\left(\xi_1,\xi_2,\xi_3 \right)$, up to some scalar function, while $\mathcal{D}_4$ remain unconstrained as before. Therefore, the two independent elements in the kernel can be written as, after normalization,
\begin{equation}
   \left( \mathcal{D}_1(u), \mathcal{D}_2(u), \mathcal{D}_3(u),\mathcal{D}_4(u)\right)^{\mathsf T}\:=\: \left(0,0,0, 2 \right)^{\mathsf T} \ \text{or} \   \left( \xi_1,\xi_2,\xi_3,0 \right)^{\mathsf T}\,,
\end{equation}
In this simple example, one can directly derive the kernel. Alternatively, by using Cramer's rule, one can directly construct the kernel generators. The answer will be the same on any chart $\xi_i\neq 0$.

Written in the original functions $a(u), b(u), c(u)$ and $d(u)$ and reorganized in $2\times 2$-matrix, we can find that 
\begin{equation}
    Q_1(u) \:=\: 
    \begin{pmatrix}
        1 &  2\beta u\\
        0 & 1
    \end{pmatrix}
    \,,\quad  \hat{Q}_2(u)\:=\:
    \begin{pmatrix}
        \xi_1/2 & \xi_3 - \beta^2 u^2 \xi_2 \\
        \xi_2 & - \xi_1/2
    \end{pmatrix} \,.
\end{equation}
For convenience, we can use another basis
\begin{equation}
    Q_2(u) :=\: \hat{Q}_2(u) + \beta u \xi_2 Q_1(u)\:=\: \begin{pmatrix}
        \xi_1/2 + \beta u \xi_2 & \xi_3+\beta^2 u^2 \xi_2 \\
        \xi_2 & - \xi_1/2 + \beta u \xi_2 
    \end{pmatrix}
\end{equation}
and the general $K(u)$ is their linear combination over $\mathcal{M}$ as
\begin{equation}\label{eq:nonxyz5except}
\begin{aligned}
    K(u) &\:=\: f(u) Q_1(u) + g(u) Q_2(u)\\
    &\:=\:
    \begin{pmatrix}
        f(u) + \left(\xi_1/2 + \beta u \xi_2 \right) g(u) &  2\beta u\, f(u) + \left(\xi_3 + \beta^2 u^2 \xi_2 \right)g(u) \\
        \xi_2\, g(u) & f(u) + \left(-\xi_1/2 + \beta u \xi_2 \right) g(u)
    \end{pmatrix}\,,
\end{aligned}
\end{equation}
for any meromorphic function $f(u)$ and $g(u)$ satisfying the conditions below, which are from the initial condition \eqref{eq:nonxyz5initial}
\begin{equation}
\begin{gathered}
    a_{11}+a_{22}\:=\: 2 f(0)\,,\\
    \mathbf{a}\:=\:\left(a_{11}-a_{22}, a_{21}, a_{12}\right) \:=\: g(0) \left( \xi_1,\xi_2,\xi_3\right)\,,
\end{gathered}
\end{equation}
and
\begin{equation}
\begin{gathered}
    b_{11}+ b_{22}\:=\: 2 f^\prime (0) + 2 \beta \xi_2 g(0)\,,\\ \mathbf{b}\:=\:\left(b_{11}-b_{22},b_{21},b_{12}-\beta \left( a_{11}+a_{22}\right) \right)\:=\: g^{\prime}(0) \left(\xi_1,\xi_2,\xi_3\right)\,.
\end{gathered}
\end{equation}
We shall remind that the convention for the choice of $\xi_{i}$'s is that: 
\begin{itemize}
    \item[-] $\mathbf{a}=\left( \xi_1,\xi_2,\xi_3\right) $ if $\mathbf{a}\neq 0$, that is $g(0)=1$ while $g^\prime(0)$ can be arbitrary;
    \item[-] $\mathbf{b}=\left( \xi_1,\xi_2,\xi_3\right) $ if $\mathbf{a}= 0$ and $\mathbf{b} \neq 0$, namely $g(0)=0$ and $g^\prime(0)=1$.
\end{itemize}
With the above initial condition satisfied, one can verify the $K$-matrix \eqref{eq:nonxyz5except} satisfy the reflection equation at finite $v$, without any further conditions.

\vspace{1.5em}
\noindent \textbf{C.~r=0}

When $\mathbf{a}=\mathbf{b}=0$, namely, the initial conditions \eqref{eq:nonxyz5initial} can be written more explicitly as
\begin{equation}\label{eq:nonxyz5initial2}
    A\:=\: s \mathbf{1}_2\,,\quad  B \:=\: \begin{pmatrix}
        t & 2 \beta s\\
        0 & t
    \end{pmatrix}\,,
\end{equation}
for some constant $s,t\in\mathbb{C}$, the linear system we started with becomes rank zero, and will apply no constraints. In this situation, we will need to consider more linear relations obtained from higher derivatives at $v=0$ of the reflection equation, or from evaluation at finite $v=v_{*}\neq 0$. Below, we will consider the method through higher derivatives. For notational convenience, we still work with $\mathcal{D}_i(u)$'s defined in \eqref{eq:nonxyz5Di}, and the reduced equations of the reflection equations \eqref{eq:nonxyz5exceptrefeq} can be re-written as
\begin{equation}
\begin{gathered}
    \mathcal{D}_2(u)\,\mathcal{D}_1(v) - \mathcal{D}_2(v)\,\mathcal{D}_1(u)\:=\:0\,,\\
    \mathcal{D}_2(u)\,\mathcal{D}_3(v) - \mathcal{D}_2(v)\,\mathcal{D}_3(u)\:=\:0\,,\\
    \mathcal{D}_1(u)\,\mathcal{D}_3(v) - \mathcal{D}_1(v)\,\mathcal{D}_3(u)\:=\:0\,.
\end{gathered}
\end{equation}
Again, $\mathcal{D}_4(u)$ is unconstrained. The initial conditions \eqref{eq:nonxyz5initial2} are equivalent to
\begin{equation}
    \left(\mathcal{D}_1(0),\mathcal{D}_2(0),\mathcal{D}_3(0)\right)\:=\:0\,, \quad \text{and}\quad \left(\mathcal{D}_1^{\prime}(0),\mathcal{D}_2^{\prime}(0),\mathcal{D}_3^{\prime}(0)\right)\:=\:0\,.
\end{equation}
Therefore, we shall consider higher derivatives of $K(u)$ at $u=0$. Suppose that the expansion of $K(u)$ around the $u=0$ takes the following form
\begin{equation} \label{eq:nonxyz5higherinitial}
    K(u) \:=\: A + u\, B + u^2 C + \cdots + u^{n-1} D + u^n E + \mathcal{O}(u^{n+1})\,, 
\end{equation}
such that 
\begin{equation}
\begin{aligned}
    &\left(\mathcal{D}_1^{(i)}(0),\mathcal{D}_2^{(i)}(0),\mathcal{D}_3^{(i)}(0)\right)\:=\:0\,, \text{ for } i=0,\dots,n-1\,; \\
    &\left(\mathcal{D}_1^{(n)}(0),\mathcal{D}_2^{(n)}(0),\mathcal{D}_3^{(n)}(0)\right)\:=\:(\xi_1,\xi_2,\xi_3) \:\neq\: 0\,.
\end{aligned}
\end{equation}
Therefore, we will have the following linear system
\begin{equation}
\begin{aligned}
    - \mathcal{D}_2^{(n)}(0)\, \mathcal{D}_1(u) + \mathcal{D}_1^{(n)}(0)\,\mathcal{D}_2(u)& \:=\:0\,,\\
    \mathcal{D}_3^{(n)}(0)\, \mathcal{D}_2(u) - \mathcal{D}_2^{(n)}(0)\, \mathcal{D}_3(u)& \:=\:0\,,\\
    \mathcal{D}_3^{(n)}(0)\, \mathcal{D}_1(u) - \mathcal{D}_1^{(n)}(0)\, \mathcal{D}_3(u)& \:=\:0\,,
\end{aligned}\quad 
\Longrightarrow \quad 
\begin{pmatrix}
    - \xi_2 & \xi_1 & 0 \\
    0 & \xi_3 & - \xi_2 \\
    \xi_3 & 0 & - \xi_1 
\end{pmatrix}
\begin{pmatrix}
    \mathcal{D}_1(u) \\
    \mathcal{D}_2(u) \\
    \mathcal{D}_3(u)
\end{pmatrix} \:=\: 0\,.
\end{equation}
This is the same as before, and thus we shall have
\begin{equation}
    K(u) \:=\:
    \begin{pmatrix}
        f(u) + \left(\xi_1/2 + \beta u \xi_2 \right) g(u) &  2\beta u\, f(u) + \left(\xi_3 + \beta^2 u^2 \xi_2 \right)g(u) \\
        \xi_2\, g(u) & f(u) + \left(-\xi_1/2 + \beta u \xi_2 \right) g(u)
    \end{pmatrix}\,,
\end{equation}
with $f(u)$'s and $g(u)$'s behavior at $u=0$ determined by \eqref{eq:nonxyz5higherinitial}.
 
\subsubsection{Conjugation relations}

Since the $R$-matrix \eqref{eq:Rnonxyz5} is regular, we shall need to find the constant matrices $G_0$ and $W_0$ satisfying the constraint \eqref{eq:regularconj}. Note that
\begin{equation}
    \check{R}_5(u)\:=\: \mathbf{1}_4 + u\, H + \beta \gamma\, u^2 E_{12} \otimes E_{12}\,, 
\end{equation}
where $E_{12} = \left(\begin{smallmatrix}0 &1 \\ 0 & 0 \end{smallmatrix}\right)$ \footnote{In this paper, we will use $E_{ij}$ to denote $2\times 2$ matrix units, while use $E^{(4)}_{ij}$ to denote $4\times 4$ matrix units.} and $H=\check{R}_5^\prime(0)$. The constraint \eqref{eq:regularconj} is equivalent to 
\begin{equation}\label{eq:compconstraint}
    \left[ H, G_0\otimes W_0\right]\:=\:0\,,\quad \beta \gamma \left[ E_{12}\otimes E_{12}, G_0\otimes W_0\right]\:=\:0\,.
\end{equation}
The solutions to these equations are summarized in Table~\ref{tab:nonxyz5GW}.

\begin{table}[!htbp]
    \centering
    \renewcommand{\arraystretch}{1.5}
    \setlength{\tabcolsep}{9pt}
    \begin{tabular}{cccc}
        \toprule
        $\alpha$
        & $\beta,\,\gamma$
        & $G_0$
        & $W_0$ \\
        \midrule
        $\alpha=0$
        & $\beta=\gamma=0$
        & $\text{arbitrary in }GL_2(\mathbb C)$
        & $\text{arbitrary in }GL_2(\mathbb C)$ \\ [2pt]
        $\alpha=0$
        & $\beta+\gamma=0,\ \beta\ne0$
        & $\begin{pmatrix}1&g\\0&1\end{pmatrix}$
        & $\begin{pmatrix}1&w\\0&1\end{pmatrix}$ \\  [2pt]
        $\alpha=0$
        & $\beta+\gamma\ne0$
        & $\begin{pmatrix}1&g\\0&1\end{pmatrix}$
        & $\begin{pmatrix}1&g\\0&1\end{pmatrix}$ \\  [2pt]
        \midrule
        $\alpha\ne0$
        & $\beta=\gamma=0$
        & $\text{arbitrary in }{GL}_2(\mathbb C)$
        & $G_0$ \\  [2pt]
        $\alpha\ne0$
        & $\beta\ne\gamma$
        & $\begin{pmatrix}1&g\\0&1\end{pmatrix}$
        & $\begin{pmatrix}1&g\\0&1\end{pmatrix}$ \\  [2pt]
        $\alpha\ne0$
        & $\beta=\gamma\ne0$
        & $\begin{pmatrix}\epsilon&g\\0&1\end{pmatrix}$
        & $\begin{pmatrix}
              \epsilon & g+\dfrac{\beta(\epsilon-1)}{2\alpha}\\[2pt]
              0 & 1
           \end{pmatrix}$ \\
        \bottomrule
    \end{tabular}
    \caption{All invertible constant pairs $(G_0,W_0)$ satisfying $[\check R_5(u),G_0\otimes W_0]=0$ for all $u$, up to independent nonzero scalar multiples of the two factors. Here $g,w\in\mathbb C$ are independent undetermined constants and $\epsilon\in\{1,-1\}$.}
    \label{tab:nonxyz5GW}
\end{table}

Within each case listed above, we shall test the conjugation symmetry among $K$-matrix solutions by applying $G_0$ and $W_0$ and see whether such conjugation preserves the reflection equation. It turns out that, for each pair $(G_0,W_0)$ listed in the Table~\ref{tab:nonxyz5GW}, the reflection equation imposes no further restrictions on the undeterminants $g,w$ and $\varepsilon$, and $G_0$ can transfer one $K$-matrix to another $K$-matrix in the same family. For example, in the case when $\alpha \neq0$ and $\beta = \gamma \neq 0$, taking $\varepsilon = -1$ and $g=0$ gives the parameters transform as
\begin{equation}
    \begin{gathered}
         K_{\rm r}: (b_{11},b_{12},b_{21},b_{22}) \longmapsto (b_{11}, -b_{12},-b_{21},b_{22})\,,\\
         K_{\rm nr}: (a_{11},a_{12},a_{21}) \longmapsto (a_{11}, -a_{12},-a_{21})\,.
    \end{gathered}
\end{equation}
However, a direct computation shows that every $G_0$ listed in Table~\ref{tab:nonxyz5GW} cannot transfer a $K$-matrix to a different family of solutions.

\section{Summary of main results}\label{sec:classes}

The regular difference form of the $R$-matrix for the integrable spin $1/2$ spin chain with nearest-neighbour interactions has been classified in \cite{Vieira:2017vnw,DeLeeuw:2019gxe}. It includes $8$ XYZ-type R-matrices (XYZ-1,$\cdots$, XYZ-8) and $6$ non-XYZ-type R-matrices (non-XYZ-1,$\cdots$, non-XYZ-6). In this section, we present the corresponding $K$-matrices for generic and non-generic parameter choice of these R-matrices.

Before presenting the classification, we introduce notation for several families of $K$-matrices that recur in the special-parameter cases. Let $\mathcal{M}$ be the field of meromorphic functions at $u=0$, and let $K_{\rm all}(u)$ denote the set of all nonzero $2\times 2$ matrices over $\mathcal{M}$, and we also define 
\begin{equation}
    \begin{gathered}
        K_{\rm diag}\:=\: {\rm diag}\left( f(u), g(u)\right) \,, \\
        K_{\rm comm} \:=\: \begin{pmatrix}
            f(u) + a g(u) & b g(u) \\
            c g(u) & f(u) - a g(u)
        \end{pmatrix}\,,\\
        K_{\rm span}(E_{12}) \:=\: \begin{pmatrix}
            f(u) & g(u) \\
            0 & f(u)
        \end{pmatrix}\,, \quad K_{\rm span}(E_{21}) \:=\: \begin{pmatrix}
            f(u) & 0 \\
            g(u) & f(u)
        \end{pmatrix}\,,  \\
        K_{\rm lin} \:=\: \begin{pmatrix}
            s + a u  & b u \\
            c u & s - a u
        \end{pmatrix}\,.
    \end{gathered}
\end{equation}
In the above, $f(u),g(u)\in \mathcal{M}$ are arbitrary meromorphic functions, and $s,a,b,c\in \CC$ are constants, subject to the constraints of $K$-matrix being nonzero. More explicitly,
\begin{itemize}
    \item For $K_{\rm diag}$ and $K_{\rm span}(E_{ij})$, $f(u)$ and $g(u)$ cannot be both identically zero.
    \item For $K_{\rm comm}$, we shall require $f(u) \not \equiv 0$ if $(a,b,c)=(0,0,0)$, and otherwise, $f(u)$ and $g(u)$ cannot be both identically zero.
    \item For $K_{\rm lin}$, $[s:a:b:c]\in \PP^3$.
\end{itemize}
In particular, one can see that $K_{\rm comm}$ consists of all nonzero $K$-matrices satisfying
\begin{equation}
    \left[K(u), K(v)\right]\:=\: 0\,.
\end{equation}

As discussed in Section~\ref{sec:regnonreg}, unless specified otherwise, when we write $K_s(u)$ in this section, it actually consists of two branches, including the regular branch when $s\neq 0$ and the non-regular branch when $s\rightarrow 0$ (after removing a overall scalar factor). 

Throughout this section, when considering non-generic values of the bulk parameters, we generally omit the details of the specialization or how the limits are taken. Whenever necessary, we implicitly remove an overall scalar factor from $\check{R}(u)$ to obtain a finite, nonzero specialization or limit. This factor may depend on the bulk parameters and, for each fixed choice of these parameters prior to taking the limit, is meromorphic in $u$ and not identically zero. Since different solutions or additional families may arise, we present the $K$-matrix solutions for these situations separately.

\subsection{XYZ-type models}

\subsubsection{XYZ-1}
 The checked $R$-matrix of XYZ-1 model is
\begin{equation}
    \check{R}\:=\:{\rm diag}(e^{\alpha_1u},e^{\gamma_2u},e^{\gamma_1u},e^{\alpha_2u}).
\end{equation}
Let $\lambda=\alpha_1-\gamma_1$ and $\mu=\gamma_2-\alpha_2$.

\paragraph{Generic parameters} In this case, we consider the generic $\lambda$ and $\mu$ with $\lambda\neq \mu$. There are two families of $K$-matrices that solve the reflection equation. The first family is given by $K_{\rm diag}$. The second family is given as
\begin{equation}\label{eq:XYZ-1-gen}
    K_s(u)\:=\: \frac{1}{\lambda- \mu} \begin{pmatrix}
        (a+s \lambda) e^{-\mu\, u} - (a + s\mu) e^{-\lambda\, u} & b\, \sinh \left( (\lambda - \mu)u \right) \\
        c\, \sinh\left((\lambda-\mu)u \right) & (a+s \lambda) e^{\mu\, u} - (a + s\mu) e^{\lambda\, u}
    \end{pmatrix}\,,
\end{equation}
where $[s:a:b:c]\in \PP^3$. In the case when $(b,c)=(0,0)$, these two families of $K$-matrices coincide with each other. One can actually further rewrite the above solution fully in terms of hyperbolic functions as below
\begin{multline}\label{eq:XYZ-1-genprime}
    K_s(u)\:=\: \frac{1}{\lambda- \mu}\\
    \times \begin{pmatrix}
        e^{-\frac{\lambda+\mu}{2}u}\left( s (\lambda-\mu)\cosh\left( \frac{\lambda-\mu}{2} u\right) + a^\prime \sinh\left(\frac{\lambda- \mu}{2}u \right) \right) & b\, \sinh \left( (\lambda - \mu)u \right) \\
        c\, \sinh\left((\lambda-\mu)u \right) & e^{\frac{\lambda+\mu}{2}u}\left( s (\lambda-\mu)\cosh\left( \frac{\lambda-\mu}{2} u\right) - a^\prime \sinh\left(\frac{\lambda- \mu}{2}u \right) \right)
        \end{pmatrix}\,,
\end{multline}
with $a^\prime = 2a + s (\lambda +\mu)$. 

\paragraph{Non-generic parameters I: $\bm{\lambda=\mu\neq 0}$} In this case, the checked $R$-matrix becomes
\begin{equation}
    \check{R}(u)\:=\:{\rm diag}(e^{(\gamma_{1}+\lambda)u},e^{(\alpha_{2}+\lambda)u},e^{\gamma_{1}u},e^{\alpha_{2}u})\,.
\end{equation}
There are still two families of solutions: $K_{\rm diag}(u)$ and
\begin{equation}\label{eq:XYZ-1-nongen}
    K^{\rm I}(u)\:=\:\begin{pmatrix}f(u) & b\, g(u)\\
    c\, g(u) & e^{2\lambda u}f(u)-a e^{\lambda u} g(u)
\end{pmatrix}
\end{equation}
with $f(u), g(u)\in\mathcal{M}$ not being identically zero simutaneously and $a,b,c\in\CC$. 

\paragraph{Non-generic parameters II: $\bm{\lambda=\mu= 0}$} On this special loci, the checked $R$-matrix reduces to
\begin{equation}
    \check{R}(u)\:=\:{\rm diag}(e^{\gamma_{1}u},e^{\alpha_{2}u},e^{\gamma_{1}u},e^{\alpha_{2}u})\,,
\end{equation}
and the only $K$-matrix solution is given by $K_{\rm comm}$.

\subsubsection{XYZ-2} 
The checked $R$-matrix is
\begin{equation}\label{eq:rmat-xyz-2}
    \check{R}\:=\:\frac{1}{\sinh\eta}\begin{pmatrix}\sinh(\eta+\omega u) & 0 & 0 & 0\\
0 & e^{-\nu u}\sinh\eta & \kappa^{-1}\sinh(\omega u) & 0\\
0 & \kappa\sinh(\omega u) & e^{\nu u}\sinh\eta & 0\\
0 & 0 & 0 & \sinh(\eta+\omega u)
\end{pmatrix}
\end{equation}

\paragraph{Generic parameters} For generic parameter with  $\kappa\omega\sinh\eta\neq 0$,
the $K$-matrices are given by
\begin{equation}\label{eq:XYZ-2-gen}
K_s(u)\:=\: 
\begin{pmatrix}
    e^{\nu u} \left( s \cosh (\omega u) + a \sinh (\omega u)\right) & b \sinh(2 \omega u) \\
    c \sinh(2\omega u) & e^{-\nu u} \left( s \cosh(\omega u) - a \sinh(\omega u) \right)
\end{pmatrix}\,,
\end{equation}
where $[s:a:b:c]\in \PP^3$.

\paragraph{Non-generic parameters I: $\bm{\sinh\eta \rightarrow 0 ,  \kappa \omega \neq 0}$} In this limit, the  $R$-matrix becomes
\begin{equation}
    \check{R}_\epsilon \:=\:\begin{pmatrix}
        \epsilon & 0 & 0 & 0\\
        0 & 0 & \kappa^{-1} & 0\\
        0 & \kappa & 0 & 0\\
        0 & 0 & 0 & \epsilon 
    \end{pmatrix}\,, \quad \text{for } \epsilon = \pm\,,
\end{equation}
and the K-matrix solution are given by $K_{\rm all}$.

\paragraph{Non-generic parameters II: $\bm{\omega = 0, \kappa \sinh \eta \neq 0}$} The checked $R$-matrix becomes the diagonal matrix
\begin{equation}\label{eq:XYZ2-omega0}
    \check{R}(u)\:=\:{\rm diag}(1,e^{-\nu u},e^{\nu u},1)\,.
\end{equation}
This is just the XYZ-1 model specialized on $\lambda=\mu = -\nu$, and we shall not repeat the results here.

\paragraph{Non-generic parameters III: $\bm{e^\eta\to 0 \text{ or }\infty}$, and $\bm{\omega\neq 0}$} Although the two limits of $e^\eta\to 0$ or $\infty$ are two different cases that we need to consider separately, it turns out their $K$-matrix solutions are the same and therefore we present the results together. In both limits, there are three situations depending on the form of the resulting checked $R$-matrix:
\begin{itemize}
    \item There are both diagonal entries and one off-diagonal entry left in the reduced checked $R$-matrix, 
    \begin{multline}
    \check{R}_{\epsilon,ij}(u)\:=\: {\rm diag}\left(e^{\epsilon\omega u}, e^{-\nu u}, e^{\nu u}, e^{\epsilon\omega u}\right) + \rho \sinh (\omega u) E^{(4)}_{ij}\,,\\
    \text{for } \epsilon = \pm\,,\ \text{and}\ (i,j)=(2,3)\ \text{or}\ (3,2)\,, 
    \end{multline}
    where $\rho\neq 0$ and it is defined as below
    \begin{equation}\label{eq:rhoij}
        \left( \frac{1}{\kappa \sinh \eta}, \frac{\kappa}{\sinh \eta}\right) \to \begin{dcases}
            (\rho,0) & \text{if } (i,j)=(2,3)\\
            (0,\rho) & \text{if } (i,j)=(3,2)
        \end{dcases}\,.
    \end{equation}
    For all the above four $R$-matrix, the $K$-matrix solution is given by
    \begin{equation}\label{eq:xyz-2III1}
        K^{\rm III}_{s}(u) \:=\: \begin{pmatrix}
            e^{\nu u}\left( s\cosh(\omega u) + a \sinh(\omega u) \right) & b \sinh (2\omega u) \\
            c\sinh(2\omega u) & e^{-\nu u}\left( s\cosh(\omega u) - a \sinh(\omega u)  \right) 
        \end{pmatrix}\,,
    \end{equation}
    for $[s:a:b:c]\in \PP^3$. Note that this is the same as the $K$-matrix \eqref{eq:XYZ-2-gen} in the generic case.
    \item Only diagonal entries are retained and off-diagonal entries vanish in the reduce $R$-matrix, which is
    \begin{equation}
    \check{R}_{\epsilon}(u) \:=\: {\rm diag}\left( e^{\epsilon \omega u}, e^{-\nu u}, e^{\nu u}, e^{\epsilon\omega u} \right)\,,\quad \text{for } \epsilon = \pm\,.
    \end{equation}
    This coincides with the XYZ-1 mode with $\lambda = \epsilon \omega - \nu$ and $\mu = -\epsilon \omega - \nu$. Here, $\lambda -\mu = 2 \epsilon \omega \neq 0$ by assumption. 
    \item One off-diagonal entry survives while the other entries vanish, and after removing the scalar factor we shall have
    \begin{equation}
        \check{R}_{\epsilon}(u)\:=\:E^{(4)}_{23} \quad \text{or} \quad E^{(4)}_{32}\,.
    \end{equation}
    Then the corresponding $K$-matrix solutions are given by $K_{\rm all}$.
\end{itemize}

\paragraph{Non-generic parameters IV: $\bm{\omega = 0}$ and $\bm{\sinh \eta \to 0}$} In this case, we shall keep $\nu$ fixed and $\kappa\neq 0$. Take $\eta \rightarrow \eta_0 \in i \pi \ZZ$, the rational $(\eta - \eta_0)/\omega \rightarrow \zeta$, and denote $\epsilon = \cosh \eta_0 = \pm 1$. 
\begin{itemize}
    \item When $\zeta \neq 0$ and finite, multiplying by $\sinh\eta/\omega$, the checked $R$-matrix becomes
    \begin{equation}\label{eq:XYZ-2-etaomega}
    \check{R}_{\epsilon}(u)\:=\:\begin{pmatrix}
    \zeta+u & 0 & 0 & 0\\
    0 & \zeta e^{-\nu u} & \epsilon u/\kappa & 0\\
    0 & \epsilon \kappa u & \zeta e^{\nu u} & 0\\
    0 & 0 & 0 & \zeta +u
    \end{pmatrix}\,.
    \end{equation}
    Then, the $K$-matrix solution is 
    \begin{equation}\label{eq:XYZ-2IV1}
        K^{\rm IV}_s(u)\:=\:\begin{pmatrix}
            e^{\nu u}(s+ a u) & b u \\
            c u & e^{-\nu u}(s - a u) 
        \end{pmatrix}\,,\quad [s:a:b:c]\in \PP^3\,.
    \end{equation}
    Further, if $\nu = 0$, then the $K$-matrix solution is just \eqref{eq:XYZ-2IV1} after taking $\nu = 0$.
    \item When $\zeta = 0$, the checked $R$-matrix can be further simplified to, after removing a common scalar,
    \begin{equation}\label{eq:XYZ-2-etaomega2}
    \check{R}_{\epsilon}(u)\:=\:\begin{pmatrix}
    1 & 0 & 0 & 0\\
    0 & 0 & \epsilon\kappa^{-1} & 0\\
    0 & \epsilon\kappa & 0 & 0\\
    0 & 0 & 0 & 1
    \end{pmatrix}\,,
    \end{equation}
    and the $K$-matrix solution is given by $K_{\rm all}$.
    \item When $\zeta \rightarrow \infty$, then after a proper normalization the $R$-matrix becomes
    \begin{equation}
        \check{R}(u)\:=\: {\rm diag}\left( 1, e^{-\nu u}, e^{\nu u},1\right)\,.
    \end{equation}
    This returns to the Case~II, which is also the XYZ-1 model specialized on $\lambda=\mu = -\nu$.
\end{itemize}

\paragraph{Non-generic parameters V: $\bm{\omega\to 0}$ with $\bm{\omega/(\kappa \sinh\eta)}$ or $\bm{\omega \kappa/ \sinh\eta}$ fixed} Let us first take $\nu \neq 0$ and take the limit $\omega\to 0$, then the reduced $R$-matrix is
\begin{equation}
    \check{R}_{\chi,ij}(u)\:=\:{\rm diag}(1,e^{-\nu u},e^{\nu u},1)+\chi uE^{(4)}_{ij},\quad(i,j)=(2,3)\ \text{or}\ (3,2)\,,
\end{equation}
for some $\chi \neq 0$, depending on 
\begin{equation}
\left( \frac{\omega }{\kappa \sinh \eta}, \frac{\omega \kappa }{\sinh \eta} \right) \to 
\begin{dcases}
    (\chi,0)  & \text{if } (i,j) = (2,3)\\
    (0,\chi)  & \text{if } (i,j) = (3,2)
\end{dcases}\,.
\end{equation}
For $(i,j) = (2,3)$, there are two families of $K$-matrix solutions. The first one is the same in both cases, and it is given as
\begin{equation}
    K^{\rm V}_{1,s}\:=\: \begin{pmatrix}
        e^{\nu u}( s + a u ) & b u\\
        c u & e^{-\nu u}(s - a u)
    \end{pmatrix}\,,\quad [s:a:b:c]\in \PP^3\,.
\end{equation}
The second families of $K$-matrices are given by
\begin{equation}
    K^{\rm V}_{2}(u)\:=\:
    \begin{pmatrix}
        f(u) e^{\nu u} &g(u) \\
        0 & f(u) e^{-\nu u}
    \end{pmatrix}\\
\end{equation}
where $f(u), g(u)\in \mathcal{M}$ are not both identically zero. When $\nu = 0$, the first solution $K^{\rm V}_{1,s}$ reduces to $K_{\rm lin}$, while the second solution $K^{\rm V}_{2}(u)$ reduces to $K_{\rm span}(E_{12})$.

For the situation when $(i,j) = (3,2)$, the $K$-matrices can be obtained by transposing the corresponding $K$-matrices for $(i,j) = (2,3)$.

\paragraph{Non-generic parameters VI: $\bm{\kappa\to 0}$ or $\bm{\infty}$} For fixed $\omega, \eta, \nu$ with $\omega\sinh\eta\neq 0$, the $R$-matrix in the limits of $\kappa\to 0$ and $\kappa\to \infty$ reduces to $E_{23}^{(4)}$ and $E_{32}^{(4)}$, respectively, after removing a scalar factor, then the $K$-matrix solution is given by $K_{\rm all}$.

\subsubsection{XYZ-3}
The checked $R$-matrix for XYZ-3 is 
\begin{equation}\label{eq:R-XYZ-3}
    \check{R}=\frac{1}{\sinh\eta}\begin{pmatrix}\sinh(\eta+\omega u) & 0 & 0 & 0\\
0 & e^{-\nu u}\sinh\eta & \kappa^{-1}\sinh(\omega u) & 0\\
0 & \kappa\sinh(\omega u) & e^{\nu u}\sinh\eta & 0\\
0 & 0 & 0 & \sinh(\eta-\omega u)
\end{pmatrix}.
\end{equation}

\paragraph{Generic parameters} We consider the generic parameters with $\kappa \omega \sinh(2\eta)\neq 0$, and the $K$-matrix solutions is given by
\begin{equation}\label{eq:XYZ3gen-K}
    K_s(u)\:=\: \begin{pmatrix}
        e^{\nu u} \left( s \cosh (\omega u) + a \sinh(\omega u)  \right) &0 \\
        0 &e^{- \nu u} \left( s \cosh (\omega u) - a \sinh(\omega u)  \right)
    \end{pmatrix}\,,
\end{equation}
where $[s:a]\in \PP^1$.

\paragraph{Non-generic parameters I: $\bm{\sinh\eta \to 0}$ with $\bm{\kappa \omega \neq 0}$} In this case, $\eta \to \eta_0\in \pi i \mathbb{Z}$ and denote $\epsilon=\cosh \eta_0 = \pm$, after removing a scalar factor the checked $R$-matrix becomes 
\begin{equation}
    \check{R}_\epsilon (u)\:=\:\left(\begin{array}{cccc}
\epsilon & 0 & 0 & 0\\
0 & 0 & \kappa^{-1} & 0\\
0 & \kappa & 0 & 0\\
0 & 0 & 0 & -\epsilon
\end{array}\right)\,,
\end{equation}
and then the $K$-matrix solution is $K_{\rm diag}$.

\paragraph{Non-generic parameters II: $\bm{\cosh\eta=0, \kappa \omega \neq 0}$} In this case, the checked $R$-matrix becomes 
\begin{equation}
    \check{R}_{\epsilon}(u) \:=\:
    \begin{pmatrix}
        \cosh(\omega u) &0 &0 &0\\
        0 &e^{-\nu u} &\epsilon i \kappa^{-1} \sinh(\omega u) & 0 \\
        0 &\epsilon i \kappa \sinh(\omega u) & e^{\nu u} & 0 \\
        0 &0 &0 &\cosh(\omega u)
    \end{pmatrix}\,,\quad \epsilon =\pm 1\,.
\end{equation}
This $R$-matrix coincides the generic case of XYZ-2 with $\cosh\eta=0$, and thus the $K$-matrix solution is also given by \eqref{eq:XYZ-2-gen}.

\paragraph{Non-generic parameters III: $\bm{\omega=0, \kappa \sinh \eta \neq 0}$}
In this case, the checked $R$-matrix becomes
\begin{equation}
    \check{R}(u) \:=\: {\rm diag}\left( 1, e^{-\nu u}, e^{\nu u}, 1 \right)\,,
\end{equation}
which again coincides with the XYZ-1 model at $\lambda=\mu = -\nu$.

\paragraph{Non-generic parameters IV: $\bm{e^\eta\to 0\ \text{or}\ \infty}$ and $\bm{\omega \neq 0}$} Similar to the Case~III of XYZ-2, we shall consider three situations depending on the form of the reduced checked $R$-matrix:
\begin{itemize}
    \item It has both diagonal entries and one off-diagonal entry, and the reduced checked $R$-matrix takes the form
    \begin{multline}
        \check{R}_{\epsilon,ij}(u) \:=\: {\rm diag}\left( e^{\epsilon \omega u}, e^{-\nu u}, e^{\nu u}, e^{-\epsilon \omega u} \right) + \rho \sinh(\omega u) E^{(4)}_{ij}\,,\\
        \text{for}\ \epsilon = \pm 1\,,\ \text{and}\ (i,j) = (2,3)\ \text{or}\ (3,2)
    \end{multline}
    with $\rho\neq 0$ defined as in \eqref{eq:rhoij}. For $\check{R}_{\epsilon,23}(u)$, there are two families of $K$-matrix solutions:
    \begin{equation}
    \begin{gathered}
    K_{1,s}^{\rm IV}(u)\:=\: \begin{pmatrix}
        e^{\nu u} \left( s \cosh (\omega u) + a \sinh(\omega u)  \right) & b \sinh(2\omega u) \\
        0 & e^{-\nu u}\left( s \cosh(\omega u) - a\sinh(\omega u) \right)
    \end{pmatrix}\,,\\
    K_{2}^{\rm IV}(u)\:=\: \begin{pmatrix}
        f(u) & g(u) \\
        0 & e^{2(\epsilon \omega - \nu)u} f(u)
    \end{pmatrix}\,,
    \end{gathered}
    \end{equation}
    where $[s:a:b]\in \PP^2$ and $f(u),g(u)\in \mathcal{M}$ are not both identically zero. The $K$-matrices for $\check{R}_{\epsilon,32}$ can be obtained by transposing the above $K_{1,s}^{\rm IV}(u)$ and $K_{2}^{\rm IV}(u)$.
    \item The reduce checked $R$-matrix only has diagonal entries, which becomes
    \begin{equation}
        \check{R}_{\epsilon}(u)\:=\: {\rm diag}\left( e^{\epsilon \omega u}, e^{-\nu u}, e^{\nu u}, e^{-\epsilon \omega u} \right)\,,
    \end{equation}
    and this is the XYZ-1 with $\lambda = \mu = \epsilon \omega - \nu$.
    \item The reduced checked $R$-matrix only has one off-diagonal entry, and it becomes $E^{(4)}_{23}$ or $E^{(4)}_{32}$. The corresponding $K$-matrices $K_{\rm all}$.
\end{itemize}

\paragraph{Non-generic parameters V: $\bm{\omega\to 0}$ and $\bm{\sinh \eta \to 0}$} This is similar to the Case~IV of XYZ-2. We also start with fixed $\nu$ and $\kappa \neq 0$, and take $\eta \to \eta_0 \in i \pi \ZZ$ and $\epsilon = \cosh \eta_0 = \pm$ with $(\eta - \eta_0 )/\omega \to \zeta$. 
\begin{itemize}
    \item When $\zeta \neq 0$ and finite, the reduced checked $R$-matrix is the same as \eqref{eq:XYZ-2-etaomega}, except the last entry should be replaced by $\zeta - u$. Then, the $K$-matrix solutions are given by
    \begin{equation}\label{eq:XYZ3V-K}
        K^{\rm V}_s\:=\: \begin{pmatrix}
            e^{\nu u}(s+a u) & 0 \\
            0 & e^{-\nu u}(s-a u)
        \end{pmatrix}\,,\quad [s:a] \in \PP^1\,.
    \end{equation}
    \item When $\zeta = 0 $, the checked $R$-matrix is given by \eqref{eq:XYZ-2-etaomega2} with last entry replaced by $-1$. The $K$-matrices are $K_{\rm diag}$.
    \item When $\zeta \to \infty$, this reproduces the XYZ-1 model at $\lambda=\mu = -\nu$.
\end{itemize}

\paragraph{Non-generic parameters VI: $\bm{\omega\to 0}$ with $\bm{\omega/(\kappa \sinh\eta)}$ or $\bm{\omega \kappa/ \sinh\eta}$ fixed} This is the same as the Case~V of XYZ-2 model, and we shall not repeat the discussion here.

\paragraph{Non-generic parameters VII: $\bm{\kappa\to 0}$ or $\bm{\infty}$} For fixed $\omega,\eta,\nu$ with $\omega\sinh\eta\neq 0$, we take $\kappa\to 0$ or $\kappa\to \infty$, and the checked $R$-matrix becomes $E_{23}^{(4)}$ or $E_{32}^{(4)}$. So the $K$-matrices are given by $K_{\rm all}$.

\subsubsection{XYZ-4} The checked $R$-matrix is
\begin{equation}
    \check{R}\:=\:\begin{pmatrix}\cosh(\beta u) & 0 & 0 & 2\kappa\sinh(\nu u)\\
0 & e^{-\nu u} & -\sinh(\beta u) & 0\\
0 & \sinh(\beta u) & e^{\nu u} & 0\\
0 & 0 & 0 & \cosh(\beta u)
\end{pmatrix}.
\end{equation}

\paragraph{Generic parameters} In this model, the generic parameters means $\beta\nu\kappa\neq 0$ and $\nu/\beta\not\in \{\pm1,\pm2\}$. There is no regular $K$-matrix solution and the only non-zero $K$-matrix solution is 
\begin{equation}
\label{eq:xyz4-nr}
    K_{\rm nr}(u) \:=\: E_{12} \:=\: \begin{pmatrix}
        0 &1 \\
        0 &0
    \end{pmatrix}\,.
\end{equation}

\paragraph{Non-generic parameters I: $\bm {\nu=\pm \beta, \pm 2\beta}$ and $\bm{\beta \kappa \neq 0}$} Let $\nu = m \beta$ for $m\in {\pm 1, \pm 2}$, and then the checked $R$-matrix becomes
\begin{equation}
    \check{R}_{m}(u)\:=\:\begin{pmatrix}\cosh(\beta u) & 0 & 0 & 2\kappa\sinh(m\beta u)\\
    0 & e^{-m\beta u} & -\sinh(\beta u) & 0\\
    0 & \sinh(\beta u) & e^{m\beta u} & 0\\
    0 & 0 & 0 & \cosh(\beta u)
    \end{pmatrix}\,.
\end{equation}
Depending on the choice of $m$, the $K$-matrix solutions are given by
\begin{equation}
\label{eq:xyz4-I}
K^{\rm I}_{s}(u) \:=\:
\begin{dcases}
    \begin{pmatrix}
        s & b\sinh(2\beta u)\\
        0 & s
    \end{pmatrix} & \text{for}\ m = \pm 1 \\
    \begin{pmatrix}
        s e^{\nu u/2} & b \sinh(2\beta u) \\
        0 & s e^{-\nu u/2}
    \end{pmatrix} & \text{for}\ m = \pm 2
\end{dcases}\,,
\end{equation}
where $[s:b]\in \PP^1$.

\paragraph{Non-generic parameters II: $\bm{\beta=0}$ and $\bm{\nu \kappa \neq 0}$} On this loci, the checked $R$-matrix reduces to
\begin{equation}
    \check{R}(u)\:=\: {\rm diag}\left(1,e^{-\nu u},e^{\nu u},1\right)+2 \kappa \sinh(\nu u)E^{(4)}_{14}\,,
\end{equation}
which has two families of $K$-matrix solutions:
\begin{equation}
    K^{\rm II}_{1,s} \:=\: \begin{pmatrix}
        s \cosh(\nu u) + a \sinh(\nu u) & b\sinh(2\nu u) \\
        0 & s \cosh(\nu u) - a \sinh(\nu u)
    \end{pmatrix}\,,
\end{equation}
for $[s:a:b]\in \PP^2$, and
\begin{equation}
    K^{\rm II}_{2}\:=\: \begin{pmatrix}
        e^{2\nu u} f(u) & g(u) \\
        0 &f(u)
    \end{pmatrix}\,,
\end{equation}
where $f(u)$ and $g(u)$ are not identically zero simultaneously.

\paragraph{Non-generic parameters III: $\bm{\nu\to 0}$ and $\bm{\beta \neq 0}$ with $\bm{2\kappa \nu \to \rho \neq 0}$ } The $R$-matrix becomes
\begin{equation}
    \check{R}(u)\:=\:
    \begin{pmatrix}
    \cosh(\beta u) & 0 & 0 & \rho u\\
    0 & 1 & -\sinh(\beta u) & 0\\
    0 & \sinh(\beta u) & 1 & 0\\
    0 & 0 & 0 & \cosh(\beta u)
\end{pmatrix}\,.
\end{equation}
There are two families of $K$-matrix solutions for this checked $R$-matrix, which are 
\begin{equation}\label{eq:XYZ-4-nu0}
\begin{aligned}
    K^{\rm III}_{1,s}(u) &\:=\:\begin{pmatrix}
        s & b \sinh(\beta u) \\
        0 & s
    \end{pmatrix}\,, \quad [s:b]\in \PP^1\,,\\
    K^{\rm III}_{2}(u)&\:=\:
    \begin{pmatrix}
    a & b\cosh(\beta u)\\
    0 & -a
    \end{pmatrix}\,, \quad [a:b]\in \PP^1\,.
\end{aligned}
\end{equation}

\paragraph{Non-generic parameters IV: $\bm{\kappa \nu = 0}$ and $\bm{\beta}\neq 0$} The checked $R$-matrix reduces to
\begin{equation}
    \check{R}(u)\:=\:
    \begin{pmatrix}
    \cosh(\beta u) & 0 & 0 & 0\\
    0 & e^{-\nu u} & -\sinh(\beta u) & 0\\
    0 & \sinh(\beta u) & e^{\nu u} & 0\\
    0 & 0 & 0 & \cosh(\beta u)
    \end{pmatrix}\,,
\end{equation}
which coincides with the checked $R$-matrix \eqref{eq:rmat-xyz-2} at $\eta = i \pi /2 $, $\kappa_{XYZ-2} = i$ and $\omega =\beta $.
The $K$-matrices are thus given by \eqref{eq:XYZ-2-gen}.

\paragraph{Non-generic parameters V: $\bm{\kappa\nu=\beta=0}$} The checked $R$-matrix becomes
\begin{equation}
    \check{R}(u)\:=\:{\rm diag}(1,e^{-\nu u},e^{\nu u},1)\,,
\end{equation}
which again is the same as XYZ-1 at $\lambda = \mu = -\nu$.

\paragraph{Non-generic parameters VI: $\bm{\beta = 0}$ and $\bm{\nu\to 0}$ with $\bm{2\kappa\nu \to \rho \neq 0}$} The checked $R$-matrix becomes
\begin{equation}
    \check{R}(u)\:=\:\mathbf{1}_{4}+\rho uE^{(4)}_{14}\,.
\end{equation}
There are two families of $K$-matrices, which are $K_{\rm span}(E_{12})$ and $K_{\rm lin}$.

\paragraph{Non-generic parameters VII: $\bm{\nu\neq 0}$ and $\bm{\kappa\to\infty}$} For fixed $\nu\neq 0$, taking $\kappa\to \infty$ and removing a scalar factor, one obtains $\check{R}(u)=E_{14}^{(4)}$ and so its $K$-matrices are $K_{\rm all}$.

\subsubsection{XYZ-5} The checked $R$-matrix is 
\begin{equation}
  \check{R}\:=\:\frac{1}{\sinh\eta}\begin{pmatrix}\sinh(\eta+\omega u) & 0 & 0 & \kappa\sinh(\omega u)\\
0 & e^{\omega u}\sinh\eta & -e^{\eta}\sinh(\omega u) & 0\\
0 & -e^{-\eta}\sinh(\omega u) & e^{-\omega u}\sinh\eta & 0\\
0 & 0 & 0 & \sinh(\eta-\omega u)
\end{pmatrix}.
\end{equation}

\paragraph{Generic parameters} In this case, we consider the generic parameters with $\kappa\omega\sinh(2\eta)\neq 0$, and the $K$-matrix solution is given by
\begin{equation}\label{eq:xyz5-gen}
    K_s(u)\:=\: \begin{pmatrix}
        e^{-\omega u}\left( s \cosh(\omega u) + a \sinh(\omega u) \right) & b \sinh(2\omega u) \\
        0 & e^{\omega u}\left(  s \cosh(\omega u) - a \sinh(\omega u)  \right)
    \end{pmatrix}\,,
\end{equation}
where $[s:a:b]\in \PP^2$ and they are subject to 
\begin{equation}
    2 b^2 \cosh \eta + \kappa (a-s)^2\:=\:0\,.
\end{equation}

\paragraph{Non-generic parameters I: $\bm{\sinh\eta\to0}$ with $\bm{\omega \neq 0}$} Let us consider the case $\eta\to \eta_0\in \pi i\mathbb{Z}$ with $\omega\neq 0$ and $\kappa$ finite, and take $\epsilon=e^{\eta_0}=\pm 1$. The checked $R$-matrix becomes
\begin{equation}
    \check{R}_\epsilon(u)\:=\:
    \begin{pmatrix}
        \epsilon & 0 & 0 & \kappa \\
        0 & 0 & -\epsilon &0 \\
        0 &-\epsilon & 0 & 0\\
        0 &0 &0 & -\epsilon
    \end{pmatrix}\,,
\end{equation}
and its $K$-matrix solution is given by
\begin{equation}\label{eq:XYZ-5-van}
    K_{\pm}^{\rm I}(u)\:=\:\begin{pmatrix}f(u) & \pm\sqrt{-\dfrac{\epsilon \kappa}{2}}\left(f(u)-g(u)\right)\\
    0 & g(u)
\end{pmatrix}\,,
\end{equation}
and $f(u),g(u)\in\mathcal{M}$ cannot be both identically zero. Furthermore, if $\kappa = 0$, the $K$-matrices are given by $K_{\rm diag}$.

\paragraph{Non-generic parameters II: $\bm{\cosh\eta=0}$ with $\bm{\kappa \omega \neq 0}$} In this case, we can take $\eta \in i\pi(\ZZ+1/2)$, and so $\sinh(\eta)=\pm i$. The checked R-matrix thus becomes
\begin{equation}
    \check{R}(u)\:=\:\begin{pmatrix}
    \cosh(\omega u) & 0 & 0 & \dfrac{\kappa}{\sinh\eta}\sinh(\omega u)\\[2pt]
    0 & e^{\omega u} & -\sinh(\omega u) & 0\\
    0 & \sinh(\omega u) & e^{-\omega u} & 0\\
    0 & 0 & 0 & \cosh(\omega u)
    \end{pmatrix}\,.
\end{equation}
This $R$-matrix coincides with the Case~I of XYZ-4 after the following identification:
\begin{equation}
    \beta \:=\: \omega\,,\quad \nu \:=\: - \omega\,, \quad \kappa_{\rm XYZ-4}\:=\: - \frac{\kappa}{2 \sinh \eta}\,,
\end{equation}
and therefore the $K$-matrix solution is given by
\begin{equation}
    K^{\rm II}_{s}(u)\:=\: \begin{pmatrix}
        s & b\sinh(2\omega u)\\
        0 & s
    \end{pmatrix}\,, \quad [s:b]\in \PP^1\,.
\end{equation}

\paragraph{Non-generic parameters III: $\bm{\kappa=0}$ with $\bm{\omega \sinh\eta \neq 0}$} In this case, the checked $R$-matrix becomes
\begin{equation}
    \check{R}(u)\:=\:\frac{1}{\sinh\eta}\begin{pmatrix}
    \sinh(\eta+\omega u) & 0 & 0 & 0\\
0 & e^{\omega u} \sinh\eta & -e^{\eta}\sinh(\omega u) & 0\\
0 & -e^{-\eta}\sinh(\omega u) & e^{-\omega u} \sinh\eta & 0\\
0 & 0 & 0 & \sinh(\eta-\omega u)
\end{pmatrix},
\end{equation}
which reproduces the XYZ-3 model with $\nu=-\omega$ and $\kappa_{\rm XYZ-3}=-e^{-\eta}$.

\paragraph{Non-generic parameters IV: $\bm{\omega=0}$ and $\bm{\sinh \eta \neq 0}$} The checked $R$-matrix becomes $\mathbf{1}_4$, whose $K$-matrix is given by $K_{\rm comm}$.

\paragraph{Non-generic parameters V: $\bm{e^\eta\to 0}$ with $\bm{\omega\neq 0}$} In the limit of $e^\eta\to 0$, let $\kappa / (2\sinh \eta) \to \rho$ for some constant $\rho \in \CC$. Thus, the checked $R$-matrix becomes
\begin{equation}
    \check{R}(u)\:=\: \begin{pmatrix}
        e^{-\omega u} & 0 & 0 & 2 \rho \sinh(\omega u) \\
        0 & e^{\omega u} & 0 & 0 \\
        0 & 2\sinh(\omega u) & e^{-\omega u} & 0 \\
        0 & 0 & 0 & e^{\omega u}
    \end{pmatrix}\,.
\end{equation}
\begin{itemize}
    \item When $\rho\neq 0$, there are two families of $K$-matrix solutions:
    \begin{equation}
    \begin{aligned}
        K^{\rm V}_{1,s}(u)&\:=\: \big[ s - \left( a \pm c \sqrt{\rho} \right)\left( \cosh(2\omega u) - 1 \right) \big] \mathbf{1}_2 + \sinh (2\omega u) \begin{pmatrix}
            a & c \rho  \pm 2 a \sqrt{\rho}  \\
            c & -a
        \end{pmatrix}\,, \\
        K^{\rm V}(u) &\:=\: \begin{pmatrix}
            f(u) & \rho\, g(u)\\
            g(u) & f(u)
        \end{pmatrix}\,,
    \end{aligned}
    \end{equation}
    where $[s:a:c] \in \PP^2$ and $f(u),g(u)\in \mathcal{M}$ cannot be identically zero at the same time.
    \item When $\rho = 0$, the checked $R$-matrix further reduces to the Case~IV of XYZ-3 with
    \begin{equation}
        \epsilon\:=\:-1\,,\quad \nu \:=\: -\omega\,,\quad (i,j)\:=\:(3,2)\,,\quad \rho_{\rm XYZ-3} \:=\: 2\,.
    \end{equation}
\end{itemize}

\paragraph{Non-generic parameters VI: $\bm{e^\eta\to \infty}$ with $\bm{\omega\neq 0}$} This is similar to the above case. In the limit of $e^\eta\to \infty$, let $\kappa / (2\sinh \eta) \to \rho \in \CC$, and the checked $R$-matrix becomes
\begin{equation}
    \check{R}(u)\:=\: \begin{pmatrix}
        e^{\omega u} & 0 & 0 & 2 \rho \sinh(\omega u) \\
        0 & e^{\omega u} & -2 \sinh(\omega u) & 0 \\
        0 & 0 & e^{-\omega u} & 0 \\
        0 & 0 & 0 & e^{-\omega u}
    \end{pmatrix}\,.
\end{equation}
For nonzero $\rho$, there are two $K$-matrix solutions given as
\begin{equation}
    \begin{aligned}
        K^{\rm VI}_{1,s}(u)&\:=\: \begin{pmatrix}
            e^{-\omega u}\left( s\cosh(\omega u) + a \sinh(\omega u) \right) & b \sinh (2\omega u) \\
            0 & e^{\omega u}\left( s\cosh(\omega u) - a \sinh(\omega u) \right)
        \end{pmatrix}\,,\\
        K^{\rm VI}_2(u)&\:=\: \begin{pmatrix}
            f(u) & g(u) \\
            0 & e^{4\omega u} f(u) 
        \end{pmatrix}\,,
    \end{aligned}
\end{equation}
where $[s:a:b]\in \PP^2$ and $f(u),g(u)\in \mathcal{M}$ cannot be both identically zero. Further if $\rho=0$, this reduces to Case~IV in XYZ-3 by taking
\begin{equation}
    \epsilon \:=\: 1\,, \quad \nu\:=\: - \omega\,, \quad (i,j)\:=\: (2,3)\,,\quad \rho_{\rm XYZ-3}\:=\:-2\,.
\end{equation}

\paragraph{Non-generic parameters VII: $\bm{\omega\to 0}$ and $\bm{\sinh\eta \to 0}$}
Similar to the discussions in XYZ-2 and XYZ-3, let us consider $\omega \to 0$ and $\eta \to \eta_0 \in i\pi \ZZ$, and let 
\begin{equation}
    \frac{\eta - \eta_0}{\omega} \to \zeta\,,\quad \epsilon= e^{\eta_0}=\pm 1\,.
\end{equation}
\begin{itemize}
    \item When $\zeta \neq 0$, the checked $R$-matrix becomes
    \begin{equation}
        \check{R}(u)\:=\: \begin{pmatrix}
            \zeta + u & 0 & 0 & \epsilon \kappa u\\
            0 & \zeta & -u & 0 \\
            0 & -u & \zeta & 0 \\
            0 & 0 & 0 & \zeta - u
        \end{pmatrix}\,,
    \end{equation}
    and its $K$-matrix solution is 
    \begin{equation}
        K^{\rm VII}_{s}\:=\: \begin{pmatrix}
            s + a u & b u \\
            0 & s - a u
        \end{pmatrix}\,,\quad [s:a:b]\in \PP^2\,,\ \text{and}\ b^2 + 2 \epsilon \kappa a^2 = 0\,.
    \end{equation}
    If we further have $\kappa =0$, then the checked $R$-matrix is the Case~V in XYZ-3 with $\nu=0$ and $\kappa_{\rm XYZ-3} = -\epsilon$.
    \item When $\zeta = 0$, the checked $R$-matrix becomes, after further removing a scalar factor of $u$,
    \begin{equation}
        \check{R}(u)\:=\: \begin{pmatrix}
            1 & 0 & 0 & \epsilon \kappa \\
            0 & 0 & -1 & 0 \\
            0 & -1 & 0 & 0 \\
            0 & 0 & 0 & - 1
        \end{pmatrix}\,.
    \end{equation}
    This is the same as Case~I in this model, up to a constant factor $\epsilon$, and thus they share the same $K$-matrix solutions.
    \item When $\zeta \to \infty$, after a proper normalization, the checked $R$-matrix becomes $\check{R}(u) = \mathbf{1}_4$, and its $K$-matrix solution is given by $K_{\rm comm}$.
\end{itemize}

\paragraph{Non-generic parameters VIII: $\bm{\omega \to 0}$ with $\bm{\omega/\sinh\eta\to 0}$ and  $\bm{\omega\kappa/\sinh\eta\to \chi \in \CC}$} In this limit, the checked $R$-matrix becomes
\begin{equation}
    \check{R}(u)\:=\:\begin{pmatrix}
        1 & 0 & 0 & \chi u \\
        0 & 1 & 0 & 0 \\
        0 & 0 & 1 & 0 \\
        0 & 0 & 0 & 1
    \end{pmatrix}\,.
\end{equation}
When $\chi\neq 0$, this is Case~VI of XYZ-4 and the $K$-matrix solutions are given by $K_{\rm lin}(u)$ and $K_{\rm span}(E_{12})$, while when $\chi = 0$, $R$-matrix further reduces to $\mathbf{1}_4$ and its $K$-matrix solution is given by $K_{\rm comm}$.

\paragraph{Non-generic parameters IX: $\bm{\kappa\to \infty}$ with $\bm{\omega \sinh \eta \neq 0}$} In this special limit, the checked $R$-matrix becomes $\check{R}(u)=E_{14}^{(4)}$, whose $K$-matrix solution is given by $K_{\rm all}$.

\subsubsection{XYZ-6} The checked $R$-matrix is given by
\begin{equation}
    \check{R}(u)\:=\:
    \begin{pmatrix}
    \dfrac{s_{6}'(u)+\alpha s_{6}(u)}{1-\gamma_{1}\gamma_{2}s_{6}(u)^{2}} & 0 & 0 & \dfrac{\gamma_{1}s_{6}(u)(s_{6}'(u)+\alpha s_{6}(u))}{1-\gamma_{1}\gamma_{2}s_{6}(u)^{2}}\\[5pt]
    0 & 1 & \beta s_{6}(u) & 0\\
    0 & \beta s_{6}(u) & 1 & 0\\[2pt]
    \dfrac{\gamma_{2}s_{6}(u)(s_{6}'(u)+\alpha s_{6}(u))}{1-\gamma_{1}\gamma_{2}s_{6}(u)^{2}} & 0 & 0 & \dfrac{s_{6}'(u)+\alpha s_{6}(u)}{1-\gamma_{1}\gamma_{2}s_{6}(u)^{2}}
\end{pmatrix},
\end{equation}
where $s_6$ and $s_6^\prime(u)$ are functions satisfying
\begin{equation}
\begin{aligned}
    & s_{6}(0)\:=\:0\,,\qquad s_{6}^\prime (0)\:=\:1\,,\\
    & (s_{6}^\prime(u))^{2}\:=\:1-(\beta^{2}+\gamma_{1}\gamma_{2}-\alpha^{2})s_{6}(u)^{2}+\beta^{2}\gamma_{1}\gamma_{2}s_{6}(u)^{4}.
\end{aligned}
\end{equation}
Take any $\sigma\neq 0$ satisfying
\begin{equation}\label{eq:eqsigma}
    \sigma^{4}-(\beta^{2}+\gamma_{1}\gamma_{2}-\alpha^{2})\sigma^{2}+\beta^{2}\gamma_{1}\gamma_{2}\:=\:0\,,
\end{equation}
and define 
\[
    m\:=\: \frac{\beta^2 \gamma_1 \gamma_2}{\sigma^4}\,,
\]
then we use
\begin{equation}\label{eq:normJacobi}
    s_6(u) \:=\: \frac{{\rm sn}\left(\sigma u\mid m\right)}{\sigma}\,, \quad s_6^\prime (u) \:=\: {\rm cn}\left( \sigma u \mid m\right)\, {\rm dn}\left( \sigma u \mid m\right)\,.
\end{equation}
When there are only zero roots of \eqref{eq:eqsigma}, we have
\begin{equation}
     s_6(u) \:=\: u\,, \quad s_6^\prime(u) \:=\: 1\,. 
\end{equation}
Here we have used $s_6(u)$ instead of the standard form of the elliptic function. This allows us to evaluate the formula directly even for the non-generic parameter choice, where the standard Jacobi parametrization requires taking a limit. For convenience, we summarize $s_6(u)$ for different parameters in Table~\ref{tab:XYZ6functions}.
\begin{table}[htbp]
    \centering
    \renewcommand{\arraystretch}{2}
    \setlength{\tabcolsep}{10pt}
    \begin{tabular}{ccccc}
        \toprule
        Parameters & $m\not\in\{0,1\}$ & $m=1$ & $m=0$ & $\sigma = 0$ \\
        \midrule
        $s_6(u)$ & $ \dfrac{{\rm sn}(\sigma u\mid m)}{\sigma}$ & $\dfrac{\tanh(\sigma u)}{\sigma}$ & $\dfrac{\sin(\sigma u)}{\sigma}$ & $u$ \\[4pt]
        \bottomrule
    \end{tabular}
    \caption{The function $s_6(u)$ for different parameter choices of the XYZ-6 model. The last column applies to when \eqref{eq:eqsigma} only has zero roots.}
    \label{tab:XYZ6functions}
\end{table}

\paragraph{Generic parameters} In this case, we consider the following two choices of parameters:
\begin{equation}
\begin{gathered}
    \alpha = 0\,,\   \gamma_1 \gamma_2 \:\neq \: \beta^2\,,\\
    \text{or}\\
    \alpha \neq 0\,,\   (\beta, \gamma_1, \gamma_2) \neq (0,0,0)\,.
\end{gathered}
\end{equation}
In both cases, the $K$-matrix solution is given by
\begin{equation} \label{eq:xyz6gen}
    K_s(u) \:=\: \begin{pmatrix}
        s\, s_6^\prime(u) + a\, s_6(u) & s_6(2u) \left( b - \beta\, \gamma_1\, c\, s_6(u)^2 \right) \\
        s_6(2u) \left( c- \beta\, \gamma_2\, b\, s_6(u)^2 \right) & s\, s_6^\prime(u) - a\, s_6(u)
    \end{pmatrix}\,,\quad [s:a:b:c]\in \PP^3\,,
\end{equation}
where $s_6(u)$ is given in Table~\ref{tab:XYZ6functions} for the corresponding parameters.

\paragraph{Non-generic parameters I: $\bm{\beta=\gamma_1=\gamma_2=0}$ with $\bm{\alpha\neq 0}$} With this condition, $\sigma^2=-\alpha^2$ and $m=0$. Therefore,
\begin{equation}\label{eq:nongenIVs6}
    s_6(u)\:=\: \frac{\sinh (\alpha u) }{\alpha}\,,\quad s_6^\prime(u) \:=\: \cosh(\alpha u) \,.
\end{equation}
The corresponding checked $R$-matrix can be written as
\begin{equation}
    \check{R}(u)\:=\: {\rm diag}\left( e^{\alpha u}, 1, 1, e^{\alpha u} \right)\,,
\end{equation}
which coincides with the XYZ-1 model with $\lambda = \alpha $ and $\mu = - \alpha$.

\paragraph{Non-generic parameters II: $\bm{\beta^2=\gamma_1\gamma_2\neq 0}$ and $\bm{\alpha=0}$} Under this condition, $\sigma^2 = \beta^2 $ and so $m=1$. For either choice $\sigma = \pm\beta$, we have
\begin{equation}\label{eq:nongenVs6}
    s_6(u) \:=\: \frac{\tanh(\beta u)}{\beta}\,,\quad s_6^\prime(u)\:=\: \sech^2(\beta u)\,.
\end{equation}
The checked $R$-matrix becomes
\begin{equation}
    \check{R}(u)\:=\: \begin{pmatrix}
        1 & 0 & 0 &\dfrac{\gamma_1}{\beta}\tanh(\beta u) \\[2pt]
        0 & 1 & \tanh(\beta u) & 0 \\
        0 & \tanh(\beta u) & 1 & 0 \\[2pt]
        \dfrac{\gamma_2}{\beta}\tanh(\beta u) & 0 & 0 & 1
    \end{pmatrix}\,.
\end{equation}
There are two families of $K$-matrix solutions. The first solution $K^{\rm II}_{1,s}(u)$ is given by \eqref{eq:xyz6gen} with $s_6(u)$ given in \eqref{eq:nongenVs6}, while the second solution is
\begin{equation}\label{eq:XYZ6II2}
    K^{\rm II}_{2}(u)\:=\:\begin{pmatrix}
        f(u) & \dfrac{\gamma_1}{\beta} g(u) \\[2pt]
        g(u) & f(u)
    \end{pmatrix}\,,
\end{equation}
where $f(u),g(u)\in\mathcal{M}$ are not identically zero at the same time.

\paragraph{Non-generic parameters III: $\bm{\alpha=\beta=0}$ and $\bm{\gamma_1 \gamma_2 = 0}$} In this case, $\sigma = 0$ and 
\begin{equation}
    s_6(u) \:=\: u \,,\quad s_6^\prime(u) \:=\: 1 \,.
\end{equation}
Depending on the choices of $\gamma_1$ and $\gamma_2$, we shall consider three different situations:
\begin{itemize}
    \item $\gamma_1\neq 0$ and $\gamma_2 =0$\\
    The checked $R$-matrix becomes
    \begin{equation}\label{eq:XYZ6III1}
        \check{R}(u) \:=\: \begin{pmatrix}
            1 & 0 & 0 & \gamma_1 u \\
            0 & 1 & 0 & 0 \\
            0 & 0 & 1 & 0\\
            0 & 0 & 0 & 1\\
        \end{pmatrix}\,,
    \end{equation}
    which coincides with Case~VI in XYZ-4 model after taking $\rho=\gamma_1$. 
    \item $\gamma_2\neq 0$ and $\gamma_1 =0$\\
    The checked $R$-matrix becomes
    \begin{equation}\label{eq:XYZ6III2}
        \check{R}(u) \:=\: \begin{pmatrix}
            1 & 0 & 0 & 0 \\
            0 & 1 & 0 & 0 \\
            0 & 0 & 1 & 0\\
            \gamma_2 u & 0 & 0 & 1\\
        \end{pmatrix}\,,
    \end{equation}
    and this is just the transpose of the previous one with $\gamma_1$ replaced by $\gamma_2$. Therefore, its $K$-matrix can also be obtained by transposing the corresponding $K$-matrix in the above case. 
    \item $\gamma_1 = \gamma_2 =0$\\
    The checked $R$-matrix becomes $\mathbf{1}_4$ and so the $K$-matrix solution is given by $K_{\rm comm}$.
\end{itemize}

\paragraph{Non-generic parameters IV: corner limits} In this case, we consider the limits
\begin{equation}
    \beta \to \infty\,,\quad \frac{\alpha}{\beta} \to \epsilon =\pm 1\,,\quad \gamma_1 \gamma_2 \to 0\,,
\end{equation}
with $\beta^2+\gamma_1\gamma_2-\alpha^2$ and $\beta^2\gamma_1\gamma_2$ approaching finite values.

Take a fixed $\rho\neq 0$. After removing an overall scalar factor of $\beta s_6(u)$, the resulting checked $R$-matrix will have a upper right corner and a lower left corner in the limit of $(\gamma_1 = \rho,\gamma_2 \to 0)$ and $(\gamma_1 \to 0,\gamma_2 = \rho)$, respectively. Namely,
\begin{equation}
    \check{R}_{\rm up}\:=\: \begin{pmatrix}
        \epsilon & 0 & 0 & \epsilon\, \rho\, s_6(u)\\
        0 & 0 & 1 & 0 \\
        0 & 1 & 0 & 0 \\
        0 & 0 & 0 & \epsilon
    \end{pmatrix}\,,\quad  \check{R}_{\rm low}\:=\: \begin{pmatrix}
        \epsilon & 0 & 0 & 0\\
        0 & 0 & 1 & 0 \\
        0 & 1 & 0 & 0 \\
        \epsilon\, \rho\, s_6(u) & 0 & 0 & \epsilon
    \end{pmatrix}\,.
\end{equation}
The corresponding $K$-matrix solutions are given by
\begin{equation}
\begin{aligned}
    K^{\rm IV}_{s, {\rm up}}(u)&\:=\: \begin{pmatrix}
        f(u)\left(s \, s_6^\prime(u) + a s_6(u)  \right)  & g(u) \\
        0 & f(u)\left(s \, s_6^\prime(u) - a s_6(u)  \right)
    \end{pmatrix} \\
    K^{\rm IV}_{s, {\rm low}}(u)&\:=\: \begin{pmatrix}
        f(u)\left(s \, s_6^\prime(u) + a s_6(u)  \right)  & 0\\
        g(u)  & f(u)\left(s \, s_6^\prime(u) - a s_6(u)  \right)
    \end{pmatrix}\,,
\end{aligned}
\end{equation}
for $s,a\in \CC$ and $f(u),g(u)\in \mathcal{M}$ such that $K^{\rm IV}_{s, {\rm up}}(u)\not\equiv 0$ and $K^{\rm IV}_{s, {\rm low}}(u) \not\equiv 0$. The more detailed discussions of different limit combinations and the corresponding expressions of the function $s_6(u)$ are summarized in Table~\ref{tab:xyz6cornerlimits}. The four different choices of parameter combinations appearing in Table~\ref{tab:xyz6cornerlimits} actually come from the four possible root configuration of \eqref{eq:eqsigma} after normalization.

\begin{table}[htbp]
\centering
\renewcommand{\arraystretch}{1.8}
\setlength{\tabcolsep}{5pt}
\resizebox{0.9\linewidth}{!}{
\begin{tabular}{@{}cccccc@{}}
\toprule
\multirow{2}{*}{Case}
& \multirow{2}{*}{$\alpha^2$}
& \multicolumn{2}{c}{$(\gamma_1,\gamma_2)$}
& \multirow{2}{*}{$s_6(u)$}
& \multirow{2}{*}{Corner entry} \\
\cmidrule(lr){3-4}
& & Up-right & Lower-left & & \\
\midrule
Elliptic & $ \beta^2+\dfrac{\mu}{\beta^2}-1-\mu$ & $\left(\rho,\dfrac{\mu}{\rho\beta^2}\right)$ & $\left(\dfrac{\mu}{\rho\beta^2},\rho\right)$ & ${\rm sn}(u\mid\mu)$  & $\epsilon\rho{\rm sn}(u\mid\mu)$ \\[4pt]
Trigonometric & $\beta^2-1$ & $(\rho,0)$ & $(0,\rho)$ & $\sin u$ & $\epsilon\rho\sin u$ \\[4pt]
Hyperbolic & $\left(\beta-\dfrac{1}{\beta}\right)^2$ & $ \left(\rho,\dfrac{1}{\rho\beta^2}\right)$ & $ \left(\dfrac{1}{\rho\beta^2},\rho\right)$ & $\tanh u$ & $\epsilon\rho\tanh u$ \\[4pt]
Rational & $\beta^2$ & $(\rho,0)$ & $(0,\rho)$ & $u$ & $\epsilon\rho u$
\\
\bottomrule
\end{tabular}}
\caption{Parameter choices and spectral functions for the corner limits of the XYZ-6 model. For the elliptic case, $\mu\not\in\{0,1\}$. The last column gives
$(\check R_{\rm up})_{14} =(\check R_{\rm low})_{41}$.} \label{tab:xyz6cornerlimits}
\end{table}

\subsubsection{XYZ-7} 
The checked $R$-matrix of the XYZ-7 model is
\begin{equation}
    \check{R}(u)\:=\:\begin{pmatrix}
    \dfrac{s^{\prime}_{7}(u)}{1-\beta_{1}\beta_{2}s_{7}(u)^{2}}+\alpha s_{7}(u) & 0 & 0 & \dfrac{\beta_{1}s_{7}(u)s^{\prime}_{7}(u)}{1-\beta_{1}\beta_{2}s_{7}(u)^{2}}\\[5pt]
    0 & 1 & \omega\, s_{7}(u) & 0\\
    0 & \omega\, s_{7}(u) & 1 & 0\\[2pt]
    \dfrac{\beta_{2}s_{7}(u)s^{\prime}_{7}(u)}{1-\beta_{1}\beta_{2}s_{7}(u)^{2}} & 0 & 0 & \dfrac{s^{\prime}_{7}(u)}{1-\beta_{1}\beta_{2}s_{7}(u)^{2}}-\alpha s_{7}(u)
\end{pmatrix}\,.
\end{equation}
where the function $s_7(u)$ satisfies
\begin{equation}
\begin{aligned}
    &s_{7}(0)\:=\:0\,,\quad s^{\prime}_{7}(0)\:=\:1\,, \\
    &(s_{7}^\prime(u))^{2}\:=\:(1-\beta_{1}\beta_{2}s_{7}(u)^{2})\left(1-(\omega^2-\alpha^{2})s_{7}(u)^{2}\right)\,.
\end{aligned}
\end{equation}
Introduce $\beta$ and $\sigma$ such that $\beta^2 = \beta_1 \beta_2$ and $\sigma^2 = \omega^2 - \alpha^2$. When $\beta \neq 0$, we further introduce $m = \sigma^2 / \beta^2$, and then
\begin{equation}
    s_7(u)\:=\:\frac{{\rm sn}(\beta u \mid m)}{\beta} \,,\quad s_7^\prime (u)  \:=\: {\rm cn}(\beta u \mid m)\, {\rm dn}(\beta u \mid m)\,. 
\end{equation}
The function $s_7(u)$ for different parameters are summarized in Table~\ref{tab:XYZ7s7functions}. For notational simplicity, we shall write $s_7=s_7(u)$ and $s^\prime_7=s_7^\prime(u)$ in the following discussions whenever there is no confusion.

\begin{table}[!htbp]
    \centering
    \renewcommand{\arraystretch}{2}
    \setlength{\tabcolsep}{10pt}
    \begin{tabular}{cccccc}
        \toprule \noalign{\vskip 6pt}
        Parameters
        & $\begin{gathered}
            \beta\neq0\\
            m\notin\{0,1\}
           \end{gathered}$
        & $\begin{gathered}
            \beta\neq0\\
            m=1
           \end{gathered}$
        & $\begin{gathered}
            \beta\neq 0\\
            m=0
           \end{gathered}$
        & $\begin{gathered}
            \beta=0\\
            \sigma\neq 0
           \end{gathered}$
        & $\begin{gathered}
            \beta=0\\
            \sigma=0
           \end{gathered}$ \\\noalign{\vskip 6pt}
        \hline \noalign{\vskip 6pt}
        $s_7(u)$
        & $\dfrac{{\rm sn}(\beta u\mid m)}{\beta}$
        & $\dfrac{\tanh(\beta u)}{\beta}$
        & $\dfrac{\sin(\beta u)}{\beta}$
        & $\dfrac{\sin(\sigma u)}{\sigma}$
        & $u$ \\\noalign{\vskip 6pt}
        \bottomrule
    \end{tabular}
    \caption{The functions $s_7(u)$ for different parameter choices of the XYZ-7 model.}
    \label{tab:XYZ7s7functions}
\end{table}

\paragraph{Generic parameters} 
For the generic parameters when $\alpha\, \beta\, \omega \neq 0$ and $\beta^2\neq \omega^2 $, the general $K$-matrix solution is given by
\begin{equation}\label{eq:XYZ7gen}
    K^t_{s}(u)\:=\:\begin{pmatrix}
        k_{t}(s,u) & b\, s_7\, s_7^\prime\\
        c\, s_7\, s_7^\prime & k_{t}(s,-u)
    \end{pmatrix}\,,
\end{equation}
where $t = \pm 1$ and $k_{t}(s,u)$ is defined as
\begin{equation} \label{eq:XYZ7genK2}
\begin{aligned}
    k_{t}(s,u) \:=\:&s\left[ s^\prime_7\left( 1 + \frac{\beta^2(t\,\beta\, m-\omega)}{\omega-t\,\beta}s_7^2 \right) +\frac{t\,\alpha\,\beta^3(1-m)} {\omega - t\,\beta}s_7^3\right]\\[4pt]
    &+a\,s_7\left[ 1+\frac{\beta^2(t\,\beta\, m-\omega)} {\omega-t\,\beta}s_7^2 +\frac{t\,\alpha\,\beta}{\omega-t\,\beta}s_7s^\prime_7 \right].
\end{aligned}
\end{equation}
and the parameters are subject to 
\begin{equation}\label{eq:XYZ7genK3}
    [s:a:b:c]\in \PP^3\,, \quad \beta_1 c \:=\: t \,\beta\, b\,,\quad (\omega -t\,\beta)b^2\:=\:2\beta_1 \left[a^2 + (\omega^2-\alpha^2-\beta^2)s^2\right]\,.
\end{equation}
In particular, if further specialized on $\alpha^2 = \omega^2$ or $\beta^2 = \omega^2 - \alpha^2$, the corresponding $K$-matrix solution is also \eqref{eq:XYZ7gen} by taking $m=0$ or $m=1$, respectively.

\paragraph{Non-generic parameters I: $\bm{\alpha\neq 0}$ and $\bm{\beta^2=\omega^2\neq 0}$} In this case, we can take $\beta = \omega$, and hence
\[
    \beta_2 \:=\:\frac{\omega^2}{\beta_1}\,,\quad m \:=\: 1 - \frac{\alpha^2}{\omega^2}\,.
\]
The checked $R$-matrix becomes
\begin{equation}
    \check{R}(u)\:=\: \begin{pmatrix}
        \dfrac{s_7^\prime}{1 - \omega^2\,s_7^2} + \alpha s_7 & 0 & 0  & \dfrac{\beta_1 \, s_7\, s_7^\prime}{1 - \omega^2 \, {s_7}^2} \\[4pt]
            0 & 1 & \omega \,s_7 & 0 \\
            0 & \omega \, s_7 & 1 & 0 \\[4pt]
            \dfrac{\omega^2 \,s_7\, s_7^\prime}{\beta_1 \left( 1-\omega^2 \,{s_7}^2 \right)} & 0 & 0 & \dfrac{s_7^\prime}{1- \omega^2 \,{s_7}^2} - \alpha\, s_7
    \end{pmatrix}\,.
\end{equation}
There are two families of $K$-matrix solutions, given by
\begin{equation}
    K^{{\rm I}}_1 (u)\:=\:\begin{pmatrix}
    \begin{gathered}
    s_7^\prime\left(1+\dfrac{\omega \, b^2}{4\beta_1} {s_7}^2\right)\\
        +\alpha\, s_7\left(1-\dfrac{\omega \, b^2}{4\beta_1}{s_7}^2\right)
        \end{gathered} & b\, s_7\,s_7^\prime \\[14pt]
        \dfrac{\omega\,b}{\beta_1}s_7\,s_7^\prime 
        & \begin{gathered}
        s_7^\prime\left(1+\dfrac{\omega\,b^2}{4\beta_1}{s_7}^2\right)\\
        -\alpha\, s_7\left(1-\frac{\omega\,b^2}{4\beta_1}{s_7}^2\right)
        \end{gathered}
        \end{pmatrix}\,,
\end{equation}
for any $b\in \CC$, and
\begin{equation}
    K^{{\rm I}}_{2,s}(u)\:=\: \begin{pmatrix} 
    \begin{gathered}
    s_7^\prime \left[s-\dfrac{(2\omega^2-\alpha^2)s+\alpha\, a}{2}{s_7}^2\right]\\
    +s_7\left[a-\dfrac{(2\omega^2-\alpha^2)a+\alpha^3\,s}{2}{s_7}^2\right]
    \end{gathered} & b\, s_7\,s_7^\prime \\[14pt]
    -\dfrac{\omega\,b}{\beta_1}s_7\,s_7' & 
    \begin{gathered}
    s_7^\prime\left[s-\dfrac{(2\omega^2-\alpha^2)s+\alpha\, a}{2}{s_7}^2\right]\\
    -s_7\left[a-\dfrac{(2\omega^2-\alpha^2)a+\alpha^3\,s}{2}{s_7}^2\right]
    \end{gathered}
    \end{pmatrix} \,,
\end{equation}
for $[s:a:b]\in \PP^2$ subject to $\omega\,b^2=\beta_1 \left( a^2 - \alpha^2 \, s^2 \right)$. Note that the above two families of $K$-matrices remain valid when specialized on $\alpha^2=\omega^2$, in which case $m=0$, and so we should take $s_7(u) = \sin(\omega u) / \omega$.

\paragraph{Non-generic parameters II: $\bm{\alpha\omega \neq 0}$, $\bm{\beta= 0}$ and $\bm{\alpha^2 \neq \omega^2}$} In this case,
\begin{equation}
    s_7(u)\:=\:\frac{\sin(\sigma u)}{\sigma}\,,\quad \sigma^2 \:=\: \omega^2 - \alpha^2\,.
\end{equation}
Depending on the values of $\beta_1, \beta_2$, we shall consider the following three situations:
\begin{itemize}
    \item When $\beta_1 \neq 0$ and $\beta_2 =0$, the checked $R$-matrix becomes
    \begin{equation}\label{eq:xyz6II1}
        \check{R}(u)\:=\: \begin{pmatrix}
            \cos (\sigma u) + \dfrac{\alpha}{\sigma} \sin(\sigma u) & 0 & 0 & \dfrac{\beta_1}{2\sigma}\sin(2\sigma u) \\[4pt]
            0 & 1 & \dfrac{\omega }{\sigma} \sin(\sigma u) & 0 \\[4pt]
            0 & \dfrac{\omega}{\sigma} \sin(\sigma u) & 1 & 0 \\[4pt]
            0 & 0 & 0 & \cos(\sigma u) - \dfrac{\alpha}{\sigma} \sin(\sigma u) 
        \end{pmatrix}\,,
    \end{equation}
    whose $K$-matrix solution is given by
    \begin{equation}\label{eq:xyz6II1-K}
        K^{{\rm II},1}_s(u) \:=\: \begin{pmatrix}
            s \, \cos(\sigma u) + \dfrac{a}{\sigma}\sin(\sigma u) & \dfrac{b}{2\sigma} \sin(2\sigma u) \\[4pt]
            0 & s\, \cos(\sigma u) - \dfrac{a}{\sigma} \sin( \sigma u) 
        \end{pmatrix}\,,
    \end{equation}
    with $[s:a:b] \in \PP^2$ subject to $\omega \, b^2 = 2\beta_1 (a^2 + \sigma^2 s^2 )$.
    \item When $\beta_1 = 0$ and $\beta_2 \neq 0$, the checked $R$-matrix becomes 
    \begin{equation}\label{eq:xyz6II2}
        \check{R}(u)\:=\: \begin{pmatrix}
            \cos (\sigma u) + \dfrac{\alpha}{\sigma} \sin(\sigma u) & 0 & 0 & 0 \\[4pt]
            0 & 1 & \dfrac{\omega}{\sigma}\sin(\sigma u)  & 0 \\[4pt]
            0 & \dfrac{\omega}{\sigma}\sin(\sigma u) & 1 & 0 \\[4pt]
            \dfrac{\beta_2}{2\sigma}\sin(2\sigma u) & 0 & 0 & \cos(\sigma u) - \dfrac{\alpha}{\sigma} \sin(\sigma u) 
        \end{pmatrix}\,,
    \end{equation}
    which is the transpose of \eqref{eq:xyz6II1} with $\beta_1$ replaced by $\beta_2$. Thus, the corresponding $K$-matrix can be obtained by transposing of \eqref{eq:xyz6II1-K}
    \begin{equation}
        K^{{\rm II},2}_s(u) \:=\: \begin{pmatrix}
            s \, \cos(\sigma u) + \dfrac{a}{\sigma}\sin(\sigma u) & 0 \\[4pt]
            \dfrac{b}{2\sigma} \sin(2\sigma u) & s\, \cos(\sigma u) - \dfrac{a}{\sigma} \sin( \sigma u) 
        \end{pmatrix}\,,
    \end{equation}
    where $[s:a:b] \in \PP^2$ and $\omega\, b^2 = 2\beta_2 (a^2 + \sigma^2 s^2 )$.
    \item When $\beta_1 = \beta_2 = 0$, the checked $R$-matrix returns to the XYZ-3 model with 
    \begin{equation}
        \omega_{\rm XYZ-3} \:=\: i \sigma \,, \quad \nu \:=\: 0\,,\quad \kappa \:=\:1\,, \quad \sinh \eta \:=\: \frac{i \sigma}{\omega} \,, \quad \cosh \eta \:=\: \frac{\alpha}{\omega} \,.
    \end{equation}
    The corresponding $K$-matrix follows directly from \eqref{eq:XYZ3gen-K}.
\end{itemize}
\paragraph{Non-generic parameters III: $\bm{\alpha\omega \neq 0}$, $\bm{\beta= 0}$ and $\bm{\alpha^2 = \omega^2}$} In this case, $s_7(u)=u$, and we shall discuss three situations based on the values of $\beta_1$ and $\beta_2$.
\begin{itemize}
    \item When $\beta_1 \neq 0$ and $\beta_2 =0$, denote $\alpha = \epsilon \omega$ with $\epsilon = \pm 1$. The checked $R$-matrix becomes
    \begin{equation}\label{eq:xyz6II4}
        \check{R}_\epsilon(u)\:=\:\begin{pmatrix}
            1 + \epsilon\,\omega\, u & 0 & 0 & \beta_1 u\\
            0 & 1 & \omega\,u & 0 \\
            0 & \omega\,u & 1 & 0 \\
            0 & 0 & 0 & 1 -\epsilon \,\omega\, u
        \end{pmatrix}\,.
    \end{equation}
    The $K$-matrix solution is given by
    \begin{equation}
        K^{{\rm III},4}_s(u)  \:=\: \begin{pmatrix}
            s + a u & b u \\
            0 & s - a u
        \end{pmatrix}\,, \quad [s:a:b]\in \PP^2\,,\quad \omega\,b^2 = 2\beta_1 a^2\,.
    \end{equation}
    \item In the situation of $\beta_1 = 0$ and $\beta_2 \neq 0$, the checked $R$-matrix is the transpose of \eqref{eq:xyz6II4} with $\beta_1$ replaced by $\beta_2$. Thus, the $K$-matrix solution is given by
    \begin{equation}
        K^{{\rm III},5}_s(u)  \:=\: \begin{pmatrix}
            s + a u & 0\\
            bu & s - a u
        \end{pmatrix}\,, \quad [s:a:b]\in \PP^2\,,\quad \omega\,b^2 = 2\beta_2 a^2\,.
    \end{equation}
    \item When $\alpha^2 = \omega^2$ and $\beta_1 = \beta_2 = 0$, this reduces to Case~V of the XYZ-3 model (up to an overall constant factor $\alpha$) with 
    \begin{equation}
        \zeta \:=\: \frac{1}{\alpha}\,,\quad \nu \:=\: 0\,,\quad \epsilon_{\rm XYZ-3} \:=\:1\,\quad \kappa \:=\: \frac{\omega}{\alpha}\,.
    \end{equation}
    The corresponding $K$-matrix is given by \eqref{eq:XYZ3V-K} at $\nu =0$.
\end{itemize}

\paragraph{Non-generic parameters IV: $\bm{\alpha=0}$ and $\bm{\omega\neq 0}$} One can see that the checked $R$-matrix in this case coincides with that of the XYZ-6 model under the identification
\[
    \left( \alpha, \beta,\gamma_1,\gamma_2 \right)_{\rm XYZ-6}\:=\: \left( 0, \omega, \beta_1,\beta_2 \right)\,,
\]
and the functions satisfied by $s_6(u)$ and $s_7(u)$ are the same, and so $s_7(u) = s_6(u)$. Depending on the values of $\beta_1$ and $\beta_2$, there are two situations:
\begin{itemize}
    \item When $\beta_1\beta_2\neq\omega^2$, this corresponds to the generic case of XYZ-6, and the $K$-matrix solution is given by \eqref{eq:xyz6gen}. One shall note that this also includes the cases when either or both of $\beta_1$ and $\beta_2$ vanish.
    \item When $\beta_1\beta_2=\omega^2$, this corresponds to Case~II of XYZ-6. There are two families of $K$-matrix solutions given by \eqref{eq:xyz6gen} and \eqref{eq:XYZ6II2}, respectively.
\end{itemize}

\paragraph{Non-generic parameters V: $\bm{\omega=0}$, $\bm{\alpha\neq 0}$ and $\bm{\beta_1\beta_2 \neq 0}$} In this case, we have $m=-\alpha^2/\beta^2$, and the checked $R$-matrix becomes
\begin{equation}
    \check{R}(u)\:=\: \begin{pmatrix}
    \dfrac{s^\prime_7}{1-\beta^2 \,s_7^2}+\alpha\, s_7 &0 &0 &\dfrac{\beta_1\,s_7\,s^\prime_7}{1-\beta^2\, s_7^2} \\[10pt]
    0&1&0&0\\[4pt]
    0&0&1&0\\[6pt]
    \dfrac{\beta_2\,s_7\,s^\prime_7}{1-\beta^2\,s_7^2} &0 &0 & \dfrac{s^\prime_7}{1-\beta^2\,s_7^2}-\alpha\, s_7
\end{pmatrix}\,.
\end{equation}
The $K$-matrix solution is given by
\begin{equation}\label{eq:XYZ6VK1}
    K^{\rm V}_s(u)\:=\:\begin{pmatrix}
        k(s,u) & b\, s_7\,s_7^\prime\\
        c\,s_7\,s_7^\prime & k(s,-u)
    \end{pmatrix}\,,
\end{equation}
where $[s:a:b:c]\in\PP^3$ and
\begin{equation}\label{eq:XYZ6VK2}
    k(s,u)\:=\: (s\,s^\prime_7+a\,s_7)(1+\alpha^2\,s_7^2) -\alpha\, s_7^2 \left[a\,s^\prime_7+s(\alpha^2+\beta^2)s_7\right]\,.
\end{equation}
Note that this $K$-matrix can be obtained from \eqref{eq:XYZ7genK2} by directly taking $\omega = 0$, but different with \eqref{eq:XYZ7genK2} there are no constraints for the parameters as \eqref{eq:XYZ7genK3}.

\paragraph{Non-generic parameters VI: $\bm{\omega=0}$, $\bm{\alpha\neq 0}$ and $\bm{\beta_1\beta_2 = 0}$} We have $\beta = 0$ and so
\[
s_7(u)\:=\:\frac{\sinh(\alpha u)}{\alpha}\,, \quad s^\prime_7(u)\:=\:\cosh(\alpha u)\,.
\]
We shall separate into three situations:
\begin{itemize}
    \item When $\beta_1 \neq 0$ and $\beta_2 = 0$, the checked $R$-matrix becomes
    \begin{equation} \label{eq:XYZ7VIR}
        \check{R}(u)\:=\: 
        \begin{pmatrix}
        e^{\alpha u} &0 &0 & \dfrac{\beta_1}{2\alpha}\sinh(2\alpha u)\\[8pt]
        0 &1 &0 &0\\
        0 &0 &1 &0\\[4pt]
        0 &0 &0 &e^{-\alpha u}
    \end{pmatrix}\,.
    \end{equation}
    There are two families of $K$-matrix solutions given by
    \begin{equation}\label{eq:XYZ7VIK1}
    \begin{aligned}
        K_{1,s}^{\rm VI}(u)&\:=\: \\
        &\begin{pmatrix} 
        e^{-\alpha u}\bigl(s\cosh(2\alpha u)+a\sinh(2\alpha u)\bigr) 
        &b\,\sinh(2\alpha u)\\[6pt]
        c\,\sinh(2\alpha u)& e^{\alpha u}\bigl(s\cosh(2\alpha u)-a\sinh(2\alpha u)\bigr)
        \end{pmatrix}\,,
    \end{aligned}
    \end{equation}
    for $[s:a:b:c]\in\PP^3$, and
    \begin{equation}\label{eq:XYZ7VIK2}
        K_{2}^{\rm VI}(u)\:=\:\begin{pmatrix}
            f(u) e^{-\alpha u} & g(u) \\
            0 & f(u) e^{\alpha u}
        \end{pmatrix}
    \end{equation}
    where $f(u),g(u)\in\mathcal{M}$ are not identically zero at the same time.
    \item When $\beta_1 = 0$ and $\beta_2 \neq 0$, the checked $R$-matrix is the transpose of \eqref{eq:XYZ7VIR} with $\beta_1$ replaced by $\beta_2$. Thus, the corresponding two families of $K$-matrices can be obtained by transposing \eqref{eq:XYZ7VIK1} and \eqref{eq:XYZ7VIK2}, respectively.
    \item When $\beta_1=\beta_2 = 0$, the checked $R$-matrix coincides with the XYZ-1 model with $\lambda = \mu = \alpha$.
\end{itemize}

\paragraph{Non-generic parameters VII: $\bm{\alpha =\omega=0}$} In this case, the checked $R$-matrix coincides with that of the XYZ-6 model under the identification
\[
(\alpha,\beta,\gamma_1,\gamma_2)_{\rm XYZ-6}
\:=\:(0,0,\beta_1,\beta_2)\,.
\]
\begin{itemize}
    \item When $\beta_1\beta_2\neq 0$, this corresponds to the generic case of XYZ-6.
    \item When $\beta_1\beta_2=0$, this reduces to Case~III of XYZ-6.
\end{itemize}

\paragraph{Non-generic parameters VIII: Corner limits} Similar to the discussion performed in XYZ-6, we consider the limits where the resulting checked $R$-matrices have an upper right or lower left corner. More specifically, we consider
\[
    \omega \:\to\: \infty\,,\quad \frac{\alpha}{\omega } \:\to\: \epsilon \:=\: \pm 1\,, \quad \omega^2 - \alpha^2 \:\to\: \sigma^2\,,\quad \beta_1 \beta_2 \:\to\: \kappa^2\,,
\]
for some finite $\sigma$ and $\kappa$, and we shall consider the limits
\begin{equation}
    \left( \beta_1 , \beta_2 \right) \:\to \: \left( \rho \omega, \dfrac{\kappa^2}{\rho \omega} \right)\quad \text{or} \quad  \left(  \dfrac{\kappa^2}{\rho \omega} , \rho \omega\right)\,,
\end{equation}
for a fixed $\rho\neq 0$.
\begin{itemize}
    \item When $\sigma^2\neq \kappa^2$, the corresponding checked $R$-matrices are
    \begin{equation}
    \begin{aligned}
    &\check{R}_{\rm up}(u)\:=\:\begin{pmatrix}
        \epsilon & 0 & 0 & \dfrac{\rho\,s_7^\prime}{1 - \kappa^2 {s_7}^2} \\[4pt]
        0 & 0 & 1 & 0 \\
        0 & 1 & 0 & 0 \\
        0 & 0 & 0 & -\epsilon
    \end{pmatrix}\ \\
    &\text{or}\quad
    \check{R}_{\rm low}(u)\:=\:\begin{pmatrix}
        \epsilon & 0 & 0 & 0\\[4pt]
        0 & 0 & 1 & 0 \\
        0 & 1 & 0 & 0 \\
        \dfrac{\rho\,s_7^\prime}{1 - \kappa^2 {s_7}^2}  & 0 & 0 & -\epsilon
    \end{pmatrix}\,.
    \end{aligned}
    \end{equation}
    The $K$-matrix solution for $\check{R}_{\rm up}(u)$, denoted as $K^{{\rm VIII},t}_{s,{\rm up}}(u)$, is given as
    \begin{equation} \label{eq:XYZ7VIII1}
        K^{{\rm VIII},1,t}_{s,{\rm up}}(u)\:=\:\begin{pmatrix}
            k^{\rm VIII}_t(s,u) & b\, s_7 \, s_7^\prime \\
            0 & k^{\rm VIII}_t(s,-u)
        \end{pmatrix}\,,
    \end{equation}
    where $t=\pm 1$ and
    \begin{equation}
        k^{\rm VIII}_t(s,u) \:=\: \left( s\, s_7^\prime + a\, s_7 \right) \left( 1-\kappa^2 {s_7}^2 \right) + t \epsilon\, \kappa \, {s_7}^2 \left[ a\, s_7^\prime + s \left(\kappa^2 - \sigma^2\right) s_7 \right]\,,
    \end{equation}
    for $[s:a:b]\in\PP^2$ and $b^2 = 2 \rho \left[ a^2 + \left( \sigma^2 - \kappa^2 \right) s^2 \right]$. When $\kappa =0$, two different branches of \eqref{eq:XYZ7VIII1} associated with $t=\pm 1$ merges. The $K$-matrix for $\check{R}_{\rm low}(u)$ is just the transpose of \eqref{eq:XYZ7VIII1}. The expressions for $s_7(u)$ for different choices of parameters are summarized in Table~\ref{tab:XYZ7cornerlimits}.

    \begin{table}[htbp]
    \centering
    \renewcommand{\arraystretch}{1.8}
    \setlength{\tabcolsep}{5pt}
    \resizebox{\linewidth}{!}{
    \begin{tabular}{@{}ccccccc@{}}
    \toprule
    \multirow{2}{*}{Case}
    & \multirow{2}{*}{Parameters}
    & \multirow{2}{*}{$\alpha^2$}
    & \multicolumn{2}{c}{$(\beta_1,\beta_2)$}
    & \multirow{2}{*}{$s_7(u)$}
    & \multirow{2}{*}{Corner entry} \\
    \cmidrule(lr){4-5}
    & & & Up-right & Lower-left & & \\
    \midrule
    Elliptic
    & $\sigma\kappa\ne0$
    & $\omega^2-\sigma^2$
    & $\left(\rho\omega,
    \dfrac{\kappa^2}{\rho\omega}\right)$
    & $\left(\dfrac{\kappa^2}{\rho\omega}, \rho\omega\right)$
    & $\dfrac{\mathrm{sn}(\kappa u\mid m)}{\kappa}$
    & $\rho\dfrac{\mathrm{dn}(\kappa u\mid m)}{\mathrm{cn}(\kappa u\mid m)}$ \\[4pt]
    Trigonometric
    & $\kappa=0,\ \sigma\ne0$
    & $\omega^2-\sigma^2$
    & $(\rho\omega,0)$
    & $(0,\rho\omega)$
    & $\dfrac{\sin(\sigma u)}{\sigma}$
    & $\rho\cos(\sigma u)$ \\[4pt]
    Trigonometric
    & $\kappa\ne0,\ \sigma=0$
    & $\omega^2$
    & $\left(\rho\omega, \dfrac{\kappa^2}{\rho\omega}\right)$
    & $\left(\dfrac{\kappa^2}{\rho\omega},\rho\omega\right)$
    & $\dfrac{\sin(\kappa u)}{\kappa}$
    & $\dfrac{\rho}{\cos(\kappa u)}$ \\[4pt]
    \bottomrule
    \end{tabular}}
    \caption{Parameter choices and $s_7(u)$ functions for the corner limits of the XYZ-7 model with $\sigma^2\ne\kappa^2$. Here $m=\sigma^2/\kappa^2$ for $\kappa\ne0$. The last column gives $(\check R_{\rm up})_{14}=(\check R_{\rm low})_{41}$.}
    \label{tab:XYZ7cornerlimits}
    \end{table}
    
    \item When $\sigma^2 = \kappa^2$, the checked $R$-matrix becomes
    \begin{equation}
    \check{R}_{\rm up}(u)\:=\:\begin{pmatrix}
        \epsilon & 0 & 0 & \rho \\
        0 & 0 & 1 & 0 \\
        0 & 1 & 0 & 0 \\
        0 & 0 & 0 & -\epsilon
    \end{pmatrix}\quad \text{or}\quad 
    \check{R}_{\rm low}(u)\:=\:\begin{pmatrix}
        \epsilon & 0 & 0 & 0\\
        0 & 0 & 1 & 0 \\
        0 & 1 & 0 & 0 \\
        \rho  & 0 & 0 & -\epsilon
    \end{pmatrix}\,.
    \end{equation}
    Then, the corresponding $K$-matrix solutions are given by
    \begin{equation}
    \begin{aligned}
        &K^{{\rm VIII},2,t}_{{\rm up}}(u)\:=\:\begin{pmatrix}
            f(u) + g(u) & t\, \zeta\, g(u) \\
            0 & f(u) - g(u) 
        \end{pmatrix} \\
        &\text{or}\quad 
        K^{{\rm VIII},2,t}_{{\rm low}}(u) \:=\:\begin{pmatrix}
            f(u) + g(u) & 0\\
            t\, \zeta\, g(u)  & f(u) - g(u) 
        \end{pmatrix}\,,
    \end{aligned}
    \end{equation}
    for $t = \pm 1$, $\zeta^2 = 2\rho$ and $f(u),g(u)\in\mathcal{M}$ being not identically zero simutaneously.

\end{itemize}

\subsubsection{XYZ-8} The checked $R$-matrix of XYZ-8 model is given by
\begin{equation}
    \check{R}\:=\:\begin{pmatrix}
    \cosh(\beta u) & 0 & 0 & \kappa\sinh(\omega u)\\
    0 & \cosh(\omega u) & -\sinh(\beta u) & 0\\
    0 & \sinh(\beta u) & \cosh(\omega u) & 0\\
    -\kappa^{-1}\sinh(\omega u) & 0 & 0 & \cosh(\beta u)
\end{pmatrix}\,,
\end{equation}
where $\kappa \neq 0$.

\paragraph{Generic parameters} For generic parameters satisfying $\beta \omega\neq 0$ and $\beta^2 \neq \omega^2$, there are two families of $K$-matrix solutions, given by
\begin{equation}\label{eq:xyz8-gen}
\begin{aligned}
    K^t_{1}(u)&\:=\: \begin{pmatrix}
        a & b\sinh((\beta- t\omega)u) \\
        t \kappa^{-1} b \sinh((\beta -t \omega)u) & a
    \end{pmatrix}\,,\\
    K^t_{2}(u) &\:=\: \begin{pmatrix}
        a & b\cosh((\beta +t\omega) u) \\
        t \kappa^{-1} b \cosh((\beta +t \omega)u) & -a
    \end{pmatrix}\,,
\end{aligned}
\end{equation}
for $[a:b] \in \PP^1 $ and $t = \pm 1$.

\paragraph{Non-generic parameters I: $\bm{\omega^2=\beta^2 \neq 0}$} Let $\omega = \epsilon \beta$ with $\epsilon = \pm 1$, then the checked $R$-matrix becomes
\begin{equation}
    \check{R}_\epsilon(u) \:=\: \begin{pmatrix}
    \cosh(\beta u) & 0 & 0 & \epsilon \kappa\sinh(\beta u)\\
    0 & \cosh(\beta u) & -\sinh(\beta u) & 0\\
    0 & \sinh(\beta u) & \cosh(\beta u) & 0\\
    -\epsilon \kappa^{-1}\sinh(\beta u) & 0 & 0 & \cosh(\beta u)
\end{pmatrix}\,,
\end{equation}
which has two families of $K$-matrix solutions. The first one is given by
\begin{multline}\label{eq:xyz8-I1}
     K^{\rm I}_{1,s}\:=\: s \,\mathbf{1}_2 \\
     + \sinh(2\beta u) \times \begin{pmatrix}
         a & b\cosh^2 (\beta u) + \epsilon \kappa c \sinh^2(\beta u) \\
         c \cosh^2(\beta u) + \epsilon \kappa^{-1} b\sinh^2(\beta u) & -a
     \end{pmatrix}\,,
\end{multline}
for $[s:a:b:c]\in \PP^3$, and the second one is
\begin{equation}\label{eq:xyz8-I2}
    K^{\rm I}_2(u)\:=\: \begin{pmatrix}
        f(u) &\epsilon \kappa g(u) \\
        g(u) & f(u) 
    \end{pmatrix}\,,
\end{equation}
where $f(u),g(u)\in \mathcal{M}$ are not both identically zero. 

\paragraph{Non-generic parameters II: $\bm{\beta\omega = 0}$ and $\bm{(\beta,\omega)\neq (0, 0)}$} There are two situations depending on whether $\beta \neq 0$ or $\omega \neq 0$:
\begin{itemize}
    \item When $\omega = 0$ and $\beta \neq 0$, the checked $R$-matrix becomes
    \begin{equation}
        \check{R}(u)\:=\: \begin{pmatrix}
            \cosh(\beta u) & 0 & 0 & 0\\
            0 & 1 & -\sinh(\beta u) & 0\\
            0 & \sinh(\beta u) & 1 & 0 \\
            0 & 0 & 0 & \cosh(\beta u)
        \end{pmatrix}\,,
    \end{equation}
    which coincides with that of the XYZ-2 model under the identification
    \begin{equation}
        \left( \eta , \nu, \kappa, \omega \right)_{\rm XYZ-2} \:=\: \left( \frac{i\pi }{2}, 0, i, \beta \right)\,.
    \end{equation}
    \item When $\beta = 0$ and $\omega \neq 0$, after removing an overall scalar factor of $\cosh(\omega u)$, the checked $R$-matrix coincides with that of the XYZ-6 model under the identification
    \begin{equation}
        \left( \alpha,\beta,\gamma_1,\gamma_2 \right)_{\rm XYZ-6}\:=\: \left( 0,0,\kappa\omega , -\kappa^{-1}\omega\right)\,,
    \end{equation}
    and the corresponding function $s_6(u)$ is given by $s_6(u) = \sinh (\omega u) / (\omega )$.
\end{itemize}
In both situations above, the $K$-matrix solution is
\begin{equation}
    K^{\rm II}_s(u)\:=\: \begin{pmatrix}
    \begin{gathered}
    s\cosh((\beta+\omega)u)\\
    +a\sinh((\beta+\omega)u)
    \end{gathered}
    & b\sinh(2(\beta+\omega)u) \\[8pt]
    c\sinh(2(\beta+\omega)u) &
    \begin{gathered}
    s\cosh((\beta+\omega)u)\\
    -a\sinh((\beta+\omega)u)
    \end{gathered}
    \end{pmatrix}\,.
\end{equation}
Here $[s:a:b:c]\in\PP^3$.

\paragraph{Non-generic parameters III: $\bm{\beta = \omega = 0}$} In this case, the checked $R$-matrix reduces to $\mathbf{1}_4$, and the so the corresponding $K$-matrix solution is given by $K_{\rm comm}$.

\paragraph{Non-generic parameters IV: Corner limits} Here, we consider the limit $\omega \to 0$ with 
\begin{equation} \label{eq:XYZ8IVlim}
    \kappa \omega \to \rho\quad \text{or}\quad - \frac{\omega }{\kappa} \to \rho\,,
\end{equation}
respectively, for some fixed $\rho \neq 0$.

\begin{itemize}
    \item When $\beta \neq 0$, in the limit of \eqref{eq:XYZ8IVlim}, the corresponding checked $R$-matrices are
    \begin{equation}
    \begin{aligned}
        & \check{R}_{\rm up}\:=\: \begin{pmatrix}
            \cosh(\beta u) & 0 & 0 & \rho u \\
            0 & 1  &- \sinh (\beta u) & 0\\
            0 & \sinh( \beta u) & 1 & 0 \\
            0 & 0 & 0 & \cosh(\beta u) 
        \end{pmatrix} \\
        & \text{or}\quad 
        \check{R}_{\rm low}\:=\: \begin{pmatrix}
            \cosh(\beta u) & 0 & 0 & 0\\
            0 & 1 &- \sinh (\beta u) & 0\\
            0 & \sinh( \beta u) & 1 & 0 \\
             \rho u  & 0 & 0 & \cosh(\beta u) 
        \end{pmatrix}\,.
    \end{aligned}
    \end{equation}
    One can see that $\check{R}_{\rm up}$ is the same as Case~III of the XYZ-4 model, and hence the corresponding two families of $K$-matrices are given by \eqref{eq:XYZ-4-nu0}. On the other hand, $\check{R}_{\rm low}$ is the transpose of $\check{R}_{\rm up}(u)$ with $\beta$ replaced by $-\beta$. Therefore, the corresponding $K$-matrices can be obtained by transposing the two $K$-matrices in \eqref{eq:XYZ-4-nu0}, replacing $\beta$ with $-\beta$.
    \item When $\beta = 0$, in the limit of \eqref{eq:XYZ8IVlim}, the corresponding checked $R$-matrices are
    \begin{equation}
        \check{R}_{\rm up}(u)\:=\: \mathbf{1}_4 + \rho\,u \, E^{(4)}_{14}\quad \text{or}\quad \check{R}_{\rm low}(u)\:=\: \mathbf{1}_4 + \rho\,u\, E^{(4)}_{41}\,,
    \end{equation}
    which are \eqref{eq:XYZ6III1} and \eqref{eq:XYZ6III2} in Case~III of the XYZ-6 model after taking $\gamma_1 = \rho$ and $\gamma_2 = \rho$, respectively. The $K$-matrices are given by
    \begin{equation}
    \begin{aligned}
        &K_{\rm lin}\ \text{and}\ K_{\rm span}(E_{12})\,,\quad \text{for }\ \check{R}_{\rm up}(u)\,, \\
        &K_{\rm lin}\ \text{and}\ K_{\rm span}(E_{21})\,,\quad \text{for }\ \check{R}_{\rm low}(u)\,.
    \end{aligned}
    \end{equation}
\end{itemize}

\subsection{Non-XYZ-type models}

\subsubsection{Non-XYZ-1} The checked $R$-matrix for non-XYZ-1 model is
\begin{equation}
    \check{R}(u)\:=\:
    \begin{pmatrix}1 & \dfrac{\alpha_{1}}{\alpha_{5}}(e^{\alpha_{5}u}-1) & \dfrac{\alpha_{2}}{\alpha_{5}}(1-e^{-\alpha_{5}u}) & \dfrac{\alpha_{1}\alpha_{3}+\alpha_{2}\alpha_{4}}{\alpha^{2}_{5}}\bigl(\cosh(\alpha_{5}u)-1\bigr)\\[10pt]
    0 & e^{\alpha_{5}u} & 0 & \dfrac{\alpha_{3}}{\alpha_{5}}(e^{\alpha_{5}u}-1)\\[10pt]
    0 & 0 & e^{-\alpha_{5}u} & \dfrac{\alpha_{4}}{\alpha_{5}}(1-e^{-\alpha_{5}u})\\[10pt]
    0 & 0 & 0 & 1
    \end{pmatrix}\,,
\end{equation}
where $\alpha_1\alpha_3=\alpha_2\alpha_4$.

\paragraph{Generic parameters} For the generic parameters satisfying
\[
    \alpha_5\:\neq\: 0\,,\quad \left( \alpha_1 - \alpha_4 \right) \left( \alpha_2 - \alpha_3 \right)\:\neq \:0\,,
\]
the $K$-matrix solution is given by
\begin{equation} \label{eq:nonXYZ1gen}
    K_s(u) \:=\: \begin{pmatrix}
        s + a \left( 1- e^{-\alpha_5 u}\right) & b \sinh (\alpha_5 u) \\
        0 & s + a \left( 1 - e^{\alpha_5 u}\right)
    \end{pmatrix}\,, \quad [s:a:b]\in \PP^2\,.
\end{equation}

\paragraph{Non-generic parameters I: $\bm{\alpha_5 \neq 0, \alpha_1 = \alpha_4}$ and $\bm{\alpha_2 \neq \alpha_3}$} In this case, the constraint $\alpha_1 \alpha_3 = \alpha_2 \alpha_4$ implies $\alpha_1 = \alpha_4 = 0$. The checked $R$-matrix becomes
\begin{equation}
    \check{R}(u)\:=\: \begin{pmatrix}
        1 & 0 & \dfrac{\alpha_2}{\alpha_5}\left( 1 - e^{-\alpha_5 u} \right) & 0 \\[10pt]
        0 & e^{\alpha_5 u} & 0 & \dfrac{\alpha_3}{\alpha_5} \left( e^{\alpha_5 u} - 1 \right)\\[10pt]
        0 & 0 & e^{-\alpha_5 u} & 0 \\
        0 & 0 & 0 & 1
    \end{pmatrix}\,.
\end{equation}
There are two families of $K$-matrix solutions: the first one has the same expression as \eqref{eq:nonXYZ1gen}, while the second one is
\begin{equation}
    K^{\rm I}(u) \:=\: \begin{pmatrix}
        e^{-\alpha_5 u} f(u) & g(u) \\
        0 & e^{\alpha_5 u} f(u) 
    \end{pmatrix}\,,
\end{equation}
where $f(u),g(u)\in \mathcal{M}$ are not both identically zero.

\paragraph{Non-generic parameters II: $\bm{\alpha_5 \neq 0, \alpha_1 \neq \alpha_4}$ and $\bm{\alpha_2 = \alpha_3}$} In this case, we have $\alpha_2 = \alpha_3 = 0$, and the checked $R$-matrix becomes
\begin{equation}
    \check{R}(u)\:=\: \begin{pmatrix}
        1 & \dfrac{\alpha_1}{\alpha_5}\left(  e^{\alpha_5 u} - 1 \right) & 0 & 0 \\[10pt]
        0 & e^{\alpha_5 u} & 0 & 0\\[10pt]
        0 & 0 & e^{-\alpha_5 u} & \dfrac{\alpha_4}{\alpha_5} \left( 1- e^{-\alpha_5 u}  \right) \\[10pt]
        0 & 0 & 0 & 1
    \end{pmatrix}\,.
\end{equation}
There are three families of $K$-matrix solutions. The first one is given by $K_{\rm diag}$, the second one is given by \eqref{eq:nonXYZ1gen}, and the third one is 
\begin{equation}
    K^{\rm II}_{s}(u)\:=\: \begin{pmatrix}
        e^{-\alpha_5 u}\left[ s+ a \left( 1- e^{-\alpha_5 u} \right) \right] & 0 \\
        b \sinh (\alpha_5 u) & e^{\alpha_5 u}\left[ s+ a \left( 1- e^{\alpha_5 u} \right) \right] 
    \end{pmatrix}\,,\quad [s:a:b]\in \PP^2\,.
\end{equation}

\paragraph{Non-generic parameters III: $\bm{\alpha_5\neq 0, \alpha_1 = \alpha_4}$ and $\bm{\alpha_2 = \alpha_3}$} In this case, the checked $R$-matrix becomes
\begin{equation}
    \check{R}(u)\:=\: \begin{pmatrix}
        1 & \dfrac{\alpha_1}{\alpha_5} \left(e^{\alpha_5 u} - 1 \right) & \dfrac{\alpha_2}{\alpha_5}\left( 1 - e^{ - \alpha_5 u} \right) & \dfrac{2\alpha_1 \alpha_2}{\alpha_5^2}\left( \cosh(\alpha_5 u ) -1 \right) \\[10pt]
        0 & e^{\alpha_5 u} & 0 & \dfrac{\alpha_2}{\alpha_5} \left( e^{\alpha_5 u} - 1 \right) \\[10pt]
        0 & 0 & e^{ -\alpha_5 u} & \dfrac{\alpha_1}{\alpha_5} \left( 1 - e^{-\alpha_5 u}\right) \\[10pt]
        0 & 0 & 0 & 1
    \end{pmatrix}\,,
\end{equation}
and the corresponding $K$-matrix solution can be written as
\begin{equation}
    K^{\rm III}(u)\:=\: S(u)\, K_{\rm comm}\, S(u)\,,
\end{equation}
where $S(u)$ is defined by
\begin{equation}
    S(u)\:=\: \begin{pmatrix}
        e^{-\alpha_5 u /2} & - \dfrac{2\alpha_2}{\alpha_5} \sinh\left(\dfrac{\alpha_5\, u }{2}\right) \\[10pt]
        0 & e^{\alpha_5 u / 2}
    \end{pmatrix}\,.
\end{equation}
In particular, when $\alpha_1 = \alpha_2 = 0$, the $R$-matrix becomes $\check{R} = {\rm diag}(1, e^{\alpha_5 u }, e^{-\alpha_5 u }, 1)$, which coincides with Case~I of the XYZ-1 model with $\lambda=\mu = \alpha_5$.

\paragraph{Non-generic parameters IV: $\bm{\alpha_5 \to 0}$ with $\bm{(\alpha_1 - \alpha_4)(\alpha_2 - \alpha_3) \neq 0}$ } In this limit, the checked $R$-matrix becomes
\begin{equation}
    \check{R}(u)\:=\: \begin{pmatrix}
        1 & \alpha_1 u & \alpha_2 u & \alpha_1 \alpha_3 u^2 \\
        0 & 1 & 0 & \alpha_3 u \\
        0 & 0 & 1 & \alpha_4 u \\
        0 & 0 & 0 & 1
    \end{pmatrix}\,, \quad \text{with } \ \alpha_1 \alpha_3 = \alpha_2 \alpha_4\,.
\end{equation}
The $K$-matrix solution is given by
\begin{equation}\label{eq:nonXYZ1VI}
    K^{\rm IV}_s(u)\:=\: \begin{pmatrix}
        s + a u - \dfrac{\alpha_2 + \alpha_3}{2} c u^2 & b u + \alpha_2 \alpha_3 c u^3 \\[5pt]
        c u & s - a u - \dfrac{\alpha_2 + \alpha_3}{2} c u^2
    \end{pmatrix}\,,\quad [s:a:b:c]\in \PP^3\,.
\end{equation}

\paragraph{Non-generic parameters V: $\bm{\alpha_5 \to 0}$ with $\bm{\alpha_1 = \alpha_4}$ and $\bm{\alpha_2 \neq \alpha_3}$} In this case, we have $\alpha_1 = \alpha_4 = 0$ and the checked $R$-matrix reduces to 
\begin{equation}
    \check{R}(u) \:=\: \begin{pmatrix}
        1 & 0 & \alpha_2 u & 0 \\
        0 & 1 & 0 & \alpha_3 u \\
        0 & 0 & 1 & 0 \\
        0 & 0 & 0 & 1 
    \end{pmatrix}\,.
\end{equation}
There are two families of $K$-matrix solutions. The first one is given by \eqref{eq:nonXYZ1VI}, and the second one is given by $K_{\rm span}(E_{12})$.

\paragraph{Non-generic parameters VI: $\bm{\alpha_5 \to 0}$ with $\bm{\alpha_1 \neq \alpha _4}$ and $\bm{\alpha_2 = \alpha_3}$} The conditions imply that $\alpha_2 = \alpha_3 = 0$, and so the reduced checked $R$-matrix is
\begin{equation}
    \check{R}(u) \:=\: \begin{pmatrix}
        1 & \alpha_1 u & 0 & 0 \\
        0 & 1 & 0 & 0 \\
        0 & 0 & 1 & \alpha_4 u \\
        0 & 0 & 0 & 1
    \end{pmatrix}\,.
\end{equation}
There are two families of $K$-matrix solutions, given by $K_{\rm diag}$ and $K_{\rm lin}$.

\paragraph{Non-generic parameters VII: $\bm{\alpha_5 \to 0}$ with $\bm{\alpha_1 =\alpha_4}$ and $\bm{\alpha_2 = \alpha_3}$} The checked $R$-matrix becomes
\begin{equation}
    \check{R}(u)\:=\: \begin{pmatrix}
        1 & \alpha_1 u & \alpha_2 u & \alpha_1 \alpha_2 u^2 \\
        0 & 1 & 0 & \alpha_2 u\\
        0 & 0 & 1 & \alpha_1 u\\
        0 & 0 & 0 & 1
    \end{pmatrix}\,.
\end{equation}
Its $K$-matrix solution is given by 
\begin{equation}
    K^{\rm VII}(u) \:=\: \begin{pmatrix}
        f(u) + \left(a - \alpha_2 c u \right) g(u) & \left( b+\alpha_2^2 c u^2\right) g(u) - 2 \alpha_2 u f(u) \\
        c g(u) & f(u) - \left( a+ \alpha_2 c u\right) g(u)
    \end{pmatrix}\,,
\end{equation}
where $a,b,c\in \CC$ and $f(u),g(u)\in\mathcal{M}$ such that $K(u)\not\equiv 0$.

\subsubsection{Non-XYZ-2}

The checked $R$-matrix for this model is given by
\begin{equation} \label{eq:nonXYZ2genR}
    \check{R}(u)\:=\:\mathbf{1}_4+
    \frac{\sinh(\alpha_1u)}{\alpha_1}H_2+
    \frac{\cosh(\alpha_1u)-1}{\alpha_1^2}H_2^2\,,
\end{equation}
where
\begin{equation}
    H_2\:=\:
    \begin{pmatrix}
        0 & \alpha_2 & \alpha_3-\alpha_2 & \alpha_5\\
        0 & \alpha_1 & 0 & \alpha_4\\
        0 & 0 & -\alpha_1 & \alpha_3-\alpha_4\\
        0 & 0 & 0 & 0
    \end{pmatrix}\,.
\end{equation}

\paragraph{Generic parameters} Here we consider the generic parameters satisfying
\begin{equation}
    \alpha_1 \:\neq\: 0\,, \quad \alpha_3 \:\neq\: \alpha_2+ \alpha_4\,,\quad \alpha_1 \alpha_5\:\neq \: \alpha_3\left( \alpha_2 - \alpha_3 + \alpha_4 \right)\,.
\end{equation}
The $K$-matrix solution for this generic case is given by
\begin{equation}\label{eq:nonXYZ2genK}
    K_s(u) \:=\: \begin{pmatrix}
        s + a \left(1-e^{-\alpha_1 u} \right) & b \sinh (\alpha_1 u) \\
        0 & s + a\left(1 - e^{\alpha_1 u}\right) 
    \end{pmatrix}\,,
\end{equation}
where $[s:a:b]\in \PP^2$ subject to $a (s+a) = 0$. This constraint gives two branches, $a=0$ and $a=-s$. In particular, when $s=0$, the two branches coincide, leading to $E_{12}$ up to an overall scalar.

\paragraph{Non-generic parameters I: $\bm{\alpha_1\neq 0, \alpha_3 \neq \alpha_2 + \alpha_4}$ and $\bm{\alpha_1 \alpha_5 = \alpha_3(\alpha_2 - \alpha_3 + \alpha_4)}$} The checked $R$-matrix is given by \eqref{eq:nonXYZ2genR} by taking
\begin{equation}
    \alpha_5 \:=\:\frac{\alpha_3(\alpha_2 - \alpha_3 + \alpha_4)}{\alpha_1}\,,
\end{equation}
and the $K$-matrix solution is given by \eqref{eq:nonXYZ2genK}, but now there are no restrictions on the parameters $[s:a:b]\in\PP^2$.

\paragraph{Non-generic parameters II: $\bm{\alpha_1 \alpha_5 \neq 0}$ and $\bm{\alpha_3 = \alpha_2 + \alpha_4}$} The checked $R$ matrix becomes
\begin{equation}
    \check{R}(u)\:=\:\begin{pmatrix}
    1 &\dfrac{\alpha_2}{\alpha_1}(e^{\alpha_1u}-1) & \dfrac{\alpha_4}{\alpha_1}(1-e^{-\alpha_1u}) & 
    \dfrac{\alpha_5}{\alpha_1}\sinh(\alpha_1u)+\dfrac{2\alpha_2\alpha_4}{\alpha_1^2} (\cosh(\alpha_1u)-1)
    \\[10pt]
    0  &e^{\alpha_1 u}  &0 & \dfrac{\alpha_4}{\alpha_1}(e^{\alpha_1 u}-1) \\[10pt]
    0 &0 &e^{-\alpha_1u} &\dfrac{\alpha_2}{\alpha_1}(1-e^{-\alpha_1u}) \\[10pt]
    0 &0 &0 &1
    \end{pmatrix}\,.
\end{equation}
There are two families of $K$-matrix solutions. The first one is given by
\begin{equation}
    K^{\rm II}_{1,s}\:=\:\begin{pmatrix}
        s\,\cosh(\alpha_1 u) + a \, \sinh (\alpha_1 u) & \dfrac{2\alpha_4 a}{\alpha_1} \sinh(\alpha_1 u) + b\, \sinh(2\alpha_1 u) \\
        0 & s\, \cosh(\alpha_1u) - a\,\sinh(\alpha_1 u)
    \end{pmatrix}\,,
\end{equation}
for $[s:a:b]\in \PP^2$, and the second one is
\begin{equation}
    K^{\rm II}_2(u)\:=\: \begin{pmatrix}
        e^{-\alpha_1 u} f(u) & g(u) \\
        0 & e^{\alpha_1 u } f(u)
    \end{pmatrix}\,,
\end{equation}
where $f(u),g(u)\in \mathcal{M}$ such that $K^{\rm II}_2(u) \not\equiv 0$.

\paragraph{Non-generic parameters III: $\bm{\alpha_1\neq 0, \alpha_3 = \alpha_2 + \alpha_4}$ and $\bm{\alpha_5 = 0}$} 
In this case, the checked $R$-matrix becomes
\begin{equation}
    \check{R}(u)\:=\: \begin{pmatrix}
    1 & \dfrac{\alpha_2}{\alpha_1}(e^{\alpha_1 u}-1) & \dfrac{\alpha_4}{\alpha_1}(1-e^{-\alpha_1 u}) & \dfrac{2\alpha_2\alpha_4}{\alpha_1^2} (\cosh(\alpha_1 u)-1) \\[8pt]
    0 &e^{\alpha_1 u} &0 & \dfrac{\alpha_4}{\alpha_1}(e^{\alpha_1 u}-1) \\[8pt]
    0 &0 &e^{-\alpha_1 u} &\dfrac{\alpha_2}{\alpha_1}(1-e^{-\alpha_1u})\\[8pt]
    0 &0 &0 &1
\end{pmatrix}\,.
\end{equation}
One can see this coincides with Case~III of the Non-XYZ-1 model under the identification
\begin{equation}
    \left(\alpha_1,\alpha_2,\alpha_3,\alpha_4,\alpha_5 \right)_{\rm Non-XYZ-1} \:=\: \left( \alpha_2, \alpha_4, \alpha_4, \alpha_2, \alpha_1 \right)\,.
\end{equation}

\paragraph{Non-generic parameters IV: $\bm{\alpha_1 \to 0}$ with $\bm{\alpha_3 \neq 0}$ and $\bm{ \alpha_3 \neq \alpha_2 + \alpha_4}$} In the limit of $\alpha_1\to 0$, the checked $R$-matrix becomes
\begin{equation}
    \check{R}(u)\:=\: \begin{pmatrix}
    1 &\alpha_2 u  &(\alpha_3 - \alpha_2) u & \alpha_5 u+ \dfrac{2\alpha_2\alpha_4-\alpha_3(\alpha_2-\alpha_3+\alpha_4)} {2} u^2 \\[10pt]
    0 &1 &0  &\alpha_4 u\\
    0 &0 &1 &(\alpha_3-\alpha_4)u\\
    0 &0 &0 &1
\end{pmatrix}\,.
\end{equation}
The $K$-matrix solution is
\begin{equation}
    K^{\rm IV}(u)\:=\:\begin{pmatrix}
        s & b\, u\\
        0 & s
    \end{pmatrix}\,,\quad [s:b]\in \PP^1\,.
\end{equation}

\paragraph{Non-generic parameters V: $\bm{\alpha_1 \to 0}$ with $\bm{\alpha_3 = 0}$ and $\bm{ \alpha_2 + \alpha_4 \neq 0}$} In this case, the checked $R$-matrix reduces to 
\begin{equation}\label{eq:nonxyz2VR1}
    \check{R}(u)\:=\: \begin{pmatrix}
        1 & \alpha_2 u & -\alpha_2 u & \alpha_5 u + \alpha_2 \alpha_4 u^2 \\
        0 &1 &0 &\alpha_4 u \\ 
        0 &0 &1 &-\alpha_4 u\\
        0 &0 &0 &1
    \end{pmatrix}\,.
\end{equation}
Its $K$-matrix solution is given by
\begin{equation}
    K^{\rm V}_s(u) \:=\: \begin{pmatrix}
        s + a u + \dfrac{\alpha_2 -\alpha_4}{2} c u^2 & b u - \alpha_2 \alpha_4 c u^3 \\
        c u & s - a u + \dfrac{\alpha_2 - \alpha_4}{2} c u^2
    \end{pmatrix}\,, \quad [s:a:b:c]\in \PP^3\,.
\end{equation}

\paragraph{Non-generic parameters VI: $\bm{\alpha_1 \to 0}$ with $\bm{\alpha_3 = \alpha_2 + \alpha_4}$ and $\bm{\alpha_5 \neq 0}$} In this case, the checked $R$-matrix becomes
\begin{equation}\label{eq:nonxyz2VIR1}
    \check{R}(u)\:=\: \begin{pmatrix}
        1 & \alpha_2 u & \alpha_4 u & \alpha_5 u + \alpha_2 \alpha_4 u^2 \\
        0 &1 &0 &\alpha_4 u \\ 
        0 &0 &1 &\alpha_2 u\\
        0 &0 &0 &1
    \end{pmatrix}\,.
\end{equation}
There are two families of $K$-matrix solutions. The first one is 
\begin{equation}
    K^{\rm VI}_{1,s}(u) \:=\: \begin{pmatrix}
        s + a u - \alpha_4 c u^2 & b u + \alpha_4^2 c u^3 \\
        c u & s - a u - \alpha_4 c u^2
    \end{pmatrix}\,,\quad [s:a:b:c]\in \PP^3\,,
\end{equation}
and the second one is given by $K_{\rm span}(E_{12})$.

\paragraph{Non-generic parameters VII: $\bm{\alpha_1 \to 0}$ with $\bm{\alpha_3 = \alpha_2 + \alpha_4}$ and $\bm{\alpha_5 =0}$} The checked $R$-matrix becomes
\begin{equation}
    \check{R}(u) \:=\: \begin{pmatrix}
        1 & \alpha_2 u & \alpha_4 u & \alpha_2 \alpha_4 u^2 \\
        0 &1 &0 & \alpha_4 u \\
        0 &0 &1 & \alpha_2 u\\
        0 &0 &0 &1
    \end{pmatrix}\,.
\end{equation}
The corresponding $K$-matrix can be written as
\begin{equation}
    K^{\rm VII}(u)\:=\: D(u) \, K_{\rm comm} \, D(u)\,,
\end{equation}
where $D(u)$ is defined as
\begin{equation}
    D(u) \:=\: \begin{pmatrix}
        1 &-\alpha_4 u\\
        0 & 1
    \end{pmatrix} \,.
\end{equation}

\subsubsection{Non-XYZ-3} 
The checked $R$-matrix for this model is
\begin{equation}
    \check{R}(u)\:=\:\begin{pmatrix}
    1 & \alpha_{3}(e^{\lambda u}-1) & \alpha_{3}(e^{\mu u}-1) & 0\\[2pt]
    0 & e^{\lambda u} & 0 & 0\\[2pt]
    0 & 0 & e^{\mu u} & 0\\[2pt]
    0 & 0 & 0 & 1
\end{pmatrix}\,.
\end{equation}

\paragraph{Generic parameters} In this case, we consider the generic parameters satisfying
\begin{equation}
    \alpha_3 \lambda \mu \:\neq\:0 \,,\quad \frac{\mu}{\lambda} \not\in\{1,-1,-2,-\frac{1}{2}\}\,.
\end{equation}
There are two families of $K$-matrix solutions given by
\begin{equation}\label{eq:nonXYZ3genK}
    \begin{aligned}
        K_{1,s}(u)&\:=\:
        \begin{pmatrix}
            s+a(e^{\mu u}-1) & 0\\[2pt]
            0 & s+a(e^{-\mu u}-1)
        \end{pmatrix}\,,\quad [s:a]\in \PP^1\,,\\[4pt]
        K_{2,s}(u)&\:=\:
        \begin{pmatrix}
            s+a(1 - e^{-\lambda u})
            & b \sinh(\lambda u)\\[2pt]
            0 & s+a(1- e^{\lambda u})
        \end{pmatrix}\,, \quad [s:a:b] \in \PP^2\,,
    \end{aligned}
\end{equation}
where the parameters of $K_{2,s}(u)$ are subject to the constraint 
\begin{equation}\label{eq:nonXYZ3genKconst}
    b + 2 \alpha_3\, a \:=\: 0\,,\quad \text{or}\quad s\:=\:a\:=\:0\,.
\end{equation}

\paragraph{Non-generic parameters I: $\bm{\alpha_3\lambda\neq 0, \mu =\lambda}$} In this case, the checked $R$-matrix becomes
\begin{equation}
    \check{R}(u)\:=\: \begin{pmatrix}
    1 & \alpha_{3}(e^{\lambda u}-1) & \alpha_{3}(e^{\lambda u}-1) & 0\\[2pt]
    0 & e^{\lambda u} & 0 & 0\\[2pt]
    0 & 0 & e^{\lambda u} & 0\\[2pt]
    0 & 0 & 0 & 1
    \end{pmatrix}\,.
\end{equation}
There are four families of $K$-matrix solutions. The first two are given by \eqref{eq:nonXYZ3genK} but with the constraint \eqref{eq:nonXYZ3genKconst} replaced by
\begin{equation}
    a\left( b + 2 \alpha_3 a \right)\:=\:0\,.
\end{equation}
The third $K$-matrix solution is 
\begin{equation}
    K^{\rm I}_{1,s}(u)\:=\: \begin{pmatrix}
        s & b\, \sinh(\lambda u) \\
        0 & s
    \end{pmatrix}\,, \quad [s:b]\in \PP^1\,,
\end{equation}
and the fourth $K$-matrix solution is
\begin{equation}
    K^{\rm I}_{2,s}(u)\:=\: \begin{pmatrix}
        s + a \left( 1 - e^{-\lambda u} \right) &0 \\
        \dfrac{2 a}{\alpha_3}\sinh(\lambda u)  & s + a \left( 1 - e^{\lambda u} \right)
    \end{pmatrix}\,, \quad [s:a]\in \PP^1\,.
\end{equation}

\paragraph{Non-generic parameters II: $\bm{\alpha_3\lambda\neq 0, \mu = -\lambda}$} The checked $R$-matrix becomes
\begin{equation}
    \check{R}(u)\:=\: \begin{pmatrix}
    1 & \alpha_{3}(e^{\lambda u}-1) & \alpha_{3}(e^{-\lambda u}-1) & 0\\[2pt]
    0 & e^{\lambda u} & 0 & 0\\[2pt]
    0 & 0 & e^{-\lambda u} & 0\\[2pt]
    0 & 0 & 0 & 1
    \end{pmatrix}\,.
\end{equation}
This coincides with that of the Non-XYZ-1 model under the identification
\begin{equation}
    \left( \alpha_1,\alpha_2,\alpha_3,\alpha_4,\alpha_5\right)_{\rm Non-XYZ-1}\:=\:\left( \alpha_3 \lambda, -\alpha_3 \lambda, 0, 0 ,\lambda  \right)\,.
\end{equation}

\paragraph{Non-generic parameters III: $\bm{\alpha_3\lambda\neq 0, \mu = - 2\lambda}$} The checked $R$-matrix becomes
\begin{equation}
    \check{R}(u)\:=\: \begin{pmatrix}
    1 & \alpha_{3}(e^{\lambda u}-1) & \alpha_{3}(e^{-2\lambda u}-1) & 0\\[2pt]
    0 & e^{\lambda u} & 0 & 0\\[2pt]
    0 & 0 & e^{-2\lambda u} & 0\\[2pt]
    0 & 0 & 0 & 1
    \end{pmatrix}\,.
\end{equation}
There are two families of $K$-matrix solution for this $R$-matrix, which are given by \eqref{eq:nonXYZ3genK} with the constraint \eqref{eq:nonXYZ3genK} replaced by
\begin{equation}
    (s+a)(b+2\alpha_3 a)\:=\:0\,.
\end{equation}
Thus, there are two branches of $K$-matrices in the second family of \eqref{eq:nonXYZ3genK}, associated with $a=-s$ and $b+2\alpha_3 a$, respectively.

\paragraph{Non-generic parameters IV: $\bm{\alpha_3\lambda\neq 0, \mu = - \lambda/2}$} The checked $R$-matrix becomes
\begin{equation}
    \check{R}(u)\:=\: \begin{pmatrix}
    1 & \alpha_{3}(e^{\lambda u}-1) & \alpha_{3}(e^{-\lambda u/2}-1) & 0\\[2pt]
    0 & e^{\lambda u} & 0 & 0\\[2pt]
    0 & 0 & e^{-\lambda u /2} & 0\\[2pt]
    0 & 0 & 0 & 1
    \end{pmatrix}\,.
\end{equation}
The expressions of $K$-matrix solutions in the generic case \eqref{eq:nonXYZ3genK} remain valid but with the constraint \eqref{eq:nonXYZ3genK} replaced by
\begin{equation}
    (s+2a)(b+2\alpha_3 a)\:=\:0\,,
\end{equation}
which allows two branches of $K$-matrices in the second family of \eqref{eq:nonXYZ3genK}, associated with $a=-s/2$ and $b+2\alpha_3 a$, respectively.

\paragraph{Non-generic parameters V: $\bm{\alpha_3= 0, \lambda \mu \neq 0, \lambda +\mu \neq 0}$} The checked $R$-matrix under this condition becomes
\begin{equation}
    \check{R}(u)\:=\: {\rm diag}\left( 1 , e^{\lambda u}, e^{\mu u}, 1 \right)\,,
\end{equation}
which coincides with the XYZ-1 model under the identification
\begin{equation}
    \left( \lambda,\mu \right)_{\rm XYZ-1}\:=\: \left( -\mu,\lambda \right)\,.
\end{equation}

\paragraph{Non-generic parameters VI: $\bm{\alpha_3= 0, \mu = -\lambda \neq 0}$} The checked $R$-matrix becomes
\begin{equation}
    \check{R}(u)\:=\: {\rm diag}\left( 1, e^{\lambda u}, e^{-\lambda u},1 \right)\,,
\end{equation}
which coincides with Case~I of the XYZ-1 model under the identification
\begin{equation}
    \left( \lambda,\mu \right)_{\rm XYZ-1}\:=\: \left( \lambda,\lambda \right)\,.
\end{equation}

\paragraph{Non-generic parameters VII: $\bm{\mu= 0, \lambda \neq 0}$} The checked $R$-matrix becomes
\begin{equation}
    \check{R}(u)\:=\: \begin{pmatrix}
    1 & \alpha_{3}(e^{\lambda u}-1) & 0 & 0\\[2pt]
    0 & e^{\lambda u } & 0 & 0\\[2pt]
    0 & 0 &1 & 0\\[2pt]
    0 & 0 & 0 & 1
    \end{pmatrix}\,.
\end{equation}
There are two families of $K$-matrix solutions, given by $K_{\rm diag}$ and 
\begin{equation}
    K^{\rm VII}_s(u)\:=\:\begin{pmatrix}
        s + a \left( 1-e^{-\lambda u} \right) & b\, \sinh(\lambda u) \\
        c\, \sinh(\lambda u) & s + a \left( 1-e^{\lambda u} \right)
    \end{pmatrix}\,,\quad [s:a:b:c]\in \PP^3\,.
\end{equation}

\paragraph{Non-generic parameters VIII: $\bm{\mu \neq 0, \lambda = 0}$} The checked $R$-matrix becomes
\begin{equation}
    \check{R}(u)\:=\: \begin{pmatrix}
    1 & 0 & \alpha_{3}(e^{\mu u}-1) & 0\\[2pt]
    0 & 1 & 0 & 0\\[2pt]
    0 & 0 & e^{\mu u } & 0\\[2pt]
    0 & 0 & 0 & 1
    \end{pmatrix}\,.
\end{equation}
There are two families of $K$-matrix solutions, given by
\begin{equation}
    K^{\rm VIII}_{1,s}(u)\:=\: \left[s + (a - \alpha_3 c) (\cosh(\mu u) - 1) \right]\mathbf{1}_2 + \sinh(\mu u) \begin{pmatrix}
        a & b\\
        c &-a
    \end{pmatrix}\,,\quad [s:a:b:c]\in \PP^3\,,
\end{equation}
and
\begin{equation}
    K^{\rm VIII}_{2}(u)\:=\: \begin{pmatrix}
        f(u) + g(u) & - 2 \alpha_3 g(u) \\
        0 & f(u) - g(u) 
    \end{pmatrix}\,,
\end{equation}
for $f(u),g(u)\in\mathcal{M}$ such that $K^{\rm VIII}_{2}(u)\not\equiv 0$.

\paragraph{Non-generic parameters IX: $\bm{\lambda = \mu = 0}$} The checked $R$-matrix becomes $\check{R}(u) = \mathbf{1}_4$, and so the corresponding $K$-matrix is given by $K_{\rm comm}$.

\subsubsection{Non-XYZ-4}
The checked $R$-matrix of non-XYZ-4 model is 
\begin{equation}
\begin{aligned}
    \check{R}(u)\:=\: &\begin{pmatrix}e^{\alpha_{1}u} & \dfrac{\alpha_{2}}{\alpha_{1}}\sinh(\alpha_{1}u) & \dfrac{\alpha_{2}}{\alpha_{1}}\sinh(\alpha_{1}u) & \dfrac{\alpha_3}{\alpha_1}\sinh(\alpha_1u) \\[10pt]
    0 & e^{-\alpha_{1}u} & 0 & \dfrac{\alpha_{4}}{\alpha_{1}}\sinh(\alpha_{1}u)\\[10pt]
    0 & 0 & e^{-\alpha_{1}u} & \dfrac{\alpha_{4}}{\alpha_{1}}\sinh(\alpha_{1}u)\\[10pt]
    0 & 0 & 0 & e^{\alpha_{1}u}
\end{pmatrix} \\[10pt]
&\quad +\frac{\alpha_1\alpha_3+\alpha_2\alpha_4}{\alpha_1^2} e^{\alpha_1u}\sinh^2(\alpha_1u) \, E^{(4)}_{14}\,.
\end{aligned}
\end{equation}
\paragraph{Generic parameters} In this generic case, we consider $\alpha_1\neq 0$ and $(\alpha_{2}+\alpha_{4})\Delta_{4}(\alpha_{1}\alpha_{3}+\alpha_{2}\alpha_{4})\ne0$ with $\Delta_4=4\alpha_1\alpha_3-(\alpha_2-\alpha_4)^2$, there are three families of $K$-matrices are
\begin{equation}\label{eq:n4g1}
    K_{1,s}(u) \:=\: \begin{pmatrix}
        s & \dfrac{b}{2 \alpha_1} \sinh(2 \alpha_1 u) \\[10pt]
        0 & s
    \end{pmatrix}\,,\quad [s:b] \in \PP^1\,,
\end{equation}
\begin{equation}
\begin{aligned}\label{eq:n4g2}
    K_{2,s}(u) \:=\:& \left[s - \frac{c}{8\alpha_1^2}(\alpha_2 + \alpha_4) \left(\cosh(2\alpha_1 u) - 1 \right) \right] \mathbf{1}_2\\
   & \quad + \frac{c}{8 \alpha_1^2} \sinh(2\alpha_1 u) \begin{pmatrix}
         (\alpha_4 - \alpha_2) & - \alpha_3  \\
        4 \alpha_1 & (\alpha_2 - \alpha_4) 
    \end{pmatrix}\,, \quad [s:c] \in \PP^1\,,
\end{aligned}
\end{equation}
and
\begin{equation}
\begin{aligned}\label{eq:n4g3}
    K_{3,s}(u) \:=\: & \begin{pmatrix}
        s \cosh(2\alpha_1 u) + \dfrac{d}{2\alpha_1} \sinh(2\alpha_1u) & \dfrac{e}{2 \alpha_1} \sinh(2\alpha_1 u) \\[10pt]
        0 & s \cosh(2\alpha_1u) - \dfrac{d}{2\alpha_1} \sinh(2\alpha_1u)
    \end{pmatrix} \\
    & + \frac{ \cosh(2\alpha_1 u) - 1}{\Delta_4}\left( e - (\alpha_2+\alpha_4) s + \frac{ (\alpha_4 - \alpha_2) d}{2 \alpha_1} \right)  \\
    & \quad \times \begin{pmatrix}
        - (\alpha_2+\alpha_4) & \dfrac{2(\alpha_1 \alpha_3 + \alpha_2 \alpha_4)}{\alpha_1} \sinh(2\alpha_1 u) \\[10pt]
        0 & - (\alpha_2 + \alpha_4)
    \end{pmatrix}\,, 
\end{aligned}
\end{equation}
where $[s:d:e]\in \PP^2$ and 
\begin{equation}\label{eq:n43cons}
    \alpha_3 d^2 + (\alpha_4 -\alpha_2)d e + \alpha_1 e^2 \:=\: 4 \alpha_1 (\alpha_1 \alpha_3+\alpha_2 \alpha_4) s^2 \,.
\end{equation}
One should note that the limit $s\rightarrow 0$ of $K_{3,s}(u)$ gives two branches of non-regular solutions. One can see this as following. In this limit, the constraint equation reduces to
\begin{equation}
    \alpha_3 d^2 + (\alpha_4 - \alpha_2) d e + \alpha_1 e^2 \:=\:0\,.
\end{equation}
Because $(d,e)\neq 0$ in the patch $s=0$ on $\PP^2$, this equation have two solutions (as $\Delta_4\neq 0$)
\begin{equation}
    \frac{e}{d} \:=\: \frac{\alpha_2 - \alpha_4 \pm \sqrt{-\Delta_4}}{2 \alpha_1}\,,
\end{equation}
and thus taking $\lim_{s\rightarrow 0}K_{3,s}(u)$ and after the removal of scalar, one can obtain two non-regular $K$-matrices from $K_{3,s}(u)$
\begin{equation}
\begin{aligned}
    K^{\pm}_{3,{\rm nr}} \:=\: & \begin{pmatrix}
        (\alpha_2 + \alpha_4) \tanh(\alpha_1 u) \pm \sqrt{-\Delta_4} & \dfrac{- \Delta_4 \pm (\alpha_2 - \alpha_4)\sqrt{-\Delta_4}}{2\alpha_1}  \\[10pt]
        0 & (\alpha_2 + \alpha_4) \tanh (\alpha_1 u) \mp \sqrt{-\Delta_4}
    \end{pmatrix} \\
    & \quad - \frac{2 (\alpha_1\alpha_3 + \alpha_2 \alpha_4 )}{\alpha_1} \left( \cosh(2\alpha_1 u) - 1 \right) E_{12} \,.
\end{aligned}
\end{equation}

\paragraph{Non-generic parameters I: $\bm{\alpha_1 \neq 0,\, \alpha_2 + \alpha_4 \neq 0, \, \alpha_1 \alpha_3 + \alpha_2 \alpha_4 = 0}$} In this case, we have
\[
\alpha_3\:=\:-\frac{\alpha_2\, \alpha_4}{\alpha_1}\,,\quad \Delta_4\:=\:-(\alpha_2+\alpha_4)^2\:\neq\:0\,,
\]
and the checked $R$-matrix becomes
\begin{equation}
    \check{R}(u)\:=\:
    \begin{pmatrix}
    e^{\alpha_1u} &\dfrac{\alpha_2}{\alpha_1}\sinh(\alpha_1u) &\dfrac{\alpha_2}{\alpha_1}\sinh(\alpha_1u) &-\dfrac{\alpha_2\alpha_4}{\alpha_1^2}\sinh(\alpha_1u) \\[10pt]
    0 &e^{-\alpha_1u} &0 &\dfrac{\alpha_4}{\alpha_1}\sinh(\alpha_1u) \\[10pt]
    0 &0 &e^{-\alpha_1u} &\dfrac{\alpha_4}{\alpha_1}\sinh(\alpha_1u) \\[10pt]
    0 &0 &0 &e^{\alpha_1u}
\end{pmatrix}\,.
\end{equation}
The $K$-matrix solutions can be obtained from \eqref{eq:n4g1}-\eqref{eq:n4g3} by specialization on the locus $\alpha_1 \alpha_3 + \alpha_2 \alpha_4 = 0$. The explicit expressions obtained from $K_{1,s}(u)$ and $K_{2,s}(u)$ are
\begin{equation}
    \begin{aligned}
        K^{\rm I}_{1,s}(u) & = K_{1,s}(u) = \begin{pmatrix}
            s &\dfrac{b}{2\alpha_1}\sinh(2\alpha_1 u) \\[10pt]
            0 & s
        \end{pmatrix}\,, \quad [s:b ]\in \PP^1\,, \\
        K^{\rm I}_{2,s}(u) & = \left[s - \frac{c}{8\alpha_1^2}(\alpha_2 + \alpha_4) \left(\cosh(2\alpha_1 u) - 1 \right) \right] \mathbf{1}_2\\
   & \quad + \frac{c}{8 \alpha_1^2} \sinh(2\alpha_1 u) \begin{pmatrix}
         (\alpha_4 - \alpha_2) & \dfrac{\alpha_2\alpha_4}{\alpha_1}  \\[10pt]
        4 \alpha_1 & (\alpha_2 - \alpha_4) 
    \end{pmatrix}\,, \quad [s:c] \in \PP^1\,.
    \end{aligned}
\end{equation}
The specialization of $K_{3,s}(u)$ leads to two branches because \eqref{eq:n43cons} reduces to
\begin{equation}
    \alpha_1\left( e - \frac{\alpha_2}{\alpha_1}d\right)\left( e + \frac{\alpha_4}{\alpha_1}d\right) \:=\:0\,,
\end{equation}
and thus, associated with two roots of the above equation $e_+ =  \alpha_2 d /\alpha_1$ and $e_- =  -\alpha_4 d /\alpha_1$, the two branches are given as
\begin{equation}
\begin{aligned}
    &K^{{\rm I},+}_{3,s}=\begin{pmatrix}
        s + \dfrac{d}{2\alpha_1}\left( e^{+ 2\alpha_1 u} - 1\right) & + \dfrac{\alpha_2 d}{2 \alpha_1^2} \sinh(2\alpha_1u) \\[10pt]
        0 & s + \dfrac{d}{2\alpha_1}\left( e^{- 2\alpha_1 u} - 1\right)
    \end{pmatrix}\,,\\[10pt]
    &K^{{\rm I},-}_{3,s}=\begin{pmatrix}
        s - \dfrac{d}{2\alpha_1}\left( e^{- 2\alpha_1 u} - 1\right) & - \dfrac{\alpha_4 d}{2 \alpha_1^2} \sinh(2\alpha_1u) \\[10pt]
        0 & s - \dfrac{d}{2\alpha_1}\left( e^{2\alpha_1 u} - 1\right)
    \end{pmatrix}\,,
\end{aligned}
\end{equation}
for $[s:d]\in \PP^1$.

\paragraph{Non-generic parameters II: $\bm{\alpha_1 \neq 0,\, \alpha_2 + \alpha_4 \neq 0, \, \Delta_4 = 0}$} In this case, we have
\[
\alpha_3\:=\:\frac{(\alpha_2-\alpha_4)^2}{4\alpha_1}\,,
\quad \alpha_1\alpha_3+\alpha_2\alpha_4 \:=\:\frac{(\alpha_2+\alpha_4)^2}{4}\:\neq\:0\,.
\]
The checked $R$-matrix becomes
\begin{equation}
\begin{aligned}
    \check{R}(u)\:=\:& \begin{pmatrix}
    e^{\alpha_1u} &\dfrac{\alpha_2}{\alpha_1}\sinh(\alpha_1 u) &\dfrac{\alpha_2}{\alpha_1}\sinh(\alpha_1 u) &\dfrac{(\alpha_2-\alpha_4)^2}{4\alpha_1^2}\sinh(\alpha_1 u) \\[10pt]
    0 &e^{-\alpha_1 u} &0 &\dfrac{\alpha_4}{\alpha_1}\sinh(\alpha_1 u) \\[10pt]
    0 &0 &e^{-\alpha_1 u} &\dfrac{\alpha_4}{\alpha_1}\sinh(\alpha_1 u) \\[10pt]
    0 &0 &0 &e^{\alpha_1 u}\end{pmatrix} \\[10pt]
    &\quad + \frac{(\alpha_2+\alpha_4)^2}{4\alpha_1^2} e^{\alpha_1 u}\sinh^2(\alpha_1 u)E_{14}^{(4)}.
\end{aligned}
\end{equation}

There are three families of $K$-matrices, which can be derived from $K_{1,s}(u)$, $K_{2,s}(u)$ and $K_{3,s}(u)$ by specialization on the locus $\Delta_4 = 0$. From $K_{1,s}(u)$ and $K_{2,s}(u)$, one can obtain
\begin{equation}
    \begin{aligned}
        K^{\rm II}_{1,s}(u) & = K_{1,s}(u) = \begin{pmatrix}
            s &\frac{b}{2\alpha_1}\sinh(2\alpha_1 u) \\
            0 & s
        \end{pmatrix}\,, \quad [s:b ]\in \PP^1\,, \\
        K^{\rm II}_{2,s}(u) & = \left[s - \frac{c}{8\alpha_1^2}(\alpha_2 + \alpha_4) \left(\cosh(2\alpha_1 u) - 1 \right) \right] \mathbf{1}_2\\
   & \quad + \frac{c}{8 \alpha_1^2} \sinh(2\alpha_1 u) \begin{pmatrix}
         (\alpha_4 - \alpha_2) & -\dfrac{(\alpha_2 - \alpha_4)^2}{4 \alpha_1}  \\[10pt]
        4 \alpha_1 & (\alpha_2 - \alpha_4) 
    \end{pmatrix}\,, \quad [s:c] \in \PP^1\,.
    \end{aligned}
\end{equation}

In this case, the specialization of $K_{3,s}(u)$ also reduces to two families of $K$-matrix solutions: one is equivalent to $K_{1,s}(u)$, and the other gives a family of only regular $K$-matrices
\begin{equation}
\begin{aligned}
K^{\rm II}_{3,s}(u) = & \left[ s + \left( s+ \frac{d^2}{4 \alpha_1^2 s} \right) \sinh^2(\alpha_1 u)\right] \mathbf{1}_2 \\ 
    & + \frac{\sinh(2\alpha_1u)}{2\alpha_1}
    \begin{pmatrix}
        d & (\alpha_2 +\alpha_4)\left[ s + \left( s - \dfrac{d^2}{4 \alpha_1^2 s} \right) \sinh^2(\alpha_1 u)\right]-\frac{(\alpha_4- \alpha_2) d}{ 2\alpha_1} \\[10pt]
        0 & - d
    \end{pmatrix}\,.
\end{aligned}
\end{equation}
Since $s$ appears in the denominator, we cannot take the limit $s\rightarrow 0$ of $K^{\rm II}_{3,s}(u)$, but $s K^{\rm II}_{3,s}(u)$ is well-defined:
\begin{equation}
    \lim_{s\rightarrow 0} sK^{\rm II}_{3,s}(u) = \frac{d^2 \sinh^2(\alpha_1 u)}{4\alpha_1^2} 
    \begin{pmatrix}
        1 & - \dfrac{\alpha_2 + \alpha_4}{2\alpha_1} \sinh(2\alpha_1 u) \\[10pt]
        0 & 1
    \end{pmatrix}\,,
\end{equation}
which is encoded in $K^{\rm II}_{1,s}(u)$ up to an overall scalar factor.

\paragraph{Non-generic parameters III: $\bm{\alpha_1 \neq 0,\, \alpha_2 + \alpha_4 = 0,\, \alpha_1 \alpha_3 \neq \alpha_2^2}$} In this case, the checked $R$-matrix is 
\begin{equation}
\begin{aligned}
    \check{R}(u) \:=\:& \begin{pmatrix}
    e^{\alpha_1 u} &\dfrac{\alpha_2}{\alpha_1}\sinh(\alpha_1 u) &\dfrac{\alpha_2}{\alpha_1}\sinh(\alpha_1 u) &\dfrac{\alpha_3}{\alpha_1}\sinh(\alpha_1 u) \\[10pt] 
    0 &e^{-\alpha_1 u} &0 &-\dfrac{\alpha_2}{\alpha_1}\sinh(\alpha_1 u) \\[10pt]
    0 &0 &e^{-\alpha_1 u} &-\dfrac{\alpha_2}{\alpha_1}\sinh(\alpha_1 u) \\[10pt]
    0 &0 &0 &e^{\alpha_1 u}
    \end{pmatrix} \\[10pt]
    &\quad + \frac{\alpha_1\alpha_3-\alpha_2^2}{\alpha_1^2} e^{\alpha_1 u}\sinh^2(\alpha_1 u)E_{14}^{(4)}\,.
\end{aligned}
\end{equation}
The corresponding $K$-matrix solution is given by
\begin{equation}\label{eq:nonxyz4IIIK}
    K^{\rm III}_{s} = s \cosh(2\alpha_1 u)\mathbf{1}_2+ a \sinh(2\alpha_1u) \begin{pmatrix}
        1 &\dfrac{\alpha_2}{\alpha_1} \\[10pt]
        0 & -1
    \end{pmatrix} + 2 \sinh(4\alpha_1 u) \begin{pmatrix}
        - \dfrac{\alpha_2 c}{2\alpha_1} & b- \dfrac{\alpha^2_2 c}{4 \alpha^2_1} \\[10pt]
        c & \dfrac{\alpha_2 c}{2\alpha_1}
    \end{pmatrix}\,,
\end{equation}
for $[s:a:b:c]\in \PP^3$.

\paragraph{Non-generic parameters IV: $\bm{\alpha_1 \neq 0,\, \alpha_2 + \alpha_4 = 0,\, \alpha_1 \alpha_3 =\alpha_2^2\neq 0}$} In this case, we have
\[
\alpha_4\:=\:-\alpha_2\,,\quad \alpha_3\:=\:\frac{\alpha_2^2}{\alpha_1}\,,\quad \Delta_4\:=\:0\,,
\]
and the checked $R$-matrix becomes
\begin{equation}
    \check{R}(u)\:=\: \begin{pmatrix}
    e^{\alpha_1 u} &\dfrac{\alpha_2}{\alpha_1}\sinh(\alpha_1 u) &\dfrac{\alpha_2}{\alpha_1}\sinh(\alpha_1 u) &\dfrac{\alpha_2^2}{\alpha_1^2}\sinh(\alpha_1 u) \\[10pt]
    0 &e^{-\alpha_1 u}&0 &-\dfrac{\alpha_2}{\alpha_1}\sinh(\alpha_1 u) \\[10pt]
    0 &0 &e^{-\alpha_1 u} &-\dfrac{\alpha_2}{\alpha_1}\sinh(\alpha_1 u) \\[10pt]
    0 &0 &0 &e^{\alpha_1 u}
\end{pmatrix}\,.
\end{equation}
There are two families of $K$-matrices: the first one is the same as \eqref{eq:nonxyz4IIIK}, while the second one is
\begin{equation}
    K^{\rm IV}(u) \:=\: 
    \begin{pmatrix}
        f(u) & \dfrac{\alpha_2}{2\alpha_1} \left( f(u) - g(u) \right) \\[10pt]
        0 & g(u)
    \end{pmatrix}\,,
\end{equation}
for $f(u),g(u)\in\mathcal{M}$ such that $K^{\rm IV}(u)$ cannot be identically zero.

\paragraph{Non-generic parameters $\bm{{\rm V}: \alpha_1 \neq 0,\, \alpha_2 =\alpha_3 =\alpha_4 =  0}$} Under this condition, the checked $R$-matrix becomes a diagonal matrix,
\begin{equation}
    \check{R}(u)\:=\:{\rm diag}\left( e^{\alpha_1 u}, e^{-\alpha_1 u}, e^{-\alpha_1 u}, e^{\alpha_1 u} \right)\,,
\end{equation}
which coincides with the XYZ-1 model under the identification
\begin{equation}
    (\lambda,\mu)_{\mathrm{XYZ\text{-}1}} \:=\:(2\alpha_1,-2\alpha_1)\,.
\end{equation}

\paragraph{Non-generic parameters VI: $\bm{\alpha_1 \to 0}$ with $\bm{\alpha_2 \neq \alpha_4 }$} In the limit of $\alpha_1 \to 0$, the checked $R$-matrix becomes 
\begin{equation}\label{eq:nonxyz4VIR}
    \check{R}(u) \:=\: \begin{pmatrix}
        1 & \alpha_2 u & \alpha_2 u & \alpha_2 \alpha_4 u^2 + \alpha_3 u \\
        0 & 1 & 0 & \alpha_4 u \\
        0 & 0 & 1 & \alpha_4 u \\
        0 & 0 & 0 & 1
    \end{pmatrix}\,,
\end{equation}
whose $K$-matrix solution is given by
\begin{equation} 
    K^{\rm VI}_s(u) \:=\: 
    \begin{pmatrix}
        s + a u - \dfrac{\alpha_2 + \alpha_4}{2} c u^2 & b u + \alpha_2 \alpha_4 c u^3 \\[10pt]
        c u & s - a u - \dfrac{\alpha_2 +\alpha_4}{2} c u^2
    \end{pmatrix}\,, \quad [s:a:b:c]\in \PP^3\,.
\end{equation}

\paragraph{Non-generic parameters VII: $\bm{\alpha_1 \to 0,\, \alpha_2 = \alpha_4,\, \alpha_3 \neq 0 }$} In this case, the checked $R$-matrix is just the specialization of \eqref{eq:nonxyz4VIR} by taking $\alpha_4 = \alpha_2$. However, there will be two families of $K$-matrix solution:
\begin{equation}
\begin{aligned}
    K^{\rm VII}_{1,s}(u) & \:=\: \begin{pmatrix}
        s + a u - \alpha_2 c u^2 & b u+\alpha_2^2 c u^3 \\
        cu & s - a u - \alpha_2 c u^2
    \end{pmatrix} \,, \quad [s:a:b:c]\in \PP^3\,, \\
    K^{\rm VII}_{2}(u) & \:=\: K_{\rm span}(E_{12}) \:=\: \begin{pmatrix}
        f(u) & g(u) \\
        0 & f(u)
    \end{pmatrix}\,.
\end{aligned}
\end{equation}
In the special case when $\alpha_2 = \alpha_4 = 0$, $K^{\rm VII}_{1,s}(u)$ reduces to $K_{\rm lin}$.

\paragraph{Non-generic parameters VIII: $\bm{\alpha_1 \to 0}$ with $ \bm{\alpha_3 =  0}$ and $\bm{\alpha_2 = \alpha_4 \neq 0 }$} In this case, the checked $R$-matrix is the specialization of \eqref{eq:nonxyz4VIR} at $\alpha_3=0$ and $\alpha_4 = \alpha_2$. Its $K$-matrix solution is given by
\begin{equation}
    K^{\rm VIII}(u)\:=\:\begin{pmatrix}
        f(u) + (a-\alpha_2 c u) g(u) & - 2\alpha_2 u f(u) + (b+\alpha_2^2 c u^2) g(u) \\
        c g(u) & f(u) - (a + \alpha_2 c u) g(u)
    \end{pmatrix}\,.
\end{equation}
Here $a,b,c\in\CC$ and $f(u),g(u)\in\mathcal{M}$. If $(a,b,c)\neq (0,0,0)$, the functions $f(u)$ and $g(u)$ cannot both vanish identically. Otherwise, we shall require $f(u)\not\equiv 0$.

\paragraph{Non-generic parameters IX: $\bm{\alpha_1 \to 0}$ with $\bm{\alpha_2 = \alpha_3 = \alpha_4 = 0 }$} Here, the checked $R$-matrix becomes the identity matrix $\mathbf{1}_4$, and the $K$-matrices are given by $K_{\rm comm}$.

\subsubsection{Non-XYZ-5} 
The checked $R$-matrix of the non-XYZ-5 model is given by
\begin{equation}\label{eq:nonxyz5R}
    \check{R}(u)\:=\:\begin{pmatrix}1+2\alpha u & \beta u & -\beta u & \beta\gamma u^{2}\\
    0 & 1 & 2\alpha u & \gamma u\\
    0 & 2\alpha u & 1 & -\gamma u\\
    0 & 0 & 0 & 1+2\alpha u
\end{pmatrix}.
\end{equation}

\paragraph{Generic parameters} Here, we consider the generic parameters satisfying
\[
    (\alpha,\beta+\gamma)\:\neq\: (0,0)\,.
\]
The corresponding $K$-matrix solution is given by
\begin{equation}\label{eq:nonxyz5K-gen}
    K_s(u) \:=\: \begin{pmatrix}
        s + a u + \dfrac{\beta - \gamma}{2} c u^2 & bu-\beta \gamma c u^3 \\[2pt]
        c u & s - a u + \dfrac{\beta - \gamma}{2} c u^2
    \end{pmatrix}\,, \quad [s:a:b:c] \in \PP^3\,.
\end{equation}

\paragraph{Non-generic parameters I: $\bm{\alpha = 0,\, \beta = -\gamma \neq 0}$} In this case, the checked $R$-matrix can be obtained from \eqref{eq:nonxyz5R} by taking $\alpha =0$ and $\beta=-\gamma$. The $K$-matrix solution is given as
\begin{equation}\label{eq:n5ngen1}
    K^{\rm I}(u) = \begin{pmatrix}
        f(u) + (a+\beta c u) g(u) & 2\beta u f(u) + (b+\beta^2 c u^2) g(u) \\[2pt]
        c g(u) & f(u) + (-a + \beta c u) g(u)
    \end{pmatrix}\,,
\end{equation}
where $f(u), g(u) \in \mathcal{M}$ and $a,b,c\in\mathbb C$.
If $(a,b,c)\neq(0,0,0)$, the functions $f$ and $g$
may vanish individually but cannot both vanish
identically. If $(a,b,c)=(0,0,0)$, we require
$f\not\equiv0$.

\paragraph{Non-generic parameters II: $\bm{\alpha = \beta = \gamma =0}$} The $R$-matrix specialized to $\mathbf{1}_4$, and the $K$-matrix solution is given by $K_{\rm comm}$, which is also the specialization of \eqref{eq:n5ngen1} at $\beta =0$.

\subsubsection{Non-XYZ-6}
The checked $R$-matrix for non-XYZ-6 model is given by
\begin{equation}
    \check{R}(u)=\begin{pmatrix}1+2\alpha_{1}u & \alpha_{2}u(1+2\alpha_{1}u) & \alpha_{2}u(1+2\alpha_{1}u) & -\alpha^{2}_{2}u^{2}(1+2\alpha_{1}u)^{2}\\
    0 & 1 & 2\alpha_{1}u & -\alpha_{2}u(1+2\alpha_{1}u)\\
    0 & 2\alpha_{1}u & 1 & -\alpha_{2}u(1+2\alpha_{1}u)\\
    0 & 0 & 0 & 1+2\alpha_{1}u
\end{pmatrix},
\end{equation}

\paragraph{Generic parameters} Here, we consider the generic parameters satisfying $\alpha_1 \alpha_2 \neq 0 $. The general $K$-matrix solution is given by
\begin{equation}\label{eq:n6-gen}
    K_{s}(u)\:=\:\begin{pmatrix}s+a u-2\alpha_{1}\alpha_{2}c u^{3} & b u - \left(4\alpha_1\alpha_2 a + \alpha_2^2 c\right)u^3 + 12 \alpha_1^2 \alpha_2^2 c u^5\\
    c u & s-au+2\alpha_{1}\alpha_{2} c u^{3}
\end{pmatrix},
\end{equation}
for $[s:a:b:c]\in \mathbb{P}^3$.

\paragraph{Non-generic parameters I: $\bm{\alpha_1 \neq 0,\, \alpha_2=0}$} The checked $R$-matrix becomes
\begin{equation}
    \check{R}(u)\:=\:\begin{pmatrix}
    1+2\alpha_1 u & 0 & 0 & 0\\
    0 & 1 &2\alpha_1 u  & 0\\
    0 &2\alpha_1 u  & 1 &0\\
    0 &0 &0 &1+2\alpha_1 u
    \end{pmatrix}\,,
\end{equation}
which coincides with the non-XYZ-5 model under the identification
\[
(\alpha,\beta,\gamma)_{\rm Non-XYZ-5}\:=\:(\alpha_1,0,0)\,.
\]
Therefore, the $K$-matrix solution is given by
\begin{equation}
    K^{\rm I}_{s}(u) = \begin{pmatrix}
        s + a u  & b u \\
        c u & s-a u
    \end{pmatrix} \,, \quad [s:a:b:c]\in \mathbb{P}^3
\end{equation}

\paragraph{Non-generic parameters II $\bm{\alpha_1 = 0,\, \alpha_2 \neq 0}$} In this case, the checked $R$-matrix becomes
\begin{equation}
    \check{R}(u)\:=\:\begin{pmatrix}
    1 &\alpha_2 u &\alpha_2 u &-\alpha_2^2 u^2\\
    0 &1 &0 &-\alpha_2 u\\
    0 &0 &1 &-\alpha_2 u\\
    0 &0 &0 &1
    \end{pmatrix}\,.
\end{equation}
This returns to Case~VI of the non-XYZ-4 model under the identification
\[
(\alpha_1,\alpha_2,\alpha_3,\alpha_4)_{\rm Non-XYZ-4}
\;=\: (0,\alpha_2,0,-\alpha_2)\,.
\]
Therefore, the corresponding $K$-matrix solution is given by
\begin{equation}
    K^{\rm II}_{s}(u) = \begin{pmatrix}
        s + a u  & b u - \alpha_2^2 c u^3 \\
        c u & s-a u
    \end{pmatrix} \,, \quad [s:a:b:c]\in \mathbb{P}^3
\end{equation}

\paragraph{Non-generic parameters III: $\bm{\alpha_1 = \alpha_2 = 0}$} In this case, $\check{R}(u)$ reduces to $\mathbf{1}_4$, and thus the solution is given by $K_{\rm comm}$.

\subsection{Comparison with previous results}\label{sec:compare}
The $K$-matrices for many models that have been studied previously, including those corresponding to the non-generic cases listed in this paper. In this section, we compare the existing results in the literature, to the best of our knowledge, with our $K$-matrix solutions. We summarize the comparison in Table~\ref{tab:compareold}, and indicate how they are recovered or extended by our results. 

For the models not listed in Table~\ref{tab:compareold}, as well as for some non-generic cases of the models not listed therein, they are less explored. For example, the study of $K$-matrix solutions for Non-XYZ-1 to Non-XYZ-4 with generic bulk parameters are new, and Non-XYZ-5 at $\alpha=0$ with arbitrary $\beta$ and $\gamma$ has not been treated in the literature, as far as we are aware.

\renewcommand{\arraystretch}{1.5}
\setlength{\tabcolsep}{5pt}
\setlength{\LTcapwidth}{\linewidth}
\begin{longtable}{@{}>{\centering\arraybackslash}m{0.20\linewidth}
>{\centering\arraybackslash}m{0.33\linewidth}
>{\centering\arraybackslash}m{0.43\linewidth}@{}}
    \toprule
    Model and case & Previous results & Results of this paper \\
    \midrule
    \endfirsthead
    \multicolumn{3}{c}{\tablename~\thetable\ (continued)} \\
    \toprule
    Model & Previous results & Results of this paper \\
    \midrule
    \endhead
    \midrule
    \endfoot
    \bottomrule
    \noalign{\vskip 6pt}
    \caption{Comparison with known results in the literature.}
    \label{tab:compareold}
    \endlastfoot
    
    XYZ-2\par
    \eqref{eq:XYZ-2-gen}
    & \cite[(15)]{deVega:1992zd}
      and \cite[(3.2)--(3.7)]{Liu:1998jd}.
    & We recover the six-vertex solution by taking $z=i\omega u$, $h=i\eta$ in (3.5) of \cite{Liu:1998jd}. The transformations (3.2)--(3.4) give the factors $e^{\pm\nu u}$. \\[10pt]

    XYZ-3\par
    \eqref{eq:XYZ3gen-K}
    & The free Fermion six-vertex model in \cite[(3.6), (3.8)--(3.9)]{Liu:1998jd}.
    & We recover the diagonal family and, for $\cosh\eta=0$ and $\kappa\omega\neq0$, it returns to \eqref{eq:XYZ-2-gen}. \\[10pt]

    XYZ-4, Case~III\par
    $\beta\rho\neq0$\par
    \eqref{eq:XYZ-4-nu0}
    & The free-Fermion Type II in \cite[(4.9)--(4.11)]{Liu:1998jd}.
    & For $\nu\to0$, $2\kappa\nu\to\rho$, we recover the two solutions. \\[10pt]

    XYZ-4\par
    $m=\nu/\beta$\par
    $\beta\nu\kappa\neq0$\par
    \eqref{eq:xyz4-I}
    & For $\omega_5/\omega_6=e^{cu}$, $c\neq0$, only trivial solutions were reported in \cite[below (4.1)]{Liu:1998jd}. Here $c=2\nu$.
    & For $m=\pm1,\pm2$, $K_s=sD_m+b\sinh(2\beta u)E_{12}$,
      with $D_{\pm1}=\mathbf{1}_2$, $D_{\pm2}={\rm diag}(e^{\nu u/2},e^{-\nu u/2})$.
      For $sb\neq0$, these solutions are regular and non-diagonal. For all other $m$ we obtain only $K_{\rm nr}=E_{12}$. \\[10pt]

    XYZ-5\par
    $\omega\kappa\neq0$\par
    $\sinh(2\eta)\neq0$\par
    \eqref{eq:xyz5-gen}
    & The conclusion in \cite[below (4.1)]{Liu:1998jd}
      would exclude non-trivial solutions for $c=-2\omega$.
    & We obtained nontrivial solutions parametrized by $[s:a:b]\in \PP^2$ subject to the constraint $2b^2\cosh\eta+\kappa(a-s)^2=0$. \\[10pt]

    XYZ-6\par
    \eqref{eq:xyz6gen}
    & \cite[(29)]{Inami:1994wn}, \cite[(2.26)]{Ju:1997zza} and \cite[(2.8)--(2.9)]{Liu:1998jd}.
    & We recover the elliptic solutions. We also recover \cite[(4.5)--(4.6)]{Liu:1998jd}. \\[10pt]

    XYZ-7\par
    \eqref{eq:XYZ7gen}--\eqref{eq:XYZ7genK3}
    & \cite[(5.15)--(5.16)]{Ahn:1996np}
      and \cite[(2.10), (2.12), (2.15)--(2.17)]{Liu:1998jd}.
    & For generic parameters, we recover both the diagonal and the non-diagonal solutions subject to \eqref{eq:XYZ7genK3}. \\[10pt]

    XYZ-7, Case~II\par
    $\beta_2=0$\par
    $\beta_1=2\omega$\par
    $\sigma=1$\par
    \eqref{eq:xyz6II1-K}
    & For $\alpha=\cot h\neq0$ and $\omega=1/\sin h$,
      \cite[(4.8)]{Liu:1998jd} gives the solutions with $b\neq0$.
      Case~4.2.1 discussed in \cite{Liu:1998jd} excludes diagonal solutions.
    & We recover \cite[(4.8)]{Liu:1998jd} for $b\neq0$. \par The regular diagonal solutions can be obtained by taking $[s:a:b]=[1:\pm i:0]$, which gives ${\rm diag}(e^{\pm iu},e^{\mp iu})$. \\[10pt]

    XYZ-7, Case~V\par
    $\omega=0$\par 
    $\alpha\beta_1\beta_2\neq0$\par
    \eqref{eq:XYZ6VK1}
    & For $\beta_1=\beta_2=\beta$, the restriction $c=\pm b$ in\cite[(2.17)]{Liu:1998jd} persists as $\omega\to0$.
    & We directly take $\omega=0$ and the constraints in \eqref{eq:XYZ7genK3} drop out. We obtain solutions parameterized by full $\PP^3$.
    \\[10pt]

    XYZ-8\par
    $\beta\omega\neq0$\par 
    $\beta^2\neq\omega^2$\par 
    \eqref{eq:xyz8-gen}
    & \cite[below (2.21)]{Liu:1998jd} only considered the condition $\lambda=\pm i\mu$, which is equivalent to $\beta^2=\omega^2$ here.
    & For generic parameters satisfying $\beta\omega\neq0$ and $\beta^2\neq\omega^2$, we obtain two families of solutions $K_1^t(u)$ and $K_2^t(u)$. \\[10pt]

    XYZ-8, Case~I\par
    $\omega=\epsilon\beta\neq0$\par
    $\epsilon=\pm1$\par
    \eqref{eq:xyz8-I1}--\eqref{eq:xyz8-I2}
    & \cite[(2.24)--(2.25)]{Liu:1998jd}
    & The known solutions can be recovered by \eqref{eq:xyz8-I1}. We have obtained an additional solution \eqref{eq:xyz8-I2}.\\[10pt]

    \midrule

    Non-XYZ-5\par
    $\alpha\neq0$\par
    \eqref{eq:nonxyz5K-gen}
    & \cite[(II.6), (II.48)]{Kulish:2009ci}
    & We recover this solution by an invertible change of basis and a rescaling of the spectral parameter. For $\beta+\gamma=0$, we recover $K_{\rm lin}$ in the transformed basis, including limits of \cite[(52)]{deVega:1993xi}. \\[10pt]

    Non-XYZ-6\par
    $\alpha_1\alpha_2\neq0$\par
    \eqref{eq:n6-gen}
    & \cite[(4.23)]{Matushko:2026zkh}, which gave
      a one-parameter family of solutions
    & We obtain the general solution \eqref{eq:n6-gen} with arbitrary $[s:a:b:c]\in\PP^3$. The solutions in \cite{Matushko:2026zkh} are recovered by taking $a=c=0$\\
\end{longtable}

\section{Discussion}\label{sec:discussion}
In this paper, we have performed a systematic study of boundary $K$-matrices for all fourteen families of integrable spin-$1/2$ chains classified in~\cite{DeLeeuw:2019gxe}, including eight XYZ-type and six non-XYZ-type models. We developed a uniform framework based on functional reduction and linear kernel reconstruction via Cramer's rule, and this approach does not assume regularity or invertibility of $K(u)$ a priori.

There are several open directions for future work after this classification of single-boundary matrices $K^-(u)$. On the physics side, constructing commuting double-row transfer matrices requires pairing $K^-(u)$ with compatible $K^+(u)$ solutions to the dual reflection equation and clarifying how non-regular or singular boundaries yield local Hamiltonians through sector decompositions, subspaces projections \cite{Frahm:1999}, or higher-order transfer matrix derivatives \cite{Liu:1998jd,Cuerno:1993jd,Nepomechie:2001gh}. It would be interesting to extend our local results around $v=0$ to global domains (including periodicity and unitarity for elliptic models), which could provide explicit input for exact spectral analyses \cite{WangYangCaoShi2015,Niccoli:2012pi}, non-Hermitian and $\mathcal{PT}$-symmetric open spin chains \cite{Kattel:2023ras}, and integrable boundary-driven quantum circuits \cite{Paletta:2024uzj}. Finally, from an algebraic perspective, it would be valuable to adapt our framework of functional reduction and linear reconstruction to the broader classes of non-difference-form and non-regular $R$-matrices \cite{Corcoran:2023zax,DeLeeuw:2024zqj}, as well as to higher-rank $n\times n$ boundary matrices \cite{Lima-Santos:1999vph,Malara:2004bi} and twisted or dynamical reflection equations \cite{Regelskis:2018ftt,Avan:2011bd}.

Another interesting application of our classification concerns the Jordan structure of integrable open spin chains. A particularly instructive example is the Jordanian deformation of the XXX spin chain \cite{Kulish:2009ci}, whose $R$-matrix can be obtained by specializing the parameters of the XYZ-6 model, up to a transformation. The corresponding $K$-matrix solutions allow one to vary the boundary fields while keeping the bulk interaction fixed. For certain families of integrable boundaries, such variations leave the energy spectrum unchanged but can alter the sizes and multiplicities of the Jordan blocks of the Hamiltonian, and even restore its diagonalizability.

More generally, it would be interesting to determine how the Jordan structure of an integrable open spin chain depends on the choice of boundary matrices $K^\pm(u)$, particularly for the non-XYZ models. Jordan blocks have been studied, for example, in the open XXZ chain at roots of unity \cite{Gainutdinov:2016pxy}. A related question is under what conditions the double-row transfer matrix and the corresponding Hamiltonian exhibit different Jordan structures, a phenomenon already observed in the periodic Class~5 model \cite{NietoGarcia:2023jeb}.

\section*{Acknowledgment}
We would like to thank Yunfeng Jiang, Shailesh Lal,  Wenli Yang and Rui-Dong Zhu for useful discussions. X.~Gao is supported by the National Natural Science Foundation of China (NSFC) with Grant  No. 12375065 and the Natural Science Foundation of Sichuan Province with Grant No. 2026NSFSC0033. H.~Shu is supported by the National Natural Science Foundation of China (NSFC) with Grant No. 12405087, Henan Postdoc Foundation with Grant No. 22120055 and the Startup Funding of Zhengzhou University with Grant No. 121-35220581. H.S. would like to thank SIMIS and Sichuan university for their hospitality. H.~Zou is partially supported by the National Natural Science Foundation of China (NSFC) with Grant No.~12405083 and~12475005 and the Shanghai Pujiang Program with Grant No.~24PJA119.

\vspace{1em}

\noindent{\it Statements on the AI usage.}  This project began with the aim of using neural networks to search numerically for solutions of the reflection equation, and we had invested substantial effort in developing the necessary code. However, rapid advances in large language models (LLMs) led us to explore a broader role for AI in research, extending its use from assistance with code development to support for symbolic computation and analysis. This accelerated our work and shifted the scope of the project from numerical search to systematic analytic classification. AI tools were used to help with computations, verifications, and preparation of the manuscript. The authors take full responsibility for the results and presentation.

\appendix

\section{A lower bound constraint on ${\rm rank}_{\mathcal{M}}N(u)$ }\label{app:bound}
In this appendix, we follow the discussion in Section~\ref{sec:constraints} and give a derivation of the lower bound on the rank of $N(u)$ for two special cases, depending on whether $A$ is a scalar or not.

\paragraph{$A$ is nonscalar.} The first case is when $A$ is nonscalar and there exists some $H_j$ such that $[H_j,A]\neq 0$, namely, ${\rm rank}_{\mathcal{M}}N(u)\geq 3$ as presented in the end of Section~\ref{sec:constraints}. This can be seen as follows. Let us introduce a linear operator $L_A(u): M_2(\mathbb{C})\rightarrow M_4(\mathbb{C})$, and for any $2\times 2$ matrix $X\in M_2(\mathbb{C})$:
\begin{equation}
    L_A(u)\, X :=\: \left[\check{R}(u)\,X_1\, \check{R}(u),A_1\right]\in M_4(\mathbb{C})\,,
\end{equation}
where $A_1=A\otimes\mathbf{1}_{2}$ and $X_1=X\otimes\mathbf{1}_{2}$. A $K$-matrix solution would satisfy $L_A(u)\, K(u) = 0$, and the coefficient matrix of $L_A(u)$ is part of $N(u)$. At the origin, as $\check{R}(u)$ is regular,
\begin{equation}
    L_A(0)\, X \:=\: \left[ X,A \right]\otimes \mathbf{1}_{2}\,,
\end{equation}
for any $2\times 2$ matrix $X$. This means that the image of $L_A(0)$ always have an identity component on the second tensor factor. Since $A$ is nonscalar,
\begin{equation}
    \ker L_A(0) \:=\: {\rm span}_{\mathbb{C}}\left\{\mathbf{1}_{2},A\right\}\,,\quad \dim \ker L_A(0)\:=\:2\,.
\end{equation}
While $L_A(u)$ acts on the $2\times 2$ matrices, the rank–nullity theorem implies that we can find two $2\times 2$ matrices, say $X^{(1)}$ and $X^{(2)}$, such that $L_A(0)\, X^{(1)}$ and $L_A(0)\, X^{(2)}$ are linearly independent. Extending to $u$ near $0$, one should have
\begin{equation}
    L_A(u)\,X^{(1)}\:=\: [X^{(1)},A]\otimes \mathbf{1}_2 + \mathcal{O}(u)\,, \quad 
    L_A(u)\,X^{(2)}\:=\: [X^{(2)},A]\otimes \mathbf{1}_2 + \mathcal{O}(u)\,.
\end{equation}

Let us evaluate $L_A(u)$ in $\mathbf{1}_2\in \ker L_A(0)$ and consider the expansion around $u=0$,
\begin{equation}
    L_A(u)\,\mathbf{1}_2\:=\: \big[ {\check{R}(u)}^2, A_1 \big] = 2 u \left[ H,A_1  \right] + \mathcal{O}(u^2)\,.
\end{equation}
According to \eqref{eq:Hdecompose} and by the assumption that $[H_j,A]\neq 0$ for some $H_j$, $[H,A_1]\notin {\rm im}\, L_A(0)$. In other words, $L_A(u)\mathbf{1}_2$ is independent with $L_A(0)\, X^{(1)}$ and $L_A(0)\, X^{(2)}$, and thus it is independent with $L_A(u)\, X^{(1)}$ and $L_A(u)\, X^{(2)}$.

The above discussion shows that the action of $L_A(u)$ on the $2\times 2$ matrices  give at least three linearly independent vectors (viewed as vectors consisting of $16$ components). This is equivalent to ${\rm rank}_{\mathcal{M}} L_A(u) \geq 3$, which further implies that ${\rm rank}_{\mathcal{M}} N(u) \geq 3$. 

\paragraph{$A$ is scalar.} After proper normalization, we can choose $A=\mathbf{1}_2$ in this case. Therefore, \eqref{eq:constraint1} holds automatically. However, there is a second equation in \eqref{eq:RElinear} that we need to consider. In the case of $A=\mathbf{1}_2$, it reduces to
\begin{equation}
    2\partial_v F(u,0) + \left[ F(u,0), B_1 \right]\:=\:0\,,
\end{equation}
with $B_1 = B\otimes \mathbf{1}_2 $. As before, we introduce an operator $M_B(u):M_2(\mathbb{C})\rightarrow M_4(\mathbb{C})$, acting as
\begin{equation}
    M_B(u)\, X:=\: 2\left(\check{R}(u)\,X_1\,\check{R}^\prime(u) - \check{R}^\prime(u)\,X_1\,\check{R}(u) \right) + \left[\check{R}(u)\, X_1\,\check{R}(u), B_1\right]\in M_4(\mathbb{C})\,,
\end{equation}
for any $X\in M_2(\mathbb{C})$, and thus a $K$-matrix solution satisfies $M_B(u)\,K(u) = 0$, and apparently $M_B(u)$ is part of the linear system matrix $N(u)$.

First, by $\check{R}(0)=\mathbf{1}_4$ and $\check{R}^\prime(0)=H$, where $H$ admits the decomposition in \eqref{eq:Hdecompose}, one can then compute, for any $2\times 2$ matrix $X$,
\begin{equation}
    M_B(0) \, X \:=\: [X,2 H_0+B]\otimes \mathbf{1}_2 + 2 \sum_{j=1}^3 [X,H_j]\otimes T_j\,.
\end{equation}
The kernel for $M_B(0)$ are matrices such that $[X, 2H_0+B]=0$ and $[X,H_j]=0$ for $j=1,2,3$. Apparently, $\mathbf{1}_2\in \ker M_B(0)$. 

Let us further suppose $\ker M_B(0)$ is only one dimensional, {\it i.e.} $\ker M_B(0) = \mathbb{C} \mathbf{1}_2$, then we can also conclude that ${\rm rank}_{\mathcal M}N(u) \geq 3$. This is due to ${\rm rank}_{\mathcal{M}}M_B(u)\geq {\rm rank}_{\mathbb{C}}M_B(0) = 3$.

\section{Cramer's rule for homogeneous linear systems}\label{app:cramer-rule}
In the reconstruction step, we are led to a homogeneous linear system $N(u)\kappa(u)=0$. To reconstruct candidate matrices, we need the complete kernel of $N(u)$, rather than one particular solution. In this appendix, we review how Cramer's rule gives a systematic construction of this kernel after a nonzero pivot minor has been chosen. We first discuss the general case and then consider the rank $n-1$ case, in which the kernel can be written directly in terms of signed cofactors. A simple example will illustrate how the construction changes with the rank. For the standard background on determinants, matrix rank, and Cramer's rule, see \cite{Gantmacher1959,HornJohnson2013,Strang2006}.

\subsection{Rank and the choice of pivot minor}

Let $\mathbb{F}$ be a field and consider the homogeneous linear system
\begin{equation}
N\,\kappa\:=\:0\,,
\end{equation}
where $N\in M_{m\times n}(\mathbb{F})$ and $ k\in {\mathbb F}^n$. 
We write $r={\rm rank}_{\mathbb{F}} N$. Rank--nullity then gives
\begin{equation}
\dim_{\mathbb F}\ker N\:=\:n-r\,.
\end{equation}
Thus, a nonzero kernel requires $r<n$, and the number of independent kernel generators is $n-r$.

Let us suppose $0<r<n$. Choose $r$ rows and $r$ columns such that the corresponding $r\times r$ minor is nonzero. More explicitly, choose $I=\{i_1,\ldots,i_r\}$ and $J=\{j_1,\ldots,j_r\}$ to be the selected row and column indices, such that the submatrix of $N$ consisting of the rows indexed by $I$ and the columns indexed by $J$, is invertible. Let us denote such a submatrix by $N_{I,J}$, and so
\begin{equation}\label{eq:pivot-chart}
\Delta:=\:\det N_{I,J}\neq0\,.
\end{equation}
This matrix is called a {\it pivot block}, and $\Delta$ is called the {\it pivot minor}. The columns indexed by $J$ are called {\it pivot columns}. The remaining $n-r$ columns are called {\it free columns}, and denoted by $L = \{1,2,\dots, n\} - J$. When $r>0$, such a choice always exist but is not necessarily unique.

One should note that the selected rows are sufficient for determining the kernel. Indeed, they have rank $r$ because $A$ is invertible. Since the whole matrix $N$ also has rank $r$, every unselected row is a linear combination of the selected rows. Consequently, a vector satisfying the selected equations automatically satisfies all $m$ equations.

\subsection{Construction of the kernel by Cramer's rule}

Let us first recall the classical square form of Cramer's rule. If $A$ is an invertible $r\times r$ matrix, the unique solution of $Ax=b$ is
\begin{equation}\label{eq:classical-cramer}
x_i\:=\:\frac{\det \left.A\right|_{i\leftarrow b}}{\det A},\qquad i=1,\ldots,r\,,
\end{equation}
where $\left.A\right|_{i\leftarrow b}$ is obtained by replacing the $i$-th column of $A$ by $b$.

To apply this formula to the homogeneous system obtained from the functional reduction, we move the free columns to the right-hand side. For each $\ell\in L$, we set $k_\ell=1$ and set all the other free entries to zero. On the selected rows, the equations then become
\begin{equation}
N_{I,J}\, k_J\:=\:-N[I,\{\ell\}]\,.
\label{eq:pivot-system}
\end{equation}
Since $\Delta\neq0$, $k_J$ can be determined by the Cramer's rule. We denote the resulting vector by $Q^{(\ell)}$. Its free entries are chosen such that
\begin{equation}
Q_\ell^{(\ell)}\:=\:1\,,\quad
Q_{\ell'}^{(\ell)}\:=\:0\,, {\text{ for }} \ell'\in L,\ \ell'\neq\ell ,
\end{equation}
while its pivot entries are determined by the formula \eqref{eq:classical-cramer},
\begin{equation}
Q_{j_i}^{(\ell)} \:=\:\frac{\det \left(\left.N_{I,J}\right|_{i \leftarrow -N[I,\{\ell\}]}\right)}{\Delta}\,,
\quad i=1,\ldots,r\,.
\label{eq:cramer-basis}
\end{equation}

The vectors constructed in this way give the complete kernel
\begin{equation}
\ker N\:=\:{\rm span}_{\mathbb F}\{Q^{(\ell)}:\ell\in L\}\,.
\label{eq:complete-kernel}
\end{equation}
To see this, each $Q^{(\ell)}$ satisfies the selected equations by construction. Since every remaining row of $N$ is a linear combination of the selected rows, $Q^{(\ell)}$ satisfies all the equations and hence belongs to $\ker N$. Conversely, for an arbitrary $k\in\ker N$, its free entries determine its pivot entries uniquely because $A$ is invertible. It follows that
\begin{equation}
k\:=\:\sum_{\ell\in L}k_\ell\, Q^{(\ell)}\,.
\label{eq:kernel-expansion}
\end{equation}
Finally, the submatrix formed by the free rows of the vectors $Q^{(\ell)}$ is the identity matrix $I_{n-r}$. These vectors are therefore linearly independent, and their number is $n-r=\dim_{\mathbb{F}} \ker N$.

It is often convenient to remove the denominators and introduce $\widetilde Q^{(\ell)}$ by multiplying $\Delta$,
\begin{equation}\label{eq:division-free}
\widetilde{Q}^{(\ell)}:=\:\Delta Q^{(\ell)}\:,\qquad
\widetilde{Q}_{j_i}^{(\ell)}=\:\det\left(\left.N_{I,J}\right|_{i \leftarrow -N[I,\{\ell\}]}\right)\,,\qquad
\widetilde{Q}_\ell^{(\ell)}=\:\Delta\,,
\end{equation}
with all other free entries equal to zero. The free-row submatrix of these new basis vectors is $\Delta I_{n-r}$, which remains invertible. Thus this normalization does not change the kernel basis.

An equivalent expression can be obtained by using block matrices. After permuting rows and columns, we can write
\begin{equation}
N\:=\:\begin{pmatrix}A&B\\C&D\end{pmatrix},
\quad \det A\neq0.
\end{equation}
The rank condition implies $D-CA^{-1}B=0$, and the construction above gives
\begin{equation}\label{eq:block-kernel}
\ker N\:=\:{\rm im}
\begin{pmatrix}
-A^{-1}B\\
I_{n-r}
\end{pmatrix}\,.
\end{equation}
This expression makes clear that the only inversion required is that of the selected $r\times r$ pivot block.

The two remaining cases can be treated directly. If $r=n$, then $\ker N=\{0\}$, so there is no nonzero candidate. If $r=0$, then $N=0$, and the standard basis $\mathfrak{e}_1,\ldots,\mathfrak{e}_n$ is a kernel basis. Whenever $0<r<n$, the construction in \eqref{eq:cramer-basis} or \eqref{eq:division-free} applies. In every case, the result can be checked by computing $N\,Q=0$, where $Q$ is the matrix whose columns are the proposed basis vectors, and by confirming that it has $n-r$ independent columns.

\subsection{The rank \texorpdfstring{$n-1$}{n-1} case}\label{sec:cofactor}
We now consider the special case $r=n-1$. The kernel is then one-dimensional, and a generator can be obtained directly from the maximal minors. This is usually the most convenient form for the rank-three systems appearing in the main text.

Choose $n-1$ independent rows of $N$ to form a matrix $C\in{M}_{(n-1)\times n}(\mathbb F)$. For $j=1,\ldots,n$, let $C_{\widehat j}$ be obtained by deleting the $j$-th column of $C$, and define
\begin{equation}\label{eq:cofactor}
Q_j\:=\:(-1)^{j-1}\det C_{\widehat j}\,,
\quad Q\:=\:(Q_1,\ldots,Q_n)^{\mathsf T}\,.
\end{equation}
At least one component $Q_j$ is nonzero because $C$ has a nonzero $(n-1)$-minor.

To verify that $Q$ belongs to the kernel, take $d=(d_1,\dots,d_n)$ to be any row of the full matrix $N$. The $n\times n$ matrix obtained by appending $d$ to $C$ has rank at most $n-1$. Its determinant therefore vanishes. The Laplace expansion along the last row gives
\begin{equation}
0\:=\:\det\binom{C}{d} \:=\:\sum_{j=1}^n(-1)^{n+j} d_j\,\det C_{\widehat j}\:=\:(-1)^{n-1}\sum_{j=1}^n d_j\,Q_j\,.
\end{equation}
Hence $N\,Q=0$ because $d$ is any row of $N$. Since $Q\neq0$ and the kernel is one-dimensional, we must have
\begin{equation}\label{eq:cofactor-kernel}
\ker N \:=\:{\rm span}_{\mathbb F}\{Q\}\,.
\end{equation}

For a rank-three $3\times4$ system, this formula reads
\begin{equation}\label{eq:three-by-four-cofactor}
Q\:=\:\begin{pmatrix}
Q_1\\
Q_2\\
Q_3\\
Q_4
\end{pmatrix}
\:=\:\begin{pmatrix}
\det C_{\widehat1}\\
-\det C_{\widehat2}\\
\det C_{\widehat3}\\
-\det C_{\widehat4}
\end{pmatrix}\,.
\end{equation}
The overall sign is immaterial. One can also obtain the same generator, up to a nonzero scalar, by applying the general construction \eqref{eq:cramer-basis} to any nonzero $3\times3$ pivot minor. In the main text, we will use \eqref{eq:three-by-four-cofactor} whenever this avoids unnecessary denominators.

\subsection{A simple example with different ranks}\label{app:example}

We use one simple example to show how the construction is implemented in each rank case. Define the row vectors
\begin{equation}\label{eq:example-rows}
\begin{gathered}
\rho^{(1)}\:=\:(1,0,1,0)\,,\quad
\rho^{(2)}\:=\:(0,1,1,0)\,,\\
\rho^{(3)}\:=\:(0,0,0,1)\,,\quad
\rho^{(4)}\:=\:(1,2,4,1)\,.
\end{gathered}
\end{equation}
We consider the matrices obtained by retaining successive rows.

\paragraph{Rank four.}
Let
\begin{equation}
N_4\:=\:
\begin{pmatrix}
1&0&1&0\\
0&1&1&0\\
0&0&0&1\\
1&2&4&1
\end{pmatrix}\,.
\end{equation}
A direct computation gives $\det N_4=-1$, so $r=4$. Hence
\begin{equation}
\ker N_4\:=\:\{0\}\,.
\end{equation}
There is no free column and no nonzero kernel candidate.

\paragraph{Rank three.}
Remove the fourth row and write
\begin{equation}\label{eq:example-rank-three}
C\:=\:N_3\:=\:
\begin{pmatrix}
1&0&1&0\\
0&1&1&0\\
0&0&0&1
\end{pmatrix}\,.
\end{equation}
Columns $1,2,4$ give the pivot block $A=\mathbf{1}_3$, with $\Delta=1$, while column $3$ is free. Moving the free column to the right-hand side gives
\begin{equation}
A\,\begin{pmatrix}Q_1\\Q_2\\Q_4\end{pmatrix}
\:=\:-\begin{pmatrix}1\\1\\0\end{pmatrix}
\quad\text{for }Q_3=1\,.
\end{equation}
Thus the general Cramer construction yields
\begin{equation}
Q\:=\:(-1,-1,1,0)^{\mathsf T}\,,
\quad \ker N_3={\rm span}_{\mathbb F}\{Q\}.
\label{eq:example-rank-three-kernel}
\end{equation}
The same vector follows from the cofactor formula. Deleting columns $1,2,3,4$ respectively gives
\begin{equation}\label{eq:example-cofactors}
\det C_{\widehat 1}\:=\:-1\,,\quad \det C_{\widehat2}\:=\:1\,,\quad  \det C_{\widehat 3}\:=\:1\,,\quad \det C_{\widehat4}\:=\:0\,.
\end{equation}
After inserting the signs from \eqref{eq:three-by-four-cofactor}, one will obtain exactly \eqref{eq:example-rank-three-kernel}.

\paragraph{Rank two.}
Retain only the first two rows and write
\begin{equation}
N_2\:=\:
\begin{pmatrix}
1&0&1&0\\
0&1&1&0
\end{pmatrix}\,.
\end{equation}
The pivot columns $1$ and $2$ give $A=\mathbf{1}_2$, while columns $3$ and $4$ are free. For column $3$, setting $Q^{(3)}_3=1$ and $Q^{(3)}_4=0$ gives
\begin{equation}
A\,\begin{pmatrix}Q^{(3)}_1\\Q^{(3)}_2\end{pmatrix}\:=\:-\begin{pmatrix}1\\1\end{pmatrix}\,,
\quad
Q^{(3)}\:=\:(-1,-1,1,0)^{\mathsf T}\,.
\end{equation}
For column $4$, the right-hand side is zero, and hence $Q^{(4)}=(0,0,0,1)^{\mathsf T}$. Therefore,
\begin{equation}
\ker N_2\:=\:{\rm span}_{\mathbb F}\left\{(-1,-1,1,0)^{\mathsf T},(0,0,0,1)^{\mathsf T}\right\}\,.
\end{equation}
The two vectors are independent because their free-row submatrix is $\mathbf{1}_2$.

\paragraph{Rank one.}
Retain only the first row,
\begin{equation}
N_1\:=\:\begin{pmatrix}1&0&1&0\end{pmatrix}\,.
\end{equation}
Choose column $1$ as the pivot. Columns $2,3$ and $4$ are then free. For column $3$, the pivot equation is $Q^{(3)}_1=-1$ with $Q^{(3)}_3=1$. For columns $2$ and $4$, the right-hand sides vanish. Thus
\begin{equation}
Q^{(2)}\:=\:(0,1,0,0)^{\mathsf T}\,,\qquad
Q^{(3)}\:=\:(-1,0,1,0)^{\mathsf T}\,,\qquad
Q^{(4)}\:=\:(0,0,0,1)^{\mathsf T}\,,
\end{equation}
and
\begin{equation}
\ker N_1\:=\:{\rm span}_{\mathbb F}\{Q^{(2)},Q^{(3)},Q^{(4)}\}.
\end{equation}

\paragraph{Rank zero.}
Finally, $N_0=0$ has rank zero. All four columns are free, and the standard basis gives
\begin{equation}
\ker N_0\:=\:{\rm span}_{\mathbb F}\{\mathfrak{e}_1,\mathfrak{e}_2,\mathfrak{e}_3,\mathfrak{e}_4\}\:=\:{\mathbb F}^4\,.
\end{equation}

\subsection{Parameter-dependent systems and reconstruction}\label{sec:function-field}

For the problem considered in this paper, the entries of $N$ depend on the spectral parameter $u$. We then should work over a function field of meromorphic functions near $u=0$, ${\mathbb F}=\mathcal{M}$, and so, the rank and kernel should be understood over $\mathcal{M}$, rather than at one isolated value of $u$. In particular, the condition in \eqref{eq:pivot-chart} means that $\Delta$ is nonzero as an element of $\mathcal{M}$. For meromorphic entries, this means $\Delta(u)\not\equiv0$.

Kernel basis vectors are defined up to nonzero scalar multiples. In the function field $\mathcal{M}$, one may additionally remove a common zero or pole to obtain a holomorphic local representative. These changes of normalization do not alter the underlying kernel. Once a basis has been constructed, every solution of the homogeneous system can be written as
\begin{equation}
\kappa(u)\:=\:\sum_{i=1}^{n-r}f_i(u)\,Q^{(i)}(u)\,, \quad f_i(u)\in \mathcal{M}\,.
\label{eq:reconstruction}
\end{equation}
For the four-component systems considered in this paper, we arrange each basis vector into a $2\times2$ matrix $Q_i(u)$. Thus, the candidate boundary matrix then takes the form
\begin{equation}\label{eq:K-reconstruction}
K(u)\:=\:\sum_{i=1}^{4-r}f_i(u)\,Q_i(u)\,.
\end{equation}

\section{Components of reflection equation for Non-XYZ-5} \label{app:nonxyz-5}
All component equations $\mathcal{E}_{ij}[K](u,v)=0$ can be directly calculated from the reflection equation with the general ansatz of $K$-matrix. Specifically, the entries $\mathcal{E}_{ij}[K](u,v)$ are
\begin{equation}\label{eq:nonxyzeq1}
\begin{aligned}
    \mathcal{E}_{11}[K](u,v)&\:=\: \beta v\,\mathcal{C}_1- \left(1+2\alpha(u-v)\right)\,\mathcal{C}_2 - \beta \,\mathcal{C}_4 \,,\\
    \mathcal{E}_{12}[K](u,v)&\:=\: -2 \beta \gamma uv (1+\alpha u)\, \mathcal{C}_1 + \left((\beta+\gamma)v-(\beta-\gamma)u(1+2\alpha u)\right)\,\mathcal{C}_2\\
        &\qquad - 2\alpha v\, \mathcal{C}_3+2\beta\gamma u(1+\alpha u)\,\mathcal{C}_4-2\alpha\,\mathcal{C}_6 \,,\\
    \mathcal{E}_{13}[K](u,v)&\:=\:\beta v^2(\beta+2\alpha\gamma u)\,\mathcal{C}_1 +2\alpha(\beta-\gamma)v^2\,\mathcal{C}_2 +(1+2\alpha u)\,\mathcal{C}_3  \\ 
        &\qquad - 2\alpha\beta\gamma v^2\,\mathcal{C}_4 +\beta\,\mathcal{C}_5 + 2\alpha\,\mathcal{C}_6\,,\\
    \mathcal{E}_{14}[K](u,v)&\:=\:-\beta\gamma(\beta-\gamma)uv^2 \, \mathcal{C}_1 +(\beta-\gamma)(\beta+\gamma)v^2\, \mathcal{C}_2\\
        &\qquad +(\beta-\gamma)\left(2\alpha(u^2-v^2)+u\right)\, \mathcal{C}_3 -\beta\gamma(\beta+\gamma)v^2\, \mathcal{C}_4\\
        &\qquad -2\beta\gamma\left(\alpha(u^2-v^2)+u\right)\, \mathcal{C}_5 +(\beta+\gamma)\, \mathcal{C}_6\, .
\end{aligned}
\end{equation}
\begin{equation}\label{eq:nonxyzeq2}
\begin{aligned}
    \mathcal{E}_{21}[K](u,v)&\:=\: 2 \alpha\left(\mathcal{C}_4-v\,\mathcal{C}_1\right)\,, \\
    \mathcal{E}_{22}[K](u,v)&\:=\: -\gamma v\,\mathcal{C}_1 -\left[1+2\alpha(u+v)\right]\mathcal{C}_2 + \gamma\,\mathcal{C}_4\,, \\
    \mathcal{E}_{23}[K](u,v)&\:=\: - 2\alpha (\beta - \gamma) v^2 \mathcal{C}_1 - 2\alpha \mathcal{C}_5\,, \\
    \mathcal{E}_{24}[K](u,v)&\:=\: v^2 \left( \gamma^2 + 2 \alpha \beta \gamma u \right) \mathcal{C}_1 - 2 \alpha (\beta - \gamma)v^2 \mathcal{C}_2 + \left(1+2\alpha u \right)\mathcal{C}_3 \\
    & \qquad + 2 \alpha \beta \gamma v^2 \mathcal{C}_4 - \gamma \mathcal{C}_5 - 2 \alpha \mathcal{C}_6 \, .
\end{aligned}
\end{equation}
\begin{equation}\label{eq:nonxyzeq3}
\begin{aligned}
    \mathcal{E}_{31}[K](u,v)&\:=\: \left(1+2\alpha u \right) \mathcal{C}_1 - 2 \alpha \mathcal{C}_4\,,\\
    \mathcal{E}_{32}[K](u,v)&\:=\:\left( \beta - \gamma \right) u \left( 1+2\alpha u\right)\mathcal{C}_1 - \left(\beta+\gamma\right) \mathcal{C}_4 + 2\alpha\mathcal{C}_5\,,\\
    \mathcal{E}_{33}[K](u,v)&\:=\: \beta v\,\mathcal{C}_1 + \left[1+2\alpha(u+v) \right] \mathcal{C}_2 + \beta \mathcal{C}_4\,,\\
    \mathcal{E}_{34}[K](u,v)&\:=\: -2 \beta \gamma uv\left( 1+ \alpha u\right)\mathcal{C}_1 + \left[\left( \beta-\gamma\right) u\left(1+2\alpha u \right) +v\left(\beta + \gamma \right)  \right] \mathcal{C}_2 \\
    &\qquad - 2\alpha v\, \mathcal{C}_3 - 2\beta \gamma u \left(1+\alpha u\right) \mathcal{C}_4 + 2 \alpha \mathcal{C}_6\, .
\end{aligned}
\end{equation}
\begin{equation}\label{eq:nonxyzeq4}
\begin{aligned}
    \mathcal{E}_{41}[K](u,v)&\:=\: 0\,,\\
    \mathcal{E}_{42}[K](u,v)&\:=\: \left(1+2\alpha u\right)\mathcal{C}_1 + 2\alpha \mathcal{C}_4\,,\\
    \mathcal{E}_{43}[K](u,v)&\:=\: -2 \alpha\left(v\,\mathcal{C}_1 + \mathcal{C}_4\right)\,,\\
    \mathcal{E}_{44}[K](u,v)&\:=\:- \gamma v\,\mathcal{C}_1 + \left[ 1+ 2\alpha\left(u-v\right)\right]\mathcal{C}_2 - \gamma\mathcal{C}_4 \, .
\end{aligned}
\end{equation}
In the above, $\mathcal{C}_i:=\mathcal{C}_i(u,v)$ are combinations of $a(u), b(u), c(u), d(u)$ as the following
\begin{equation}\label{eq:nonxyzCeq}
\begin{aligned}
    \mathcal{C}_1(u,v)&\:=\: c(u) \left[a(v) - d(v) \right] - c(v) \left[ a(u) - d(u) \right]\,, \\
    \mathcal{C}_2(u,v)&\:=\: c(u) \left[ b(v) + \beta \gamma v^2 c(v)\right] -c(v)\left[b(u)+\beta\gamma u^2c(u)\right]\,,\\
    \mathcal{C}_3(u,v)&\:=\: \left[a(u)-d(u)\right]\left[b(v)+\beta\gamma v^2c(v)\right] -\left[a(v)-d(v)\right]\left[b(u)+\beta\gamma u^2c(u)\right]\,, \\
    \mathcal{C}_4(u,v)&\:=\:u\left[a(u)+d(u)-(\beta-\gamma)u\, c(u)\right] c(v) \\
    &\qquad -v\left[a(v)+d(v)-(\beta-\gamma)v\, c(v)\right]c(u)\\
    \mathcal{C}_5(u,v)&\:=\:u\left[a(u)+d(u)-(\beta-\gamma)u\, c(u)\right]\left[a(v)-d(v)\right] \\
    &\qquad-v\left[a(v)+d(v)-(\beta-\gamma)v\, c(v)\right]\left[a(u)-d(u)\right]\,,\\
    \mathcal{C}_6(u,v)&\:=\:u\left[a(u)+d(u)-(\beta-\gamma)u\, c(u)\right]\left[b(v)+\beta\gamma v^2c(v)\right] \\
    &\qquad -v\left[a(v)+d(v)-(\beta-\gamma)v\, c(v)\right] \left[b(u)+\beta\gamma u^2c(u)\right]\,.
\end{aligned}
\end{equation}

\bibliographystyle{utphys.bst}
\bibliography{ref}

\end{document}